\documentclass[a4paper,UKenglish,cleveref,autoref,thm-restate,nolineno]{socg-lipics-v2021}
\usepackage{bm}
\usepackage{graphicx}
\usepackage{lscape}
\usepackage{nicematrix}
\usepackage{pdflscape}
\usepackage{url}
\usepackage{booktabs}
\usepackage{float} % Raphaël: for [H]
\usepackage{enumitem}
\usepackage{makecell}
\usepackage{subcaption}

\newcommand{\ione}{a}
\newcommand{\itwo}{b}
\newcommand{\Ione}{A}
\newcommand{\Itwo}{B}
\newcommand{\reduced}{relative}
\newcommand{\Reduced}{Relative}
\newcommand{\shifted}{shifted}
\newcommand{\Shifted}{Shifted}
\newcommand{\RBD}{RBD}
\newcommand{\SRBD}{SRBD}
\newcommand{\SBD}{SBD}

\DeclareFontFamily{U}{mathx}{\hyphenchar\font=-1}
\DeclareFontShape{U}{mathx}{m}{n}{
      <5> <6> <7> <8> <9> <10>
      <10.95> <12> <14.4> <17.28> <20.74> <24.88>
      mathx10
}{}
\DeclareSymbolFont{mathx}{U}{mathx}{m}{n}
\DeclareMathAccent{\widecheck}{0}{mathx}{"71}

\title{A Barycentric-Refinement-Based  Isomanifold Stuffing Strategy for Domains with Smooth Boundaries} 

\titlerunning{An Isomanifold Stuffing Strategy for Domains with Smooth Boundaries} %TODO optional, please use if title is longer than one line

\author{John I. Parks}{Department of Mechanical Engineering, Pennsylvania State University, University Park, Pennsylvania, 16801, United States of America}{jip5645@psu.edu}{https://orcid.org/0009-0004-8274-4579}{}

\author{Rapha\"{e}l Tinarrage}{Institute of Science and Technology Austria, Klosterneuburg, Austria} {raphael.tinarrage@ist.ac.at}{https://orcid.org/0000-0002-1404-1095}{}

\author{David M. Williams}{Department of Mechanical Engineering and Department of Mathematics, Pennsylvania State University, University Park, Pennsylvania, 16801, United States of America}{david.m.williams@psu.edu}{https://orcid.org/0009-0009-9137-1416}{}

\author{Mathijs Wintraecken}{Inria Sophia Antipolis - Méditerranée, 06902 Sophia Antipolis, France, and Université Côte d’Azur, France}{mathijs.wintraecken@inria.fr}{https://orcid.org/0000-0002-7472-2220}{}

\authorrunning{J. I. Parks, R. Tinarrage, D. M. Williams, and M. Wintraecken} %TODO mandatory. First: Use abbreviated first/middle names. Second (only in severe cases): Use first author plus 'et al.'

\Copyright{J. I. Parks, R. Tinarrage, D. M. Williams, and M. Wintraecken} %TODO mandatory, please use full first names. LIPIcs license is "CC-BY";  http://creativecommons.org/licenses/by/3.0/

% mandatory: Please choose ACM 2012 classifications from https://www.acm.org/publications/class-2012 or https://dl.acm.org/ccs/ccs_flat.cfm . E.g., cite as "General and reference $\rightarrow$ General literature" or \ccsdesc[100]{General and reference~General literature}. 

 %TODO mandatory; please add comma-separated list of keywords

\EventEditors{John Q. Open and Joan R. Access}
\EventNoEds{2}
\EventLongTitle{43rd International Symposium on Computational Geometry (SoCG 2027)}
\EventShortTitle{SoCG 2027}
\EventAcronym{SoCG}
\EventYear{2027}
\EventDate{June 21, 2027}
\EventLocation{Bengaluru, India}
\EventLogo{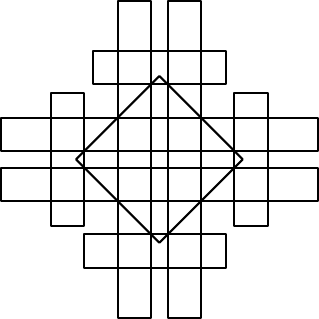}
\SeriesVolume{????}

\begin{document}

\maketitle

\begin{abstract}
     Constructing an ambient constrained triangulation in $\mathbb{R}^d$ for dimension $d \geq 4$ is notoriously difficult due to the inherent combinatorial complexity and lack of intuitive visualization techniques. A promising approach for constructing such triangulations is that of \emph{Isomanifold Stuffing}, which was pioneered in the 3D setting by Labelle and Shewchuk, ``Isosurface stuffing: fast tetrahedral meshes with good dihedral angles,'' ACM SIGGRAPH (2007). In this work, we consider an alternative Isomanifold Stuffing approach in $\mathbb{R}^d$, which leverages \shifted-\reduced~barycentric decomposition (\SRBD). Our approach is inspired by Boissonnat et al. ``Triangulating submanifolds: an elementary and quantified version of Whitney's method,'' Discrete \& Computational Geometry, (2021), which focuses on constructing manifold triangulations. Here, we extend  their work and focus on the ambient triangulation. In particular, we classify and analyze all intersections between hyperplanes and $d$-simplices in $\mathbb{R}^d$. In addition, we provide a formal construction and analysis of \SRBD. Finally, we provide the first demonstration of the method on applications with moderate complexity. 
\end{abstract}

% \setcounter{tocdepth}{3}
% \tableofcontents

%\newpage
\section{Introduction}

\subparagraph{The problem}
Our objective can be stated as follows: given a bounded domain $\Omega \subset \mathbb{R}^d$ with a smooth $C^2$ boundary $\partial\Omega$ (of dimension $d-1$), generate an ambient constrained triangulation $\mathcal{T}_c$ comprised of $d$-simplices that approximately \emph{fills} the domain and \emph{conforms} to the boundary. Here, we say that a triangulation approximately fills a domain, if the $d$-simplices of the triangulation form a piecewise-linear approximation of the domain volume  $\mathrm{vol}_d(\Omega)$. Furthermore, we say that the boundary of the triangulation approximately conforms to the boundary of the domain, if the unshared $(d-1)$-faces of the  triangulation form a piecewise-linear approximation of the domain boundary's volume $\mathrm{vol}_{d-1}(\partial \Omega)$. 

Before proceeding further, we must provide a more technical definition for the domain boundary. In this work, we assume the domain boundary is a smooth manifold with positive reach and codimension 1. Under these circumstances, the domain boundary can be associated with an \emph{implicit surface function} (an \emph{isomanifold function}), which is a smooth scalar-valued function whose zero set corresponds to the location of the manifold, and which assumes negative values for points inside the manifold and positive values for points outside. 

\subparagraph{Applications of constrained triangulations in $\mathbb{R}^d$} Constrained triangulations are important for solving partial differential equations (PDEs) in dimensions $d = 2$ and $d =3$. However, the importance of these triangulations also extends into higher dimensions $d \geq 4$. 
%For example, generating constrained 4D triangulations is critical for modern space-time numerical methods. 
Many recently developed space-time methods discretize space and time simultaneously, using fully-unstructured triangulations in 4D. These methods generate highly-accurate space-time solutions for PDEs; see the recent work on 4D finite volume~\cite{tufillaro2026edge} or finite element methods~\cite{frontin2021foundations,gopalakrishnan2018auxiliary,nigam2024conforming,williams2024conforming}. 
There are also higher-dimensional applications, such as kinetic radiation transport and plasma dynamics~\cite{chandrasekhar1960radiative,graziani2003transport,mihalas1984foundations}. For these applications, the domain of interest includes a 3D physical space, a 3D momentum phase space, and a 1D temporal space. As a result, the associated problems are seven-dimensional.

\begin{figure}[ht!]
    \centering
    \includegraphics[trim={2cm 5cm 2cm 5cm}, clip,width=0.75\textwidth]{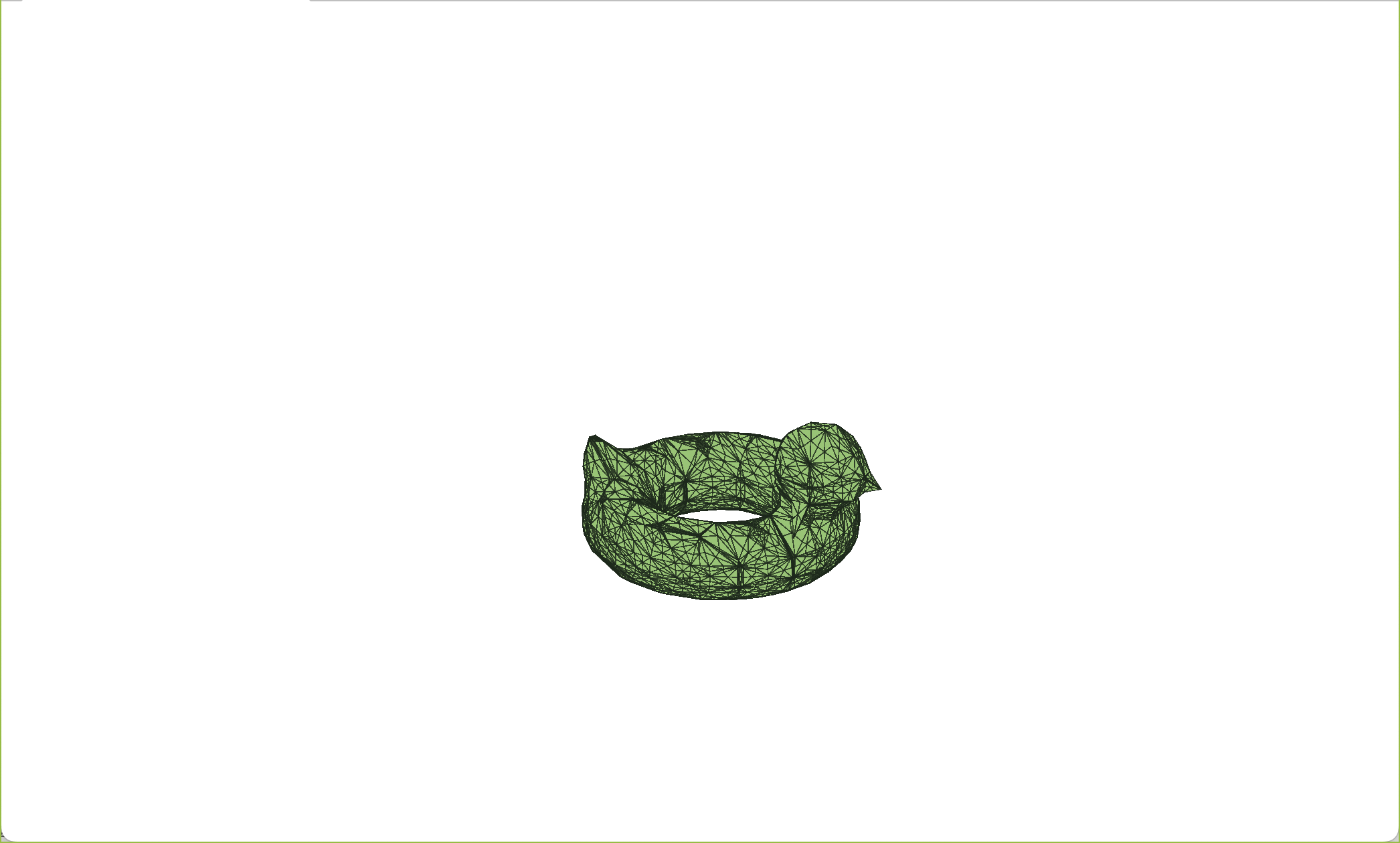} 
    \\[-3.0ex]
    \includegraphics[trim={2cm 5cm 2cm 5cm}, clip,width=0.75\textwidth]{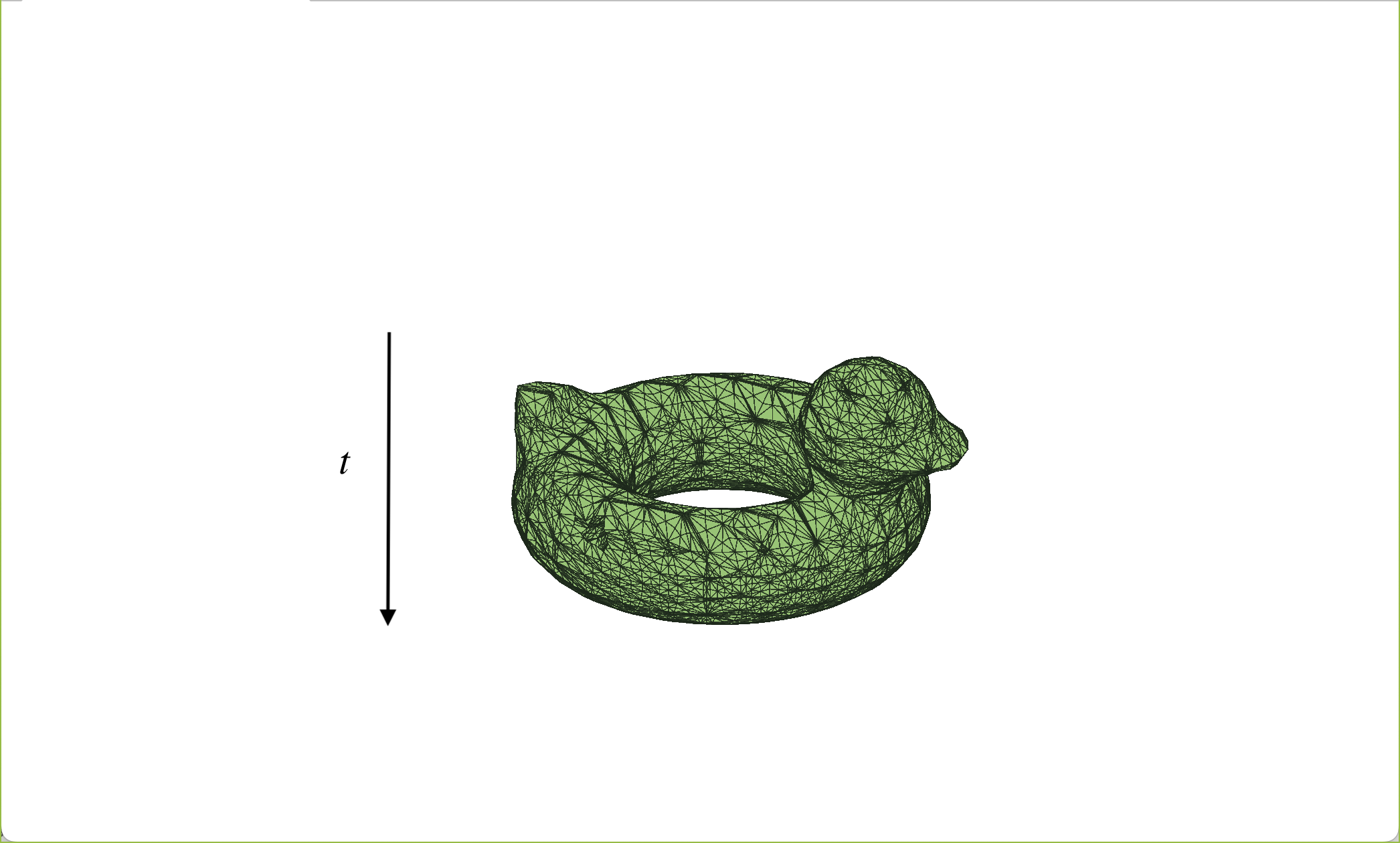}
    \\[2.0ex]
    \includegraphics[trim={2cm 5cm 2cm 5cm},
    clip,width=0.75\textwidth]{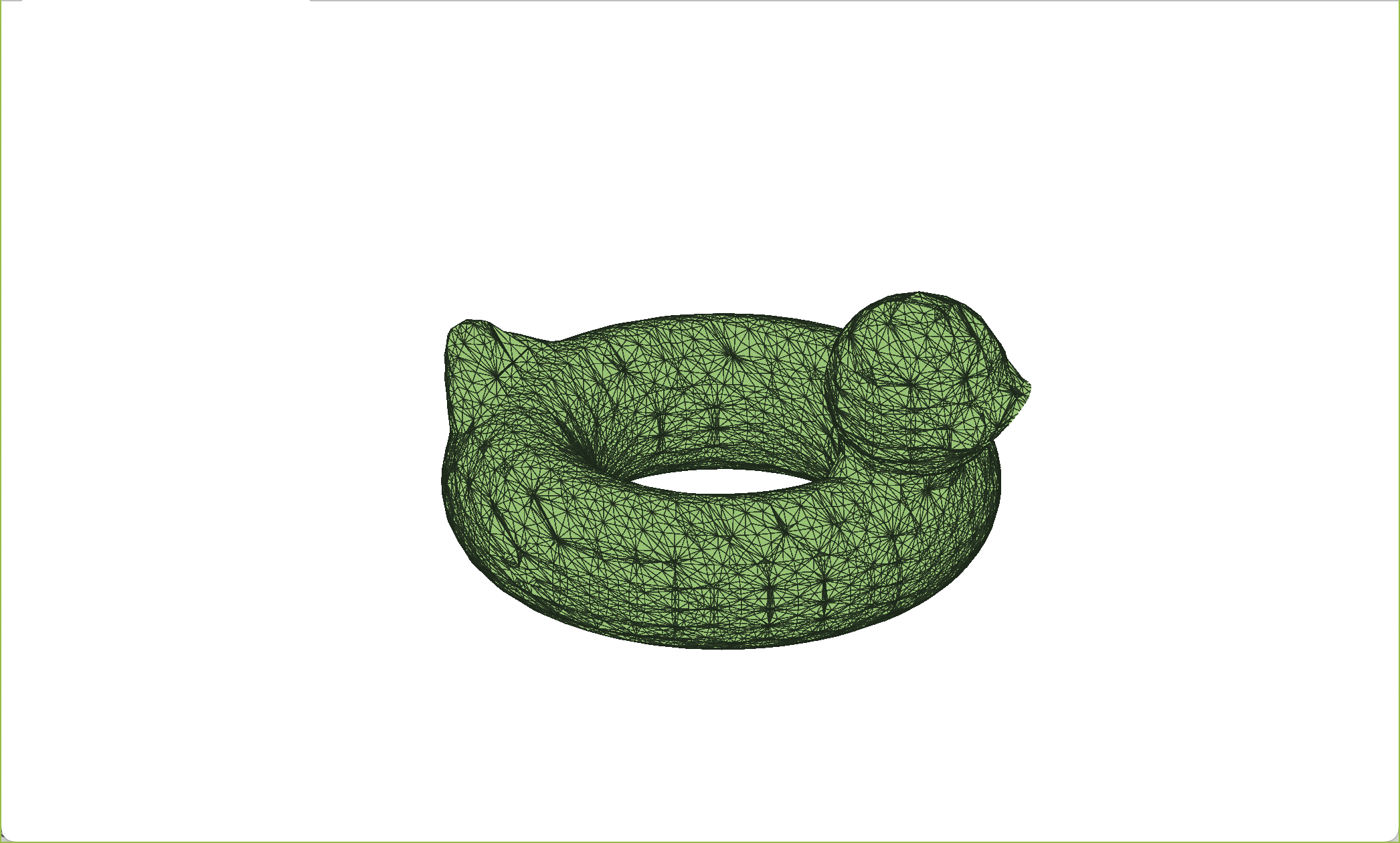}
    \\[1.0ex]
    \caption{An example of Isomanifold Stuffing. Here, our method is used to create a constrained triangulation for an expanding Pool Toy geometry in $\mathbb{R}^4$. The Pool Toy starts at a given size (see Section~\ref{sec:numerical_results}), and grows to twice its original size over a time interval $t = [0,2]$. The Pool Toy at $t = 0.0$ (top), at $t = 1.0$ (middle), and $t = 2.0$ (bottom) for mesh resolution $N = 16$.}
    \label{fig:expanding_duck}
\end{figure}

\subparagraph{Strategies for generating constrained triangulations}
There are three popular approaches for generating constrained triangulations. Each approach starts with a concrete definition for the domain $\Omega$ and its boundary $\partial \Omega$. This definition can be obtained from a computer-aided design (CAD) program, an analytical function, or empirical data. Once this definition is established, a constrained triangulation can be constructed as follows:

\begin{enumerate}
    \item \emph{Advancing-Front Triangulation.} One begins by building a triangulation on $\partial\Omega$.  Thereafter, one generates advancing fronts of $d$-simplicial elements, which start at the boundary, growing inwards towards the interior of the domain~\cite{george1994advancing,lohner1988generation,lohner1996progress,marcum1998advancing,mavriplis1995advancing}. 
    This process continues until the fronts collide and the interior space is triangulated; collisions between fronts are often resolved using cavity operators~\cite{caplan2020four,caplan2019four,caplan2026advancing}. 
    \item \emph{Constrained Delaunay Triangulation.} One begins by building a  triangulation of $\partial \Omega$. Thereafter, one constructs an unconstrained Delaunay triangulation in $\mathbb{R}^d$ based on points on the boundary and in the interior of the domain. Finally, one performs  \emph{discrete boundary recovery}, modifying the facets of the ambient triangulation so that they conform to the  manifold triangulation. Boundary recovery can be performed using bistellar flips~\cite{santos2006geometric,shewchuk2003updating}, cavity operators~\cite{chen2017improved,hang2015tetgen,si20113d,si2014incrementally}, and local refinement strategies~\cite{weatherill1994efficient,weatherill1995compressible}.  
    \item \emph{Isomanifold Stuffing.} One begins by: a) constructing an unconstrained Delaunay triangulation in $\mathbb{R}^d$ based on points on the boundary of the domain and points in the interior of a $d$-cuboid superdomain $\mathcal{C}(\Omega)$, where $\Omega \subset \mathcal{C}(\Omega)\subset \mathbb{R}^d $, \emph{or} b) constructing an unconstrained  Coxeter-Freudenthal-Kuhn (CFK) triangulation~\cite{coxeter1934discrete,freudenthal1942simplizialzerlegungen} based on a rectilinear grid of points in $\mathcal{C}(\Omega) \subset \mathbb{R}^d$. Next, one performs \emph{continuous boundary recovery}, altering the ambient triangulation so that it approximately conforms to the continuous boundary (see below). Finally, the ambient simplices outside of the domain are discarded, leaving behind a constrained triangulation (see Figure~\ref{fig:expanding_duck}). 
\end{enumerate}

\subparagraph{Choosing a strategy}
The Isomanifold Stuffing approach has a distinct advantage over the Advancing-Front and Constrained-Delaunay approaches, as the former does not require an explicit  triangulation of the manifold, which can be a time-consuming and complex task. Therefore, we proceed forward with Isomanifold Stuffing as the central focus of this paper.

\subparagraph{Isomanifold Stuffing and continuous boundary recovery}
In the Isomanifold Stuffing approach, one recalls that we begin by building an unconstrained triangulation. Unconstrained Delaunay triangulations are built  using the Bowyer-Watson approach~\cite{bowyer1981computing,watson1981computing}, and the randomized or Hilbert-curve-based approaches~\cite{amenta2003incremental,boissonnat2009incremental,buchin2009constructing,guibas1992randomized,marot2019one}. Fast implementations of these approaches appear in  CGAL~\cite{alliez2016cgal,berberich2014cgal,fabri2000design} and Geogram~\cite{levy2015geogram}. Furthermore, fast approaches for building CFK triangulations have been developed in~\cite{boissonnat:hal-03006608,boissonnat2023tracing} and implemented in GUDHI~\cite{maria2014gudhi}.
%, which depends on CGAL~\cite{alliez2016cgal,berberich2014cgal,fabri2000design}. 
As a result, the process for constructing an unconstrained triangulation is well-understood. It remains for us to enforce boundary constraints, as the \emph{boundary recovery} process is the key bottleneck in building constrained triangulations. In what follows, we review the literature on Isomanifold Stuffing and the associated boundary-recovery techniques.

Early Isomanifold Stuffing strategies predominantly relied on adaptive octree subdivisions to achieve hierarchical spatial grading and surface conformity~\cite{https://doi.org/10.1002/nme.1620320406}. 
While octree-based grids provided effective adaptive refinement, they historically struggled with element quality near boundaries~\cite{owen2000survey}, and required a very large number of elements to resolve anisotropic features~\cite{marechal2001new}. 
Building on this work, three major paradigms emerged for Isomanifold Stuffing: precomputed stencil-based, Delaunay refinement-based, and barycentric refinement-based.

\begin{itemize}
    \item \emph{Precomputed Stencil-Based.}  Labelle and Shewchuk~\cite{labelle2007isosurface} pioneered the idea of \emph{Isosurface Stuffing} and established a volumetric discretization method that fills a domain bounded by an implicit surface using a space-tiling Body-Centered Cubic (BCC) background lattice (which is a type of CFK triangulation). Critical to this methodology, is the concept of a \emph{stencil}, which is formally defined as a precomputed configuration of simplices designed to resolve an intersection case. 
    The algorithm evaluates the isosurface function at lattice vertices, identifies edge-zero crossings, applies node perturbations to project nearby grid vertices on to the zero set, and populates each cut cell via stencils~\cite{labelle2007isosurface}. Moreover, it provides provable mathematical bounds on minimum and maximum dihedral angles.
    Thereafter, Doran~\cite{Doran_2013} extended the work of Labelle and Shewchuk by introducing \emph{acute lattices} and explicit heuristics to capture sharp features. 

    \item \emph{Delaunay Refinement-Based.} Foteinos and Chrisochoides~\cite{10.1007/s00366-014-0380-z} applied the principles of Delaunay refinement~\cite{SHEWCHUK200221}, and constructed a  framework for Isomanifold Stuffing in $\mathbb{R}^d$. They began by developing a  refinement approach in 2D~\cite{foteinos2D}, and then extended this framework to generate 4D space-time triangulations for medical imaging~\cite{10.1007/s00366-014-0380-z}. In principle, their approach can be straightforwardly extended to $d> 4$. Fundamentally speaking, they insert the circumcenters of poorly shaped simplices (or points in the immediate vicinity) into an existing triangulation, thereby guaranteeing bounded element quality and accurate manifold approximation~\cite{10.1007/s00366-014-0380-z,SHEWCHUK200221}. 
    %They effectively achieve  \emph{automatic stencil construction} by leveraging Delaunay-based cavity re-triangulation. %rather than relying on precomputed  lookup tables.
    \item \emph{Barycentric Refinement-Based.} Barycentric-based approaches have emerged in conjunction with recent  advances in isomanifold triangulation. In particular, Boissonnat et al.~\cite{boissonnat2021triangulating} developed a quantified version of Whitney's  triangulation method for any $C^2$ manifold~\cite{whitney1957geometric}. They demonstrated that, by initializing the ambient space with a suitably-perturbed Coxeter triangulation, and then applying a \emph{\shifted-\reduced}~barycentric decomposition (\SRBD) to the intersected simplices, one could extract a piecewise-linear subcomplex homeomorphic to the target manifold. This construction restricts barycentric refinement to a single iteration over the Coxeter triangulation, shifting the barycentric vertices directly on to the intersections of the manifold and the ambient simplices; thereby guaranteeing that the resulting simplices maintain strictly lower-bounded thickness. 
    In addition, this process enforces explicit bounds on the Hausdorff distance between the manifold triangulation and the smooth manifold itself.
    
    Kalmykov~\cite{kalmykov2021barycentricsubdivision} extended the work of  Boissonnat et al.~\cite{boissonnat2021triangulating}, instead focusing on generating the ambient triangulation of a domain bounded by the manifold. We note that Kalmykov modified the approach of Boissonnat et al., omitting the perturbation step. Furthermore, Kalmykov created an implementation of the \SRBD~procedure for the purposes of Isomanifold Stuffing in $\mathbb{R}^d$. He successfully used this implementation to generate constrained triangulations for domains with simple geometries in $\mathbb{R}^4$.
    %, including a spherical domain with boundary $\mathbb{S}^3$.
\end{itemize}

\subparagraph{Summary of literature and possible improvements}

The current Isomanifold Stuffing techniques have the following limitations:

\begin{itemize}
    \item Precomputed stencil-based techniques are strongly dependent on the ambient dimension $d$, as the intersection configurations must be created on a case-by-case basis. This introduces a  serious combinatorial burden which has restricted these techniques to $d\leq 3$.
    \item Delaunay refinement-based  techniques (such as~\cite{10.1007/s00366-014-0380-z}) can become computationally expensive for large $d$. Generally speaking, the cost of Delaunay refinement will grow more rapidly than the cost of precomputed stencil-based techniques.
    \item Barycentric refinement-based techniques (such as~\cite{boissonnat2021triangulating,kalmykov2021barycentricsubdivision}) have not been sufficiently analyzed. While they have been studied for manifold triangulations, analysis of the ambient triangulations is lacking. In addition,  testing has been limited to simple cases.
\end{itemize}
Due to these limitations, our long-term objective is to develop a fast,  barycentric refinement-based, Isomanifold Stuffing technique with provable guarantees on simplex quality. In the present work, we develop a general and potentially fast technique that automatically creates stencils in $\mathbb{R}^d$ without the need for expensive geometric predicates.
In addition, we provide a rigorous analysis of intersections between hyperplanes and simplices in $\mathbb{R}^d$; as well as analyzing the properties of the \SRBD~procedure which is the \emph{cornerstone} of our approach.  We leave a detailed investigation of ambient simplex quality to future work.

In what follows, we briefly summarize the contributions of the present work.

\subparagraph{Contributions of the current work}

\begin{description}
    \item[\Cref{sec:intersection_classified}] 
        We provide a general classification procedure for intersections between a hyperplane and a $d$-simplex embedded in $\mathbb{R}^d$. Here, the hyperplane serves as a local approximation for the smooth manifold.
    
    \item[\Cref{sec:general_barycentric_refinement}] 
        We provide the first formal definition of \reduced~barycentric decomposition (\RBD) in terms of \emph{contraction data}.
        Moreover,
        we provide  requirements on contraction data which guarantee the formation of positive-volume simplices. 

    \item[\Cref{sec:theoretical_results}] 

        We quantify the geometric probabilities of  intersections between a hyperplane and a $d$-simplex embedded in $\mathbb{R}^d$.  In addition, we prove that \SRBD s are capable of representing all possible non-degenerate intersections.
        %in the ambient triangulation. 

    \item[\Cref{sec:numerical_results}] 
        We perform numerical experiments using the Isomanifold Stuffing procedure, and demonstrate for the first time that the $d$-volumes of the  constrained triangulations converge towards the analytically-expected volumes at a rate of 2nd order (or better).
\end{description}

\section{Intersection classification} \label{sec:intersection_classified}

In this section, we provide a framework for classifying plane-simplex intersections in $\mathbb{R}^d$. We note that related work on intersection classification appears in~\cite{bhaniramka2000isosurfacing,guo2021ftk,min2003simplicial,onosato2014weaving}. 

\begin{figure}[ht!]
    \centering
    \includegraphics[trim={5cm 6cm 5cm 7cm}, clip, width=0.55\textwidth]{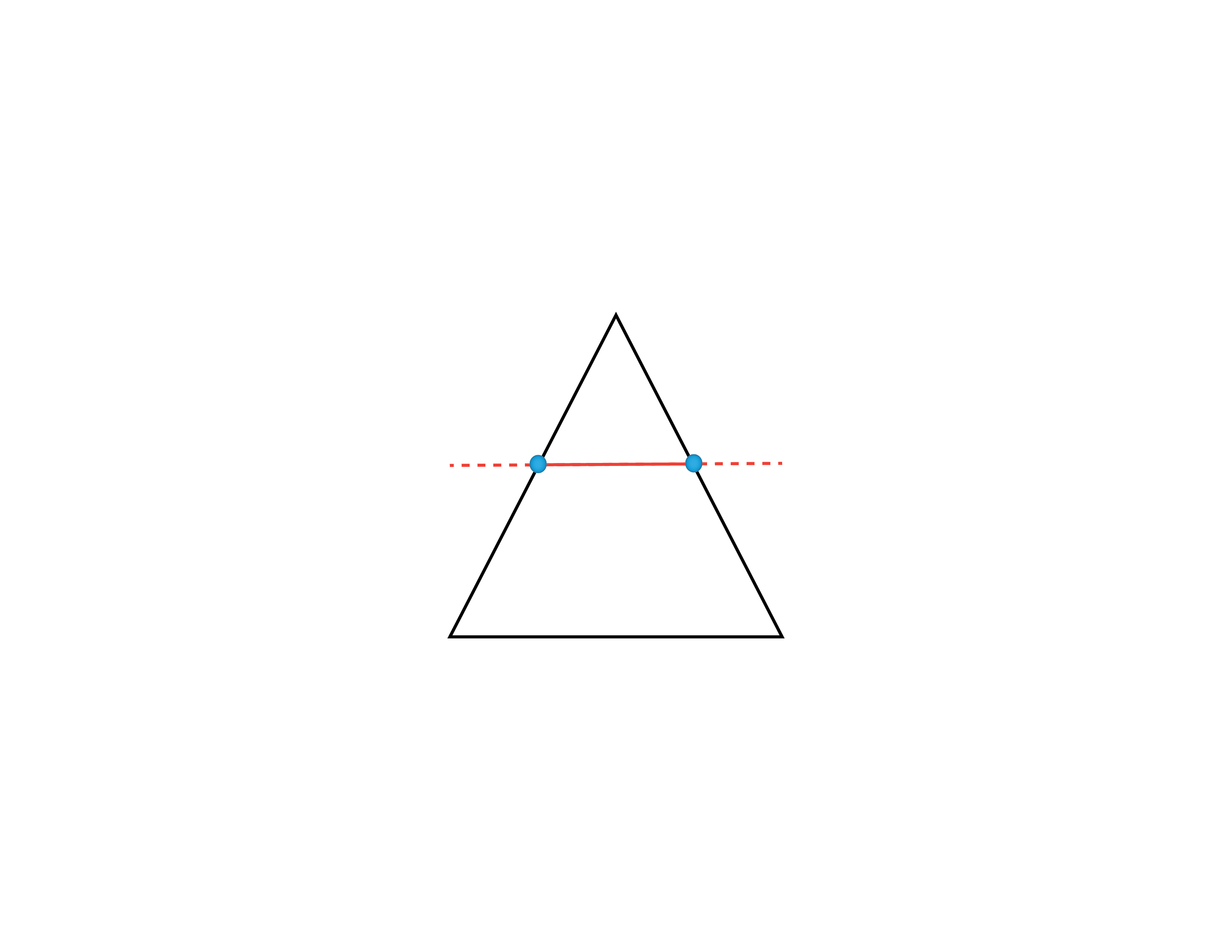}
    \caption{The non-degenerate intersection case for $d=2$.}
    \label{fig:EdgeEdge_2D}
\end{figure}

\begin{figure}[ht!]
    \centering
    \begin{subfigure}[t]{0.4\textwidth}
        \centering
        \includegraphics[trim={7cm 4cm 7cm 5cm}, clip,width=1.0\textwidth]{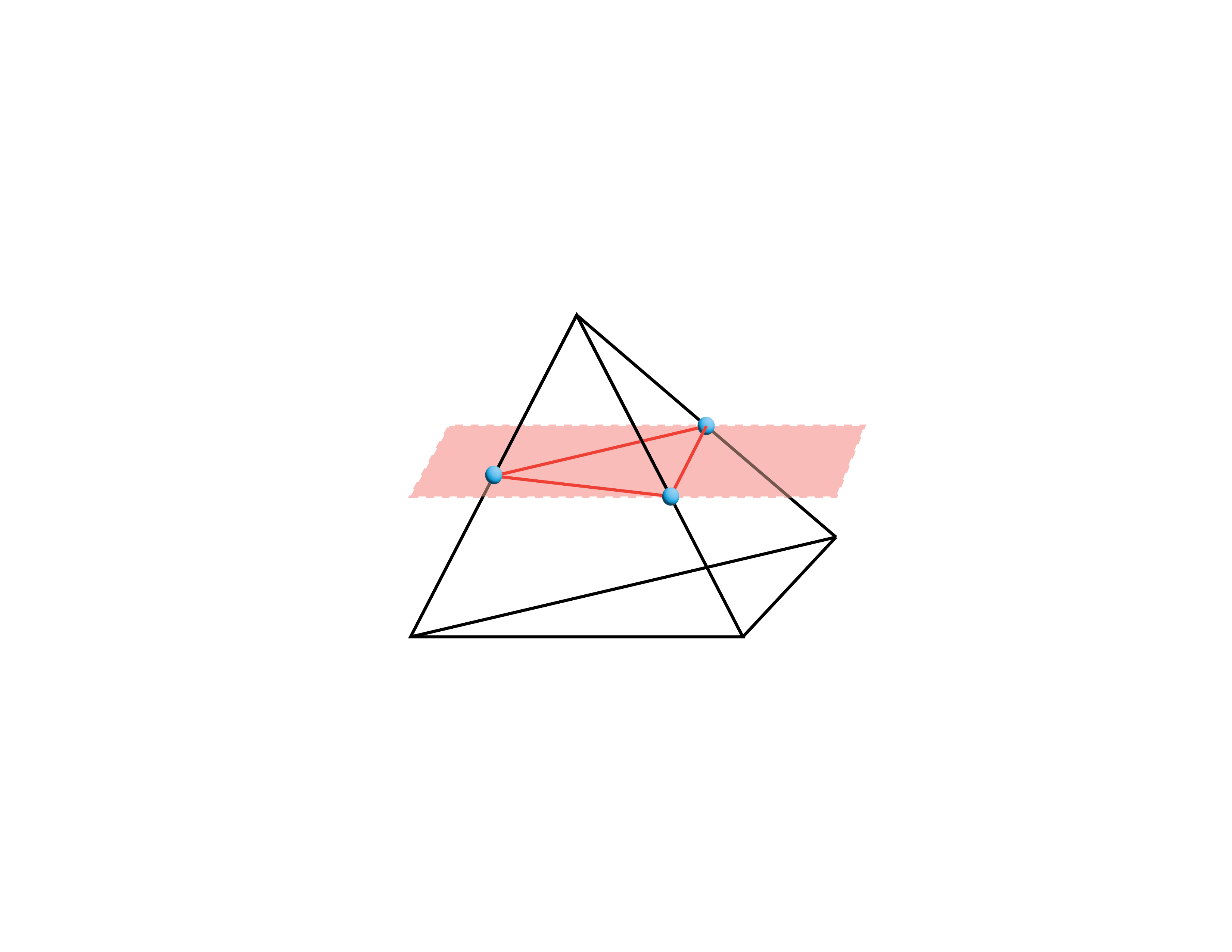}
    \end{subfigure}%
    ~
    \begin{subfigure}[t]{0.4\textwidth}
        \centering
        \includegraphics[trim={7cm 4cm 7cm 5cm}, clip,width=1.0\textwidth]{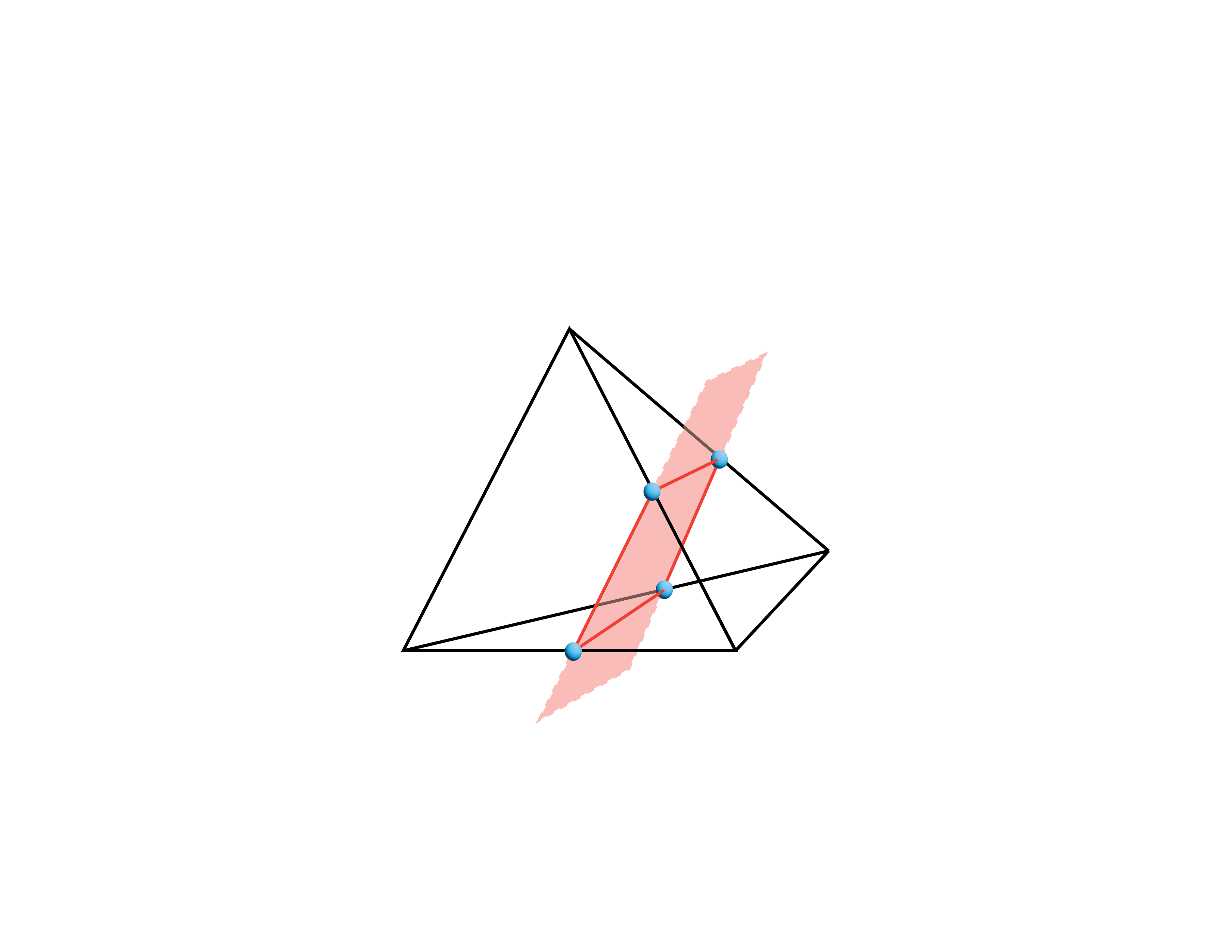}
    \end{subfigure}
    \caption{The non-degenerate intersection cases for $d=3$.}
    \label{fig:3D_NonDegen_Cases}
\end{figure}

\begin{figure}[ht!]
    \centering
    \begin{subfigure}[t]{0.36\textwidth}
        \centering
        \includegraphics[trim={7cm 4cm 7cm 5cm}, clip,width=1.0\textwidth]{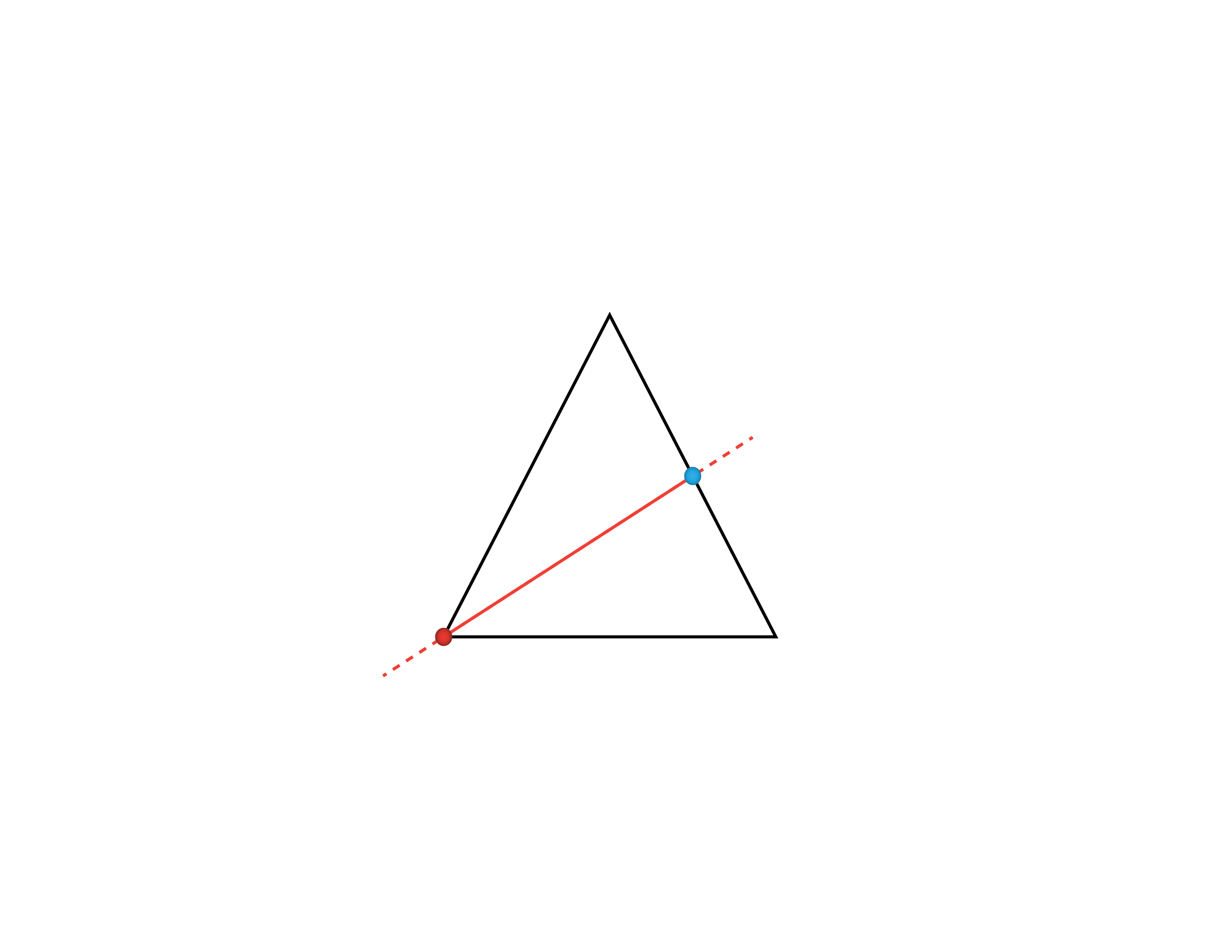}
    \end{subfigure}\hspace{-1.1cm}
    ~
    \begin{subfigure}[t]{0.36\textwidth}
        \centering
        \includegraphics[trim={7cm 4cm 7cm 5cm}, clip,width=1.0\textwidth]{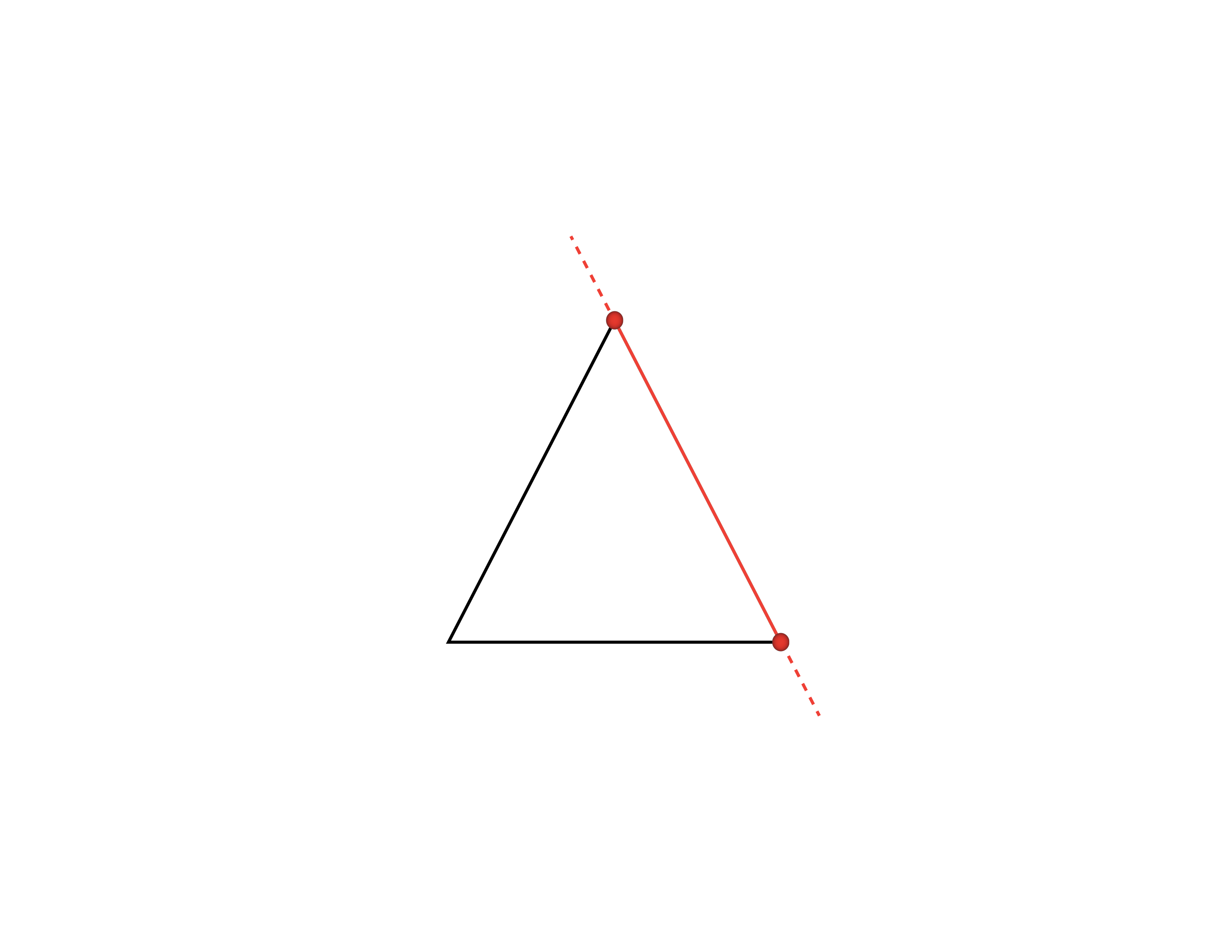}
    \end{subfigure}\hspace{-0.7cm}
    %\\[-7.0ex]
    \begin{subfigure}[t]{0.36\textwidth}
        \centering
        \includegraphics[trim={7cm 4cm 7cm 5cm}, clip,width=1.0\textwidth]{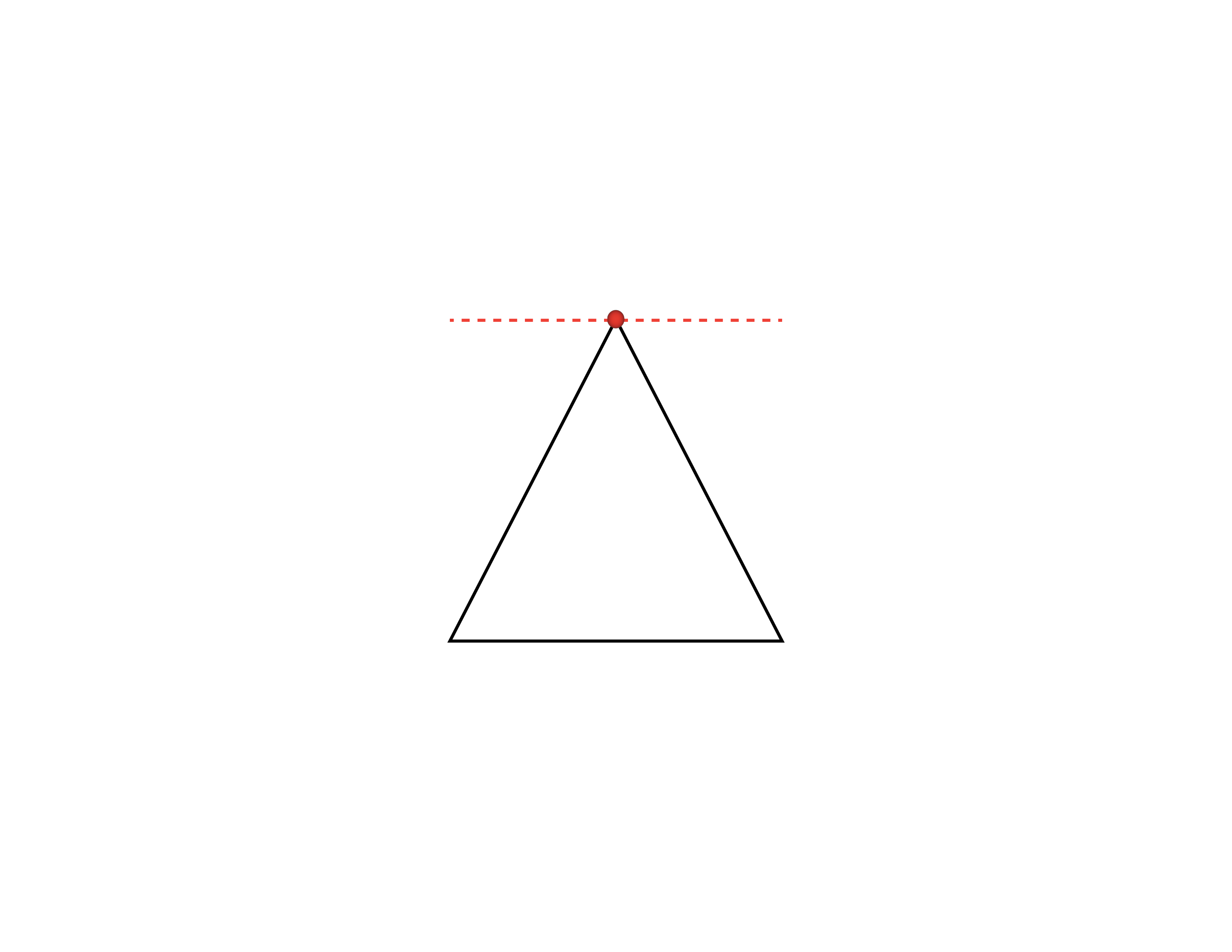}
    \end{subfigure}
    \caption{The degenerate intersection cases for $d=2$.}
    \label{fig:2D_Degen_Cases}
\end{figure}

\begin{figure}[ht!]
    \centering
    \begin{subfigure}[t]{0.33\textwidth}
        \centering
        \includegraphics[trim={7cm 3.5cm 5.5cm 3.25cm}, clip,width=1.0\textwidth]{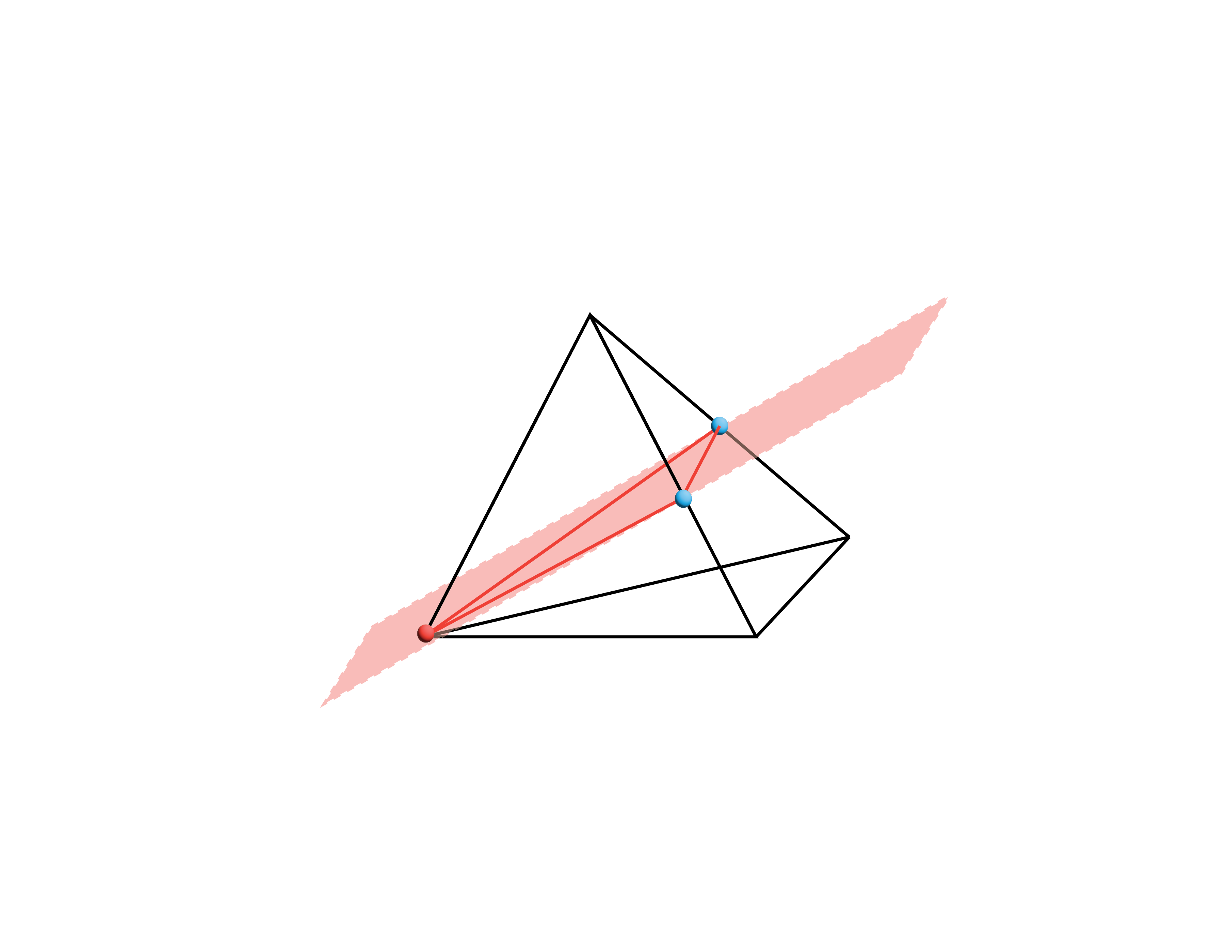}
    \end{subfigure}%
    \begin{subfigure}[t]{0.33\textwidth}
        \centering
        \includegraphics[trim={7cm 3.5cm 5.5cm 3.25cm}, clip,width=1.0\textwidth]{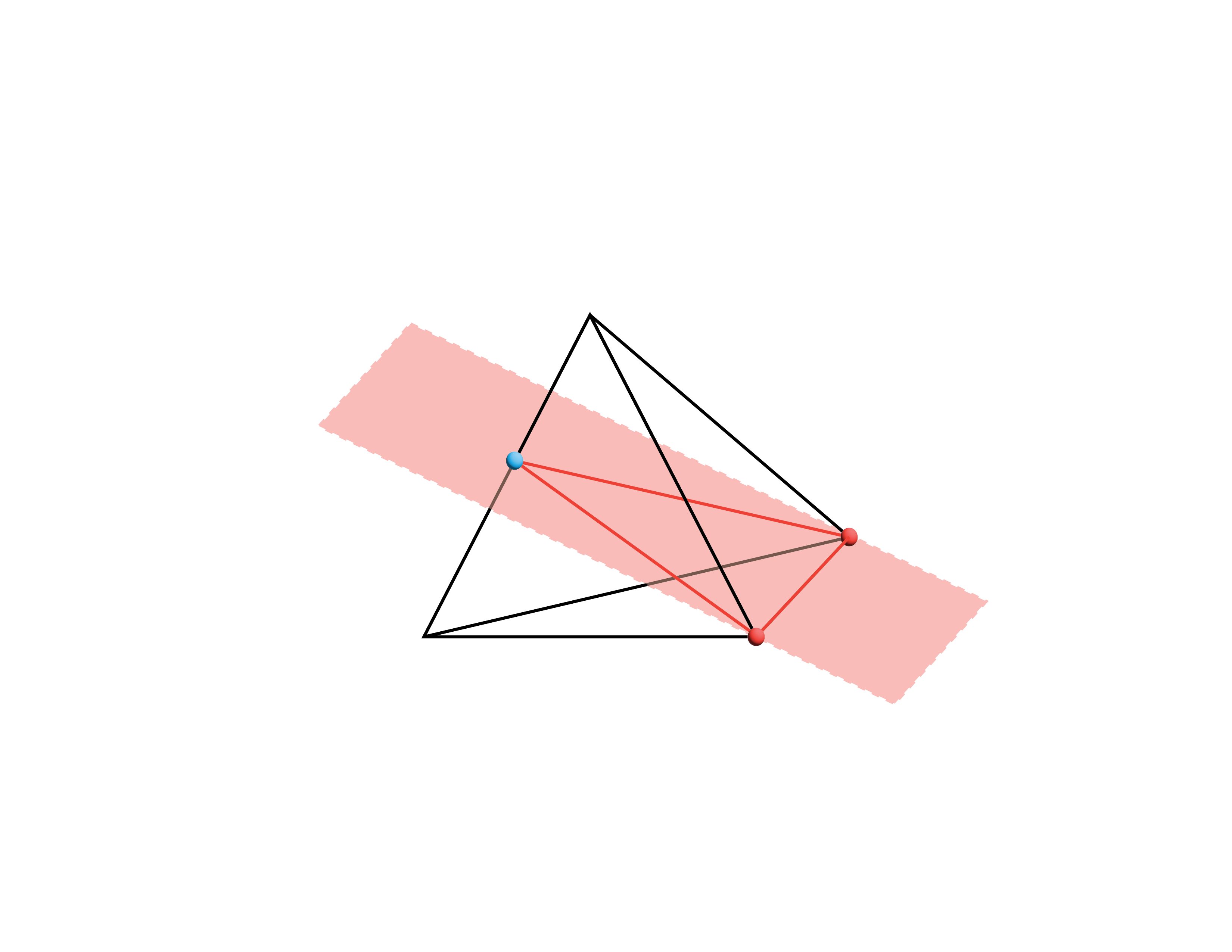}
    \end{subfigure}
    \begin{subfigure}[t]{0.33\textwidth}
        \centering
        \includegraphics[trim={7cm 3.5cm 5.5cm 3.25cm}, clip,width=1.0\textwidth]{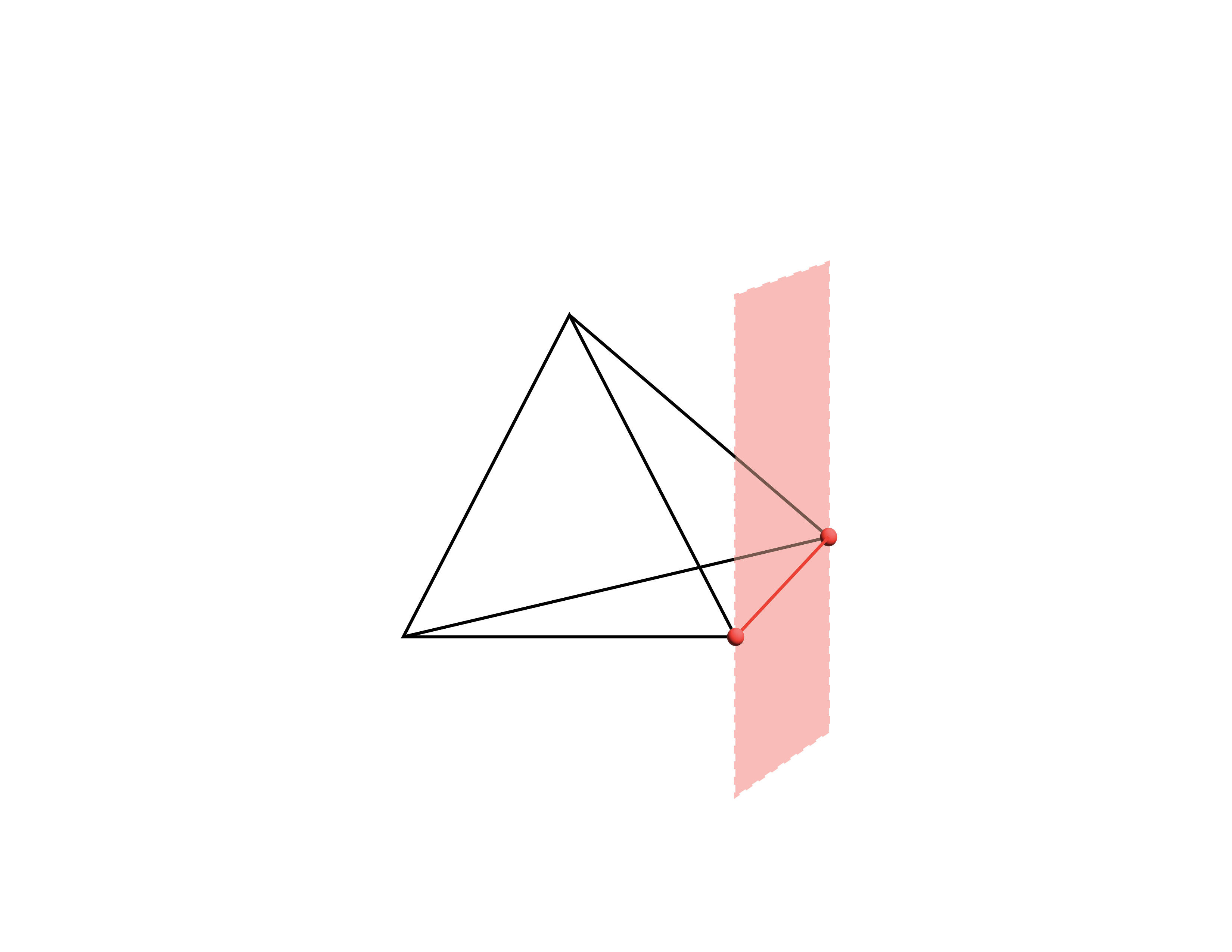}
    \end{subfigure}
    %\\[-1.0ex]
    \begin{subfigure}[t]{0.33\textwidth}
        \centering
        \includegraphics[trim={7cm 3.5cm 5.5cm 3.25cm}, clip,width=1.0\textwidth]{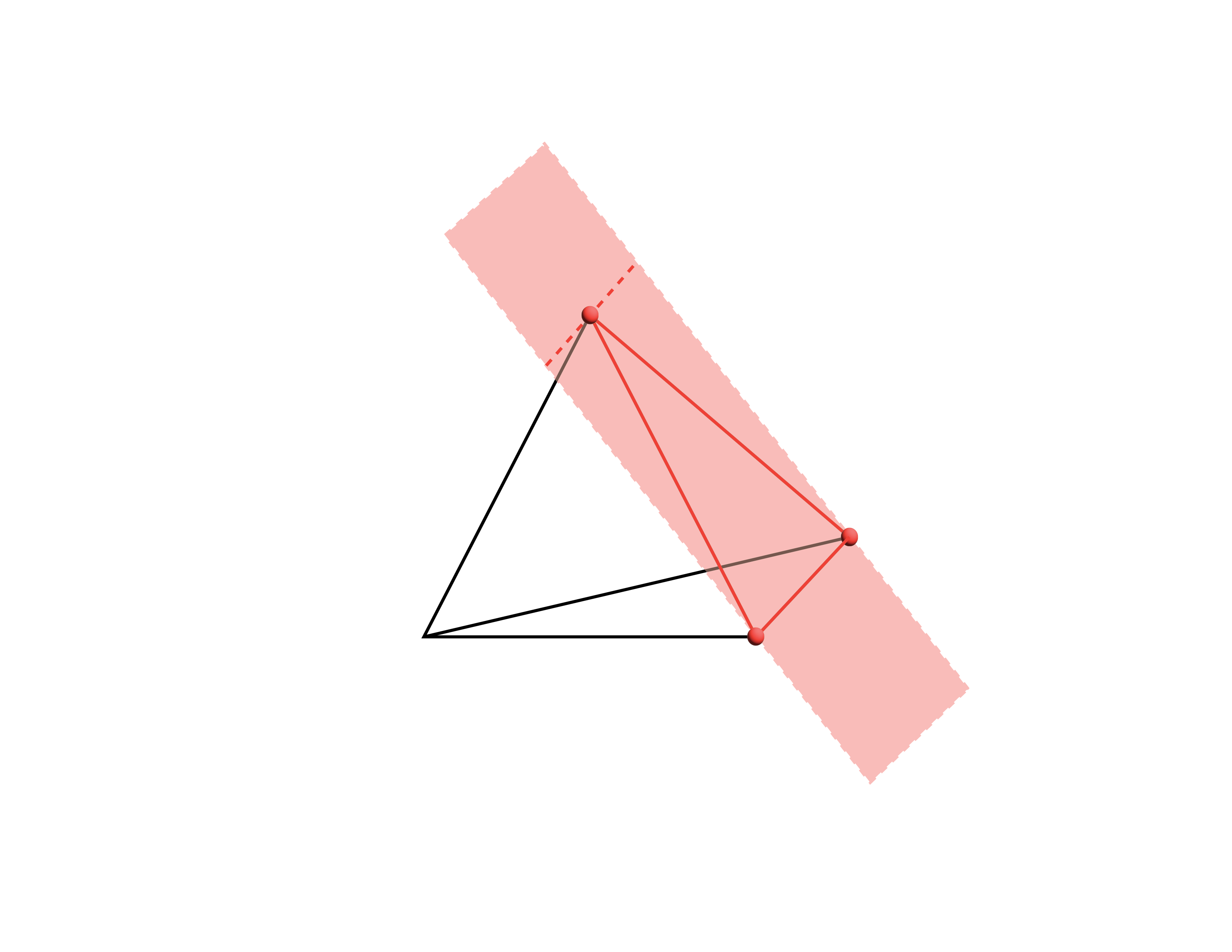}
    \end{subfigure}%
    ~
    %\\[0.0ex]
    \begin{subfigure}[t]{0.4\textwidth}
        \centering
        \includegraphics[trim={4.5cm 4.5cm 5.5cm 0cm}, clip,width=1.0\textwidth]{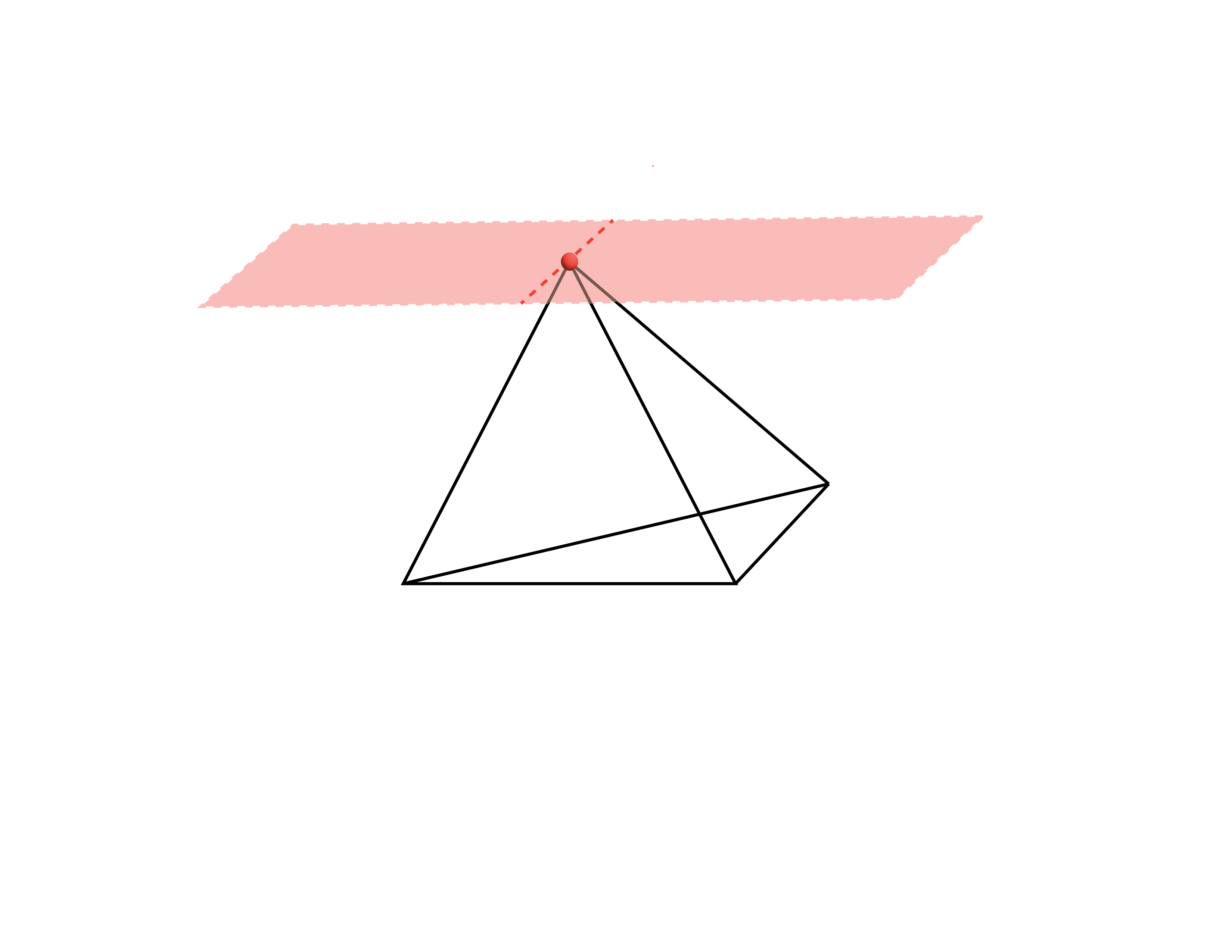}
    \end{subfigure}
    %\\[-10ex]
    \caption{The degenerate intersection cases for $d=3$.}
    \label{fig:3D_Degen_Cases}
\end{figure}

We begin by considering the intersection between a plane of codimension 1 and a $d$-simplex, $\sigma$, embedded in $\mathbb{R}^d$. We note that a plane of codimension 1 is merely a $(d-1)$-dimensional hyperplane.  
When the plane intersects $\sigma$, it does so at one or more intersection points. In some cases, these intersection points may be collocated (may overlap) with the vertices of $\sigma$. Based on this observation, we consider two distinct types of intersections: 

%\vspace{12pt}

\begin{itemize}
    \item \emph{Non-degenerate intersections:} intersections where  none of the intersection points are collocated with the vertices of $\sigma$  (e.g.,~see Figures~\ref{fig:EdgeEdge_2D} and \ref{fig:3D_NonDegen_Cases}). Under these circumstances, all of the intersection points reside in the interiors of the edges of $\sigma$.
    \vspace{6pt}
    \item \emph{Degenerate intersections:} intersections where one or more of the intersection points are collocated with one or more of the vertices of $\sigma$ (e.g.,~see Figures~\ref{fig:2D_Degen_Cases} and \ref{fig:3D_Degen_Cases}). 
\end{itemize}

\subsection{Non-degenerate intersections}
\label{subsubsec:non-degenerate_intersections}

\begin{figure}[ht!]
    \centering
    \includegraphics[trim={0cm 0cm 0cm 0cm}, clip, width=0.6\textwidth]{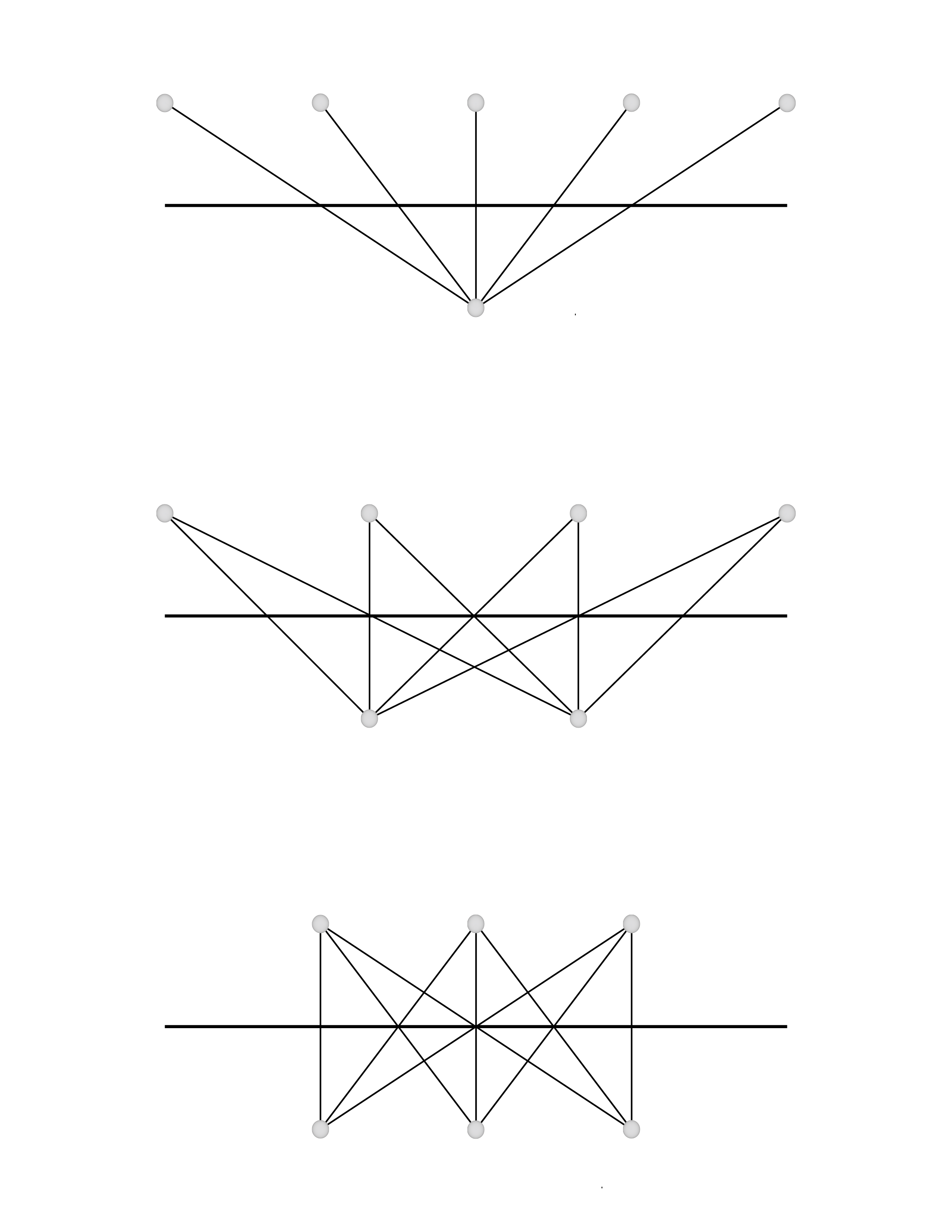}
    \caption{The non-degenerate intersection cases for $d=5$: (1,5), (2,4), and (3,3).}
    \label{fig:5D_NonDegen_Cases}
\end{figure}

Let us first consider the case of non-degenerate intersections. The number of such intersections can be computed by  partitioning the $(d+1)$ vertices of the simplex into `binomial groups', i.e. groups of $(1,d)$, $(2,d-1), \ldots, (d/2, d/2 + 1)$ if $d$ is even, and $(1,d)$, $(2,d-1), \ldots, (\lceil d/2 \rceil,\lceil d/2\rceil)$ if $d$ is odd. For example, when $d = 5$, we partition the six vertices of the 5-simplex into groups of (1,5), (2,4), and (3,3). 
After the groups are identified, we extract a group (e.g.~the group (2,4)), and consider the subgroups  of 2 and 4 vertices. Next, we draw a line separating the subgroups, and draw edges connecting the vertices of the opposing subgroups. Finally, we count the number of times the edges cross the separating line. The edge-crossing number is equivalent to the number of intersections between the plane and the edges of $\sigma$. Figure~\ref{fig:5D_NonDegen_Cases} provides an illustration of our procedure for the case of $d = 5$.

The total number of non-degenerate intersections between a plane and $\sigma$ is given by $\lceil d/2 \rceil$. We can assign numbers to the non-degenerate intersection cases as follows
\begin{align}
    1, 2, \ldots, i, \ldots, \left(\left\lceil \frac{d}{2} \right\rceil -1\right), \left\lceil \frac{d}{2} \right\rceil, \label{i_range}
\end{align}
where $i$ is an index which identifies a specific intersection. For each non-degenerate  intersection, the number of edges crossed (equivalently, the number of intersection points) is given by
\begin{align}
    \ell = i(d+1-i). \label{edges_crossed}
\end{align}
Table~\ref{parks_indexing} summarizes the different non-degenerate intersections in dimensions $d = 1$ to $d = 10$. \emph{Note that all tables appear in \Cref{sec:tables} of the Appendix.}

\subsection{Degenerate intersections}
\label{subsubsec:degenerate_intersections}
 
\begin{figure}[ht!]
    \centering
    \includegraphics[trim={0cm 10cm 0cm 1cm}, clip, width=0.6\textwidth]{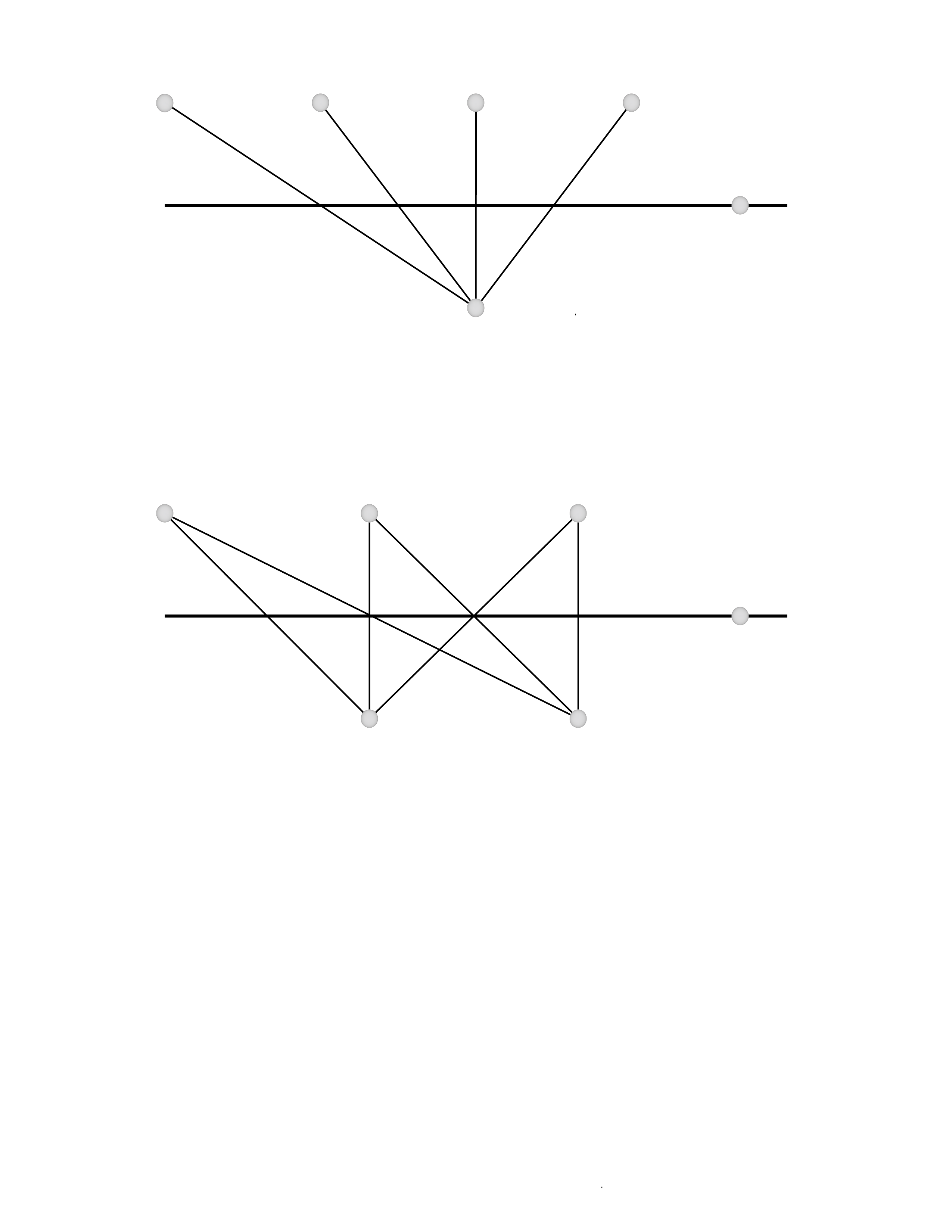}
    \caption{The degenerate intersection cases for $d=5$: (1,4) and (2,3).}
    \label{fig:5D_Degen_Cases}
\end{figure}

Degenerate intersections can be placed into two different categories: (a) those which involve edge crossings, and (b) those which do \emph{not} involve edge crossings. We are uninterested in the latter category of intersections, as they are conforming---in particular, the plane does not pass through the interior of $\sigma$,  but rather the intersection takes place entirely within a face of $\sigma$. 
Therefore, we are principally concerned with degenerate intersections in category (a). These intersections are classified in accordance with the number of vertices and  edges that are crossed by the plane. For example, we can consider the case of $d = 5$, where there are degenerate intersections with $1$, $\ldots$, $4$ vertices crossed. For the case with $1$ vertex crossed, we can compute all possible intersections as follows: we place the crossed vertex on a line, and then partition the remaining vertices into binomial groups of $(1,4)$ and $(2,3)$. We place the subgroups on either side of the line, and then create the edges connecting vertices in opposing subgroups. Upon counting the edges that cross the line, we obtain the edge crossings which are associated with the degenerate intersection. Figure~\ref{fig:5D_Degen_Cases} illustrates this process.

In order to further quantify degenerate intersections in $\mathbb{R}^d$, we consider a plane crossing through $j$ vertices of $\sigma$, where $1 \leq j \leq (d-1)$. In this case, there will be $\left\lceil (d-j)/2 \right\rceil$ different degenerate intersections. We can individually assign numbers to these intersections 
\begin{align*}
    1, 2, \ldots, k, \ldots, \left(\left\lceil \frac{(d-j)}{2} \right\rceil - 1 \right), \left\lceil \frac{(d-j)}{2} \right\rceil.
\end{align*}
Thereafter, we can compute the number of edges crossed for each intersection case $k$ 
\begin{align*}
   m = k(d+1-j-k). 
\end{align*}
Based on the discussion above, each intersection  consists of a plane entering through $m$ edges and exiting through $j$ vertices of $\sigma$. The total number of intersections is given by
\begin{align*}
     \sum_{j=1}^{d-1} \left( \left\lceil \frac{(d-j)}{2} \right\rceil \right) = \left\lceil \frac{(d-1)}{2}  \right\rceil \left( d  - \left\lceil \frac{(d-1)}{2}  \right\rceil \right).
\end{align*}
Tables~\ref{parks_degenerate_ladder} and \ref{parks_degenerate_ladder_2} summarize the degenerate intersections for dimensions $d = 2$ to $d = 10$.

We have studied non-degenerate and degenerate intersections, and predicted the probabilities of their occurrences in \Cref{thm:probabilities_of_nondegenerate_intersections} and \Cref{thm:probabilities_of_nondegenerate_intersections_specific} of Section~\ref{sec:theoretical_results}.  However, prior to this analysis, we discuss the topic of barycentric decomposition (cf.~\Cref{sec:general_barycentric_refinement}, below). 

\section{Barycentric decomposition for boundary recovery}
\label{sec:general_barycentric_refinement}

In this section, we first consider the general case of an $n$-simplex, $\Delta$, embedded in $\mathbb{R}^d$, where $n\leq d$. We define the full barycentric decomposition of this simplex. Thereafter, we examine \reduced~and \shifted-\reduced~barycentric decompositions (which we denote by \RBD s and \SRBD s).  In particular, we develop a \RBD~procedure for the simplex based on contraction data applied to the full barycentric decomposition. We provide theoretical conditions which govern the validity of the resulting decomposition. Next, we conclude the section by narrowing our focus to the case of a $d$-simplex, $\sigma$, intersected by a plane of codimension 1, embedded in $\mathbb{R}^d$. For this particular case, we define a \SRBD~procedure  which is especially suitable for the purpose of continuous boundary recovery. 

\subsection{Barycentric decomposition}
\label{subsec:preliminaries_barycentric_subdivision}

\begin{figure}[ht!]
    \centering
    \includegraphics[trim={2cm 5cm 0cm 5cm}, clip, width=0.9\textwidth]{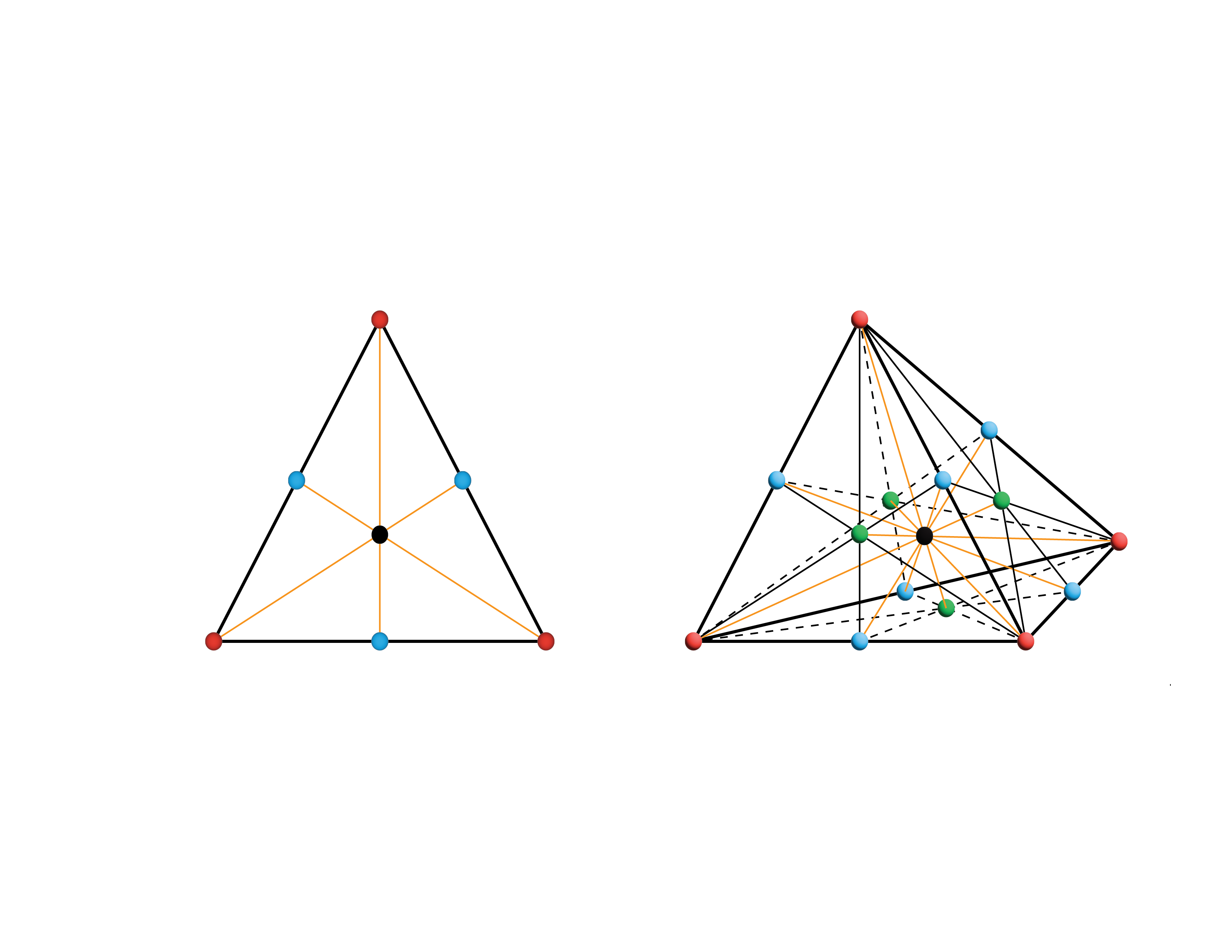}
    \caption{The barycentric decomposition of a simplex for $n=2$ (left) and $n=3$ (right). Red nodes represent the vertices of the macro-simplex, blue nodes represent the edge barycenters, green nodes represent face barycenters, and black nodes represent the barycenter of the macro-simplex.}
    \label{fig:Standard}
\end{figure}

We consider the $n$-simplex $\Delta$ and denote its barycentric decomposition by $\mathrm{Bar}(\Delta)$. 
The $n$-subsimplices of the decomposition can be obtained by identifying a sequence of faces $F_{0} \subset F_{1} \subset \cdots \subset F_{m} \subset \cdots \subset F_{n} = \Delta$, where $\mathrm{dim}(F_m) = m$, computing the barycenter of each face, $\left\{c_{F_0}, c_{F_1}, \ldots, c_{F_m}, \ldots, c_{F_n} \right\}$, and then taking the convex hull. 
If we consider all possible face sequences, then we obtain a total of 
\begin{align*}
    N_n = (n+1)!,
\end{align*}
$n$-subsimplices. Table~\ref{tab:standard_barycentric} displays the number of subsimplices in $n = 1$ to $n = 10$ dimensions. Figure~\ref{fig:Standard} shows illustrations of barycentric decompositions for $n = 2$ and $n = 3$.

\subsection{\Reduced~barycentric decomposition (RBD) and contraction data}
\label{subsec:contraction_data_for_customization}

The concept of \RBD~is defined throughout the literature (see e.g.~\cite{avramidi2026edge,Sakai2020}), and corresponds to barycentric refinement which only decomposes a subset of the simplex's faces. In this section, we create custom \RBD s by contracting the full barycentric decomposition, and we derive a criterion under which the resulting simplicial complex is free of zero-volume simplices.

\subsubsection{Definition of contraction data}
\label{subsubsec:definition_contraction_data}

In accordance with  \Cref{subsec:preliminaries_barycentric_subdivision}, let $\Delta$ be an $n$-simplex embedded in $\mathbb{R}^d$, with vertices $V(\Delta)=\{v_{i_0},v_{i_1},\dots,v_{i_{n}}\}$. Recall each barycenter is denoted by $c_{F_k}$, where $0 \leq k \leq n$, and
\begin{align*}
c_{F_{k}} = v_{i_0,i_1,\dots,i_k} = \frac{v_{i_0} + v_{i_1}  + \cdots + v_{i_k}}{k+1}.
\end{align*}

\begin{definition}
    \label{eq:contraction_data}
    Let us introduce \emph{contraction data} for a $n$-simplex $\Delta$, which is given by the following collection of maps $C = \left\{ C_{1}, C_{2}, \ldots, C_{k}, \ldots, C_{n} \right\}$ where
    \begin{align*}
        \nonumber &C_{1}\colon \big\{ (i_0,i_1) \mid 0\leq i_0< i_1\leq n\big\} \to \{0,\dots,n\} \cup \{\mathbf{False}\}, \\[1.0ex]
        \nonumber &\qquad \qquad \vdots \\[1.0ex]
        \nonumber &C_{k}\colon \big\{ (i_0,i_1, \ldots, i_k) \mid 0\leq i_0< i_1 < \cdots < i_k \leq n\big\} \to \{0,\dots,n\} \cup \{\mathbf{False}\}, \\[1.0ex]
        \nonumber &\qquad \qquad \vdots \\[1.0ex]
        &C_{n}\colon \big\{ (i_0,i_1, \ldots, i_{n}) \mid 0\leq i_0< i_1 < \cdots < i_{n} \leq  n\big\} \to \{0,\dots,n\} \cup \{\mathbf{False}\}.
    \end{align*}
    Here, 
    \begin{align*}
       \nonumber  &C_{1}(i_0,i_1)\in \{i_0,i_1,\mathbf{False}\}, \\[1.0ex]
        \nonumber &\qquad \qquad \vdots 
        \\[1.0ex]
        \nonumber &C_{k}(i_0,i_1,\ldots,i_k)\in \{i_0,i_1,\ldots,i_k,\mathbf{False}\}, \\[1.0ex]
        \nonumber &\qquad \qquad \vdots \\[1.0ex]
        &C_{n}(i_0,i_1,\ldots,i_{n})\in \{i_0,i_1,\ldots,i_{n},\mathbf{False}\}.
    \end{align*}
    Note that the value $C_{k}(i_0,i_1,\ldots, i_k)=i_0$ or $i_1,\ldots, i_k$ means that the barycenter $v_{i_0,i_1,\ldots,i_k}$ is contracted onto $v_{i_0}$ or $v_{i_1}, \ldots, v_{i_k}$, while $C_{k}(i_0,i_1,\ldots, i_k)=\mathbf{False}$ means that $v_{i_0,i_1,\ldots,i_k}$ is not contracted, and is left unmodified. Next, we define $C(F)$ for $F \subset \Delta$ as follows  
    \begin{align*}
        C(F)=
        \begin{cases}
            v_{i_r}, & C_{k}(i_0,i_1,\ldots, i_k)=i_r, \qquad 0 \leq r \leq k, \qquad 0 \leq k \leq n, \\
            \mathbf{False}, & C_{k}(i_0,i_1,\ldots, i_k)=\mathbf{False}.
        \end{cases}
    \end{align*}
    We can also define the barycenter map $\mathcal{V}_C(c_F) = C(F)$ if $C(F) \neq \mathbf{False}$ and $\mathcal{V}_C(c_F)= c_F$ otherwise.
    The contraction data is not guaranteed to generate simplices with non-zero volumes. Therefore, if we apply the map $\mathcal{V}_C$  to  $\mathrm{Bar}(\Delta)$, we must discard all such simplices. We define the complex $\mathrm{Bar}(\Delta,C)$ as the simplicial complex generated by
    the remaining $n$-simplices.

    We note that the map $C_0$ is not explicitly defined above. We let $C_0(i) = i$ (each $0$-face is trivially fixed onto itself).
    %In addition, in what follows we denote contraction data $C$ acting on the index tuples of $F$ where $F \subset \Delta$, followed by application of the vertex map $\mathcal{V}_C$, as simply $C(F)$.
\end{definition}

\begin{figure}[ht!]
    \centering
    \begin{subfigure}{1\textwidth}
        \centering
        \includegraphics[width=.49\textwidth]{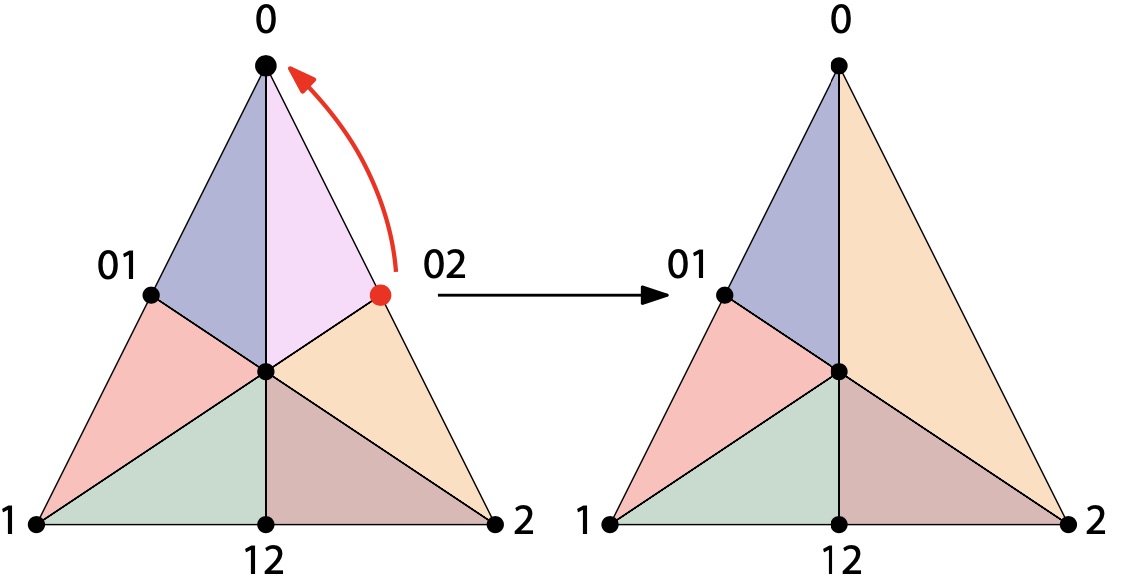}
        \hfill
        \includegraphics[width=.49\textwidth]{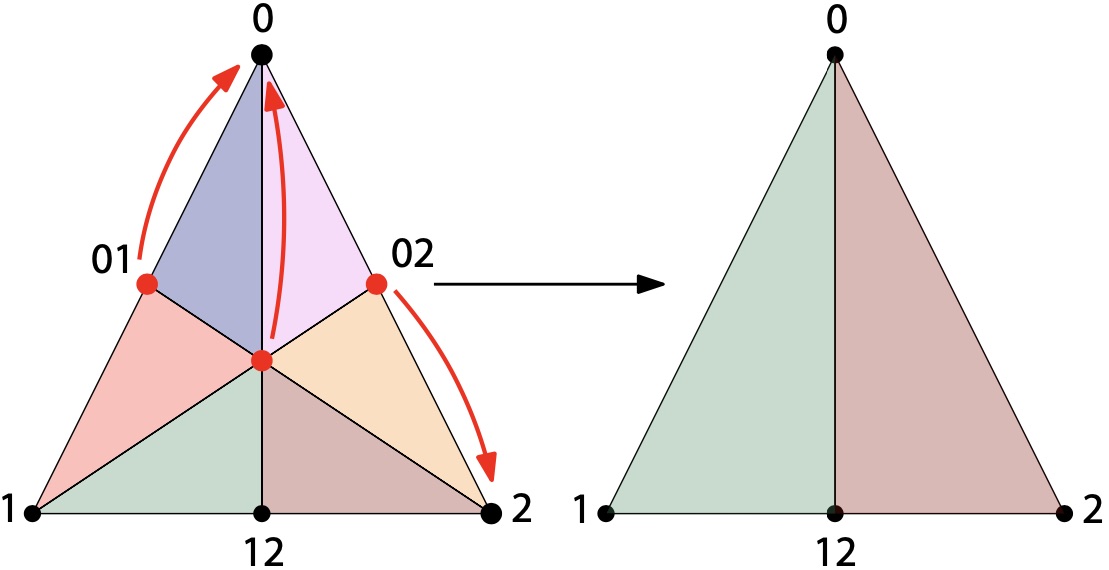}
        \subcaption{
            Admissible contraction data.
            The contracted complexes are naturally embedded in $\mathbb{R}^d$.
        }
        % \label{subfig:admissible_contraction_data_1}
    \end{subfigure}%
    \\
    \begin{subfigure}{1\textwidth}
        \centering
        \includegraphics[width=.49\textwidth]{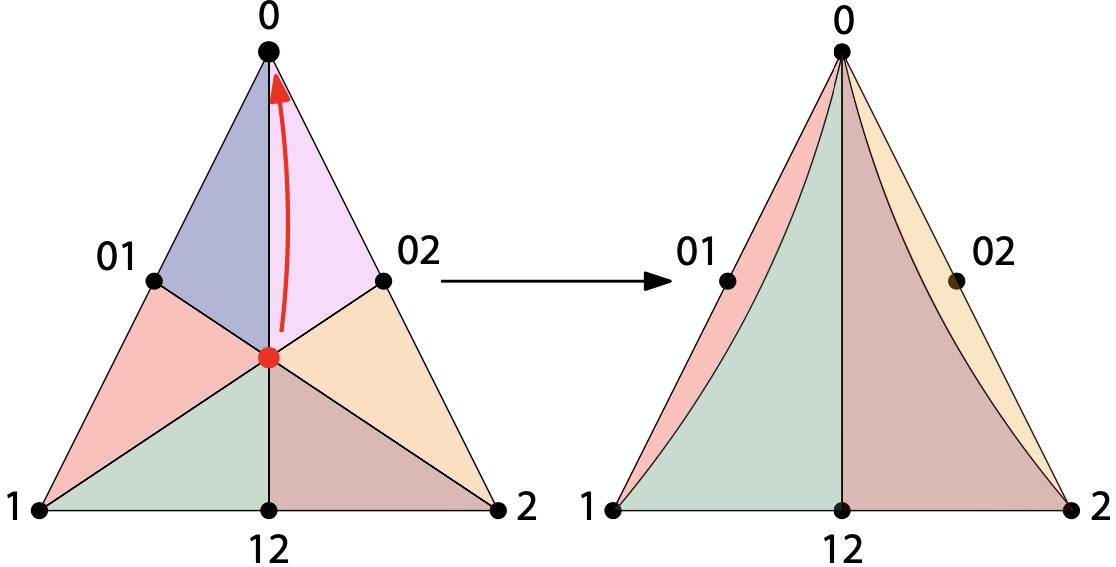}
        \subcaption{
            Non-admissible contraction data.
            The red and yellow triangles become degenerate
        }
        \label{subfig:admissible_contraction_data_2}
    \end{subfigure}%
    \caption{
        Contraction data may not always produce a simplicial complex with non-zero volumes. 
        }
    % \label{fig:admissible_contraction_data}
\end{figure}

One may consider the specific example of contraction data applied to a barycentric refinement of a triangle $\left\{v_{i_0},v_{i_1},v_{i_2}\right\}$. Contracting only the three-fold barycenter $v_{i_0,i_1,i_2}$ of  $\Delta$ would yield zero-volume simplices. Namely, the simplices $\left\{v_{i_0},v_{i_1},v_{i_0,i_1}\right\}$ and $\left\{v_{i_0},v_{i_2},v_{i_0,i_2}\right\}$ have zero volume; see \Cref{subfig:admissible_contraction_data_2} for an illustration.

\subsubsection{Admissibility of contraction data}
\label{subsubsec:admissibility_contraction_data}

\subparagraph{Criterion}

We consider a $n$-dimensional simplex $\Delta$, contraction data $C = \left\{ C_{1}, C_{2}, \ldots, C_{n} \right\}$, and the associated complex $\mathrm{Bar}(\Delta,C)$ of \Cref{eq:contraction_data}.
The next definition provides a simple criterion to ensure the embeddability of the complex.

\begin{definition}%[Admissible contraction data]
    \label{def:admissible_contraction_data}
    Contraction data $C = \left\{ C_{1}, C_{2}, \ldots, C_{n} \right\}$ is said to be \emph{admissible} if, for every face $F \subset \Delta$ of dimension $k$, $1\leq k \leq n$, and every vertex $v\in\Delta$,
    \[
        C_k(F) = v \implies \forall G \text{ such that } v\in G \subset F,\; C_\ell(G) \neq \mathbf{False}
        \quad(\text{where } \ell=\dim G).
    \]
    Equivalently, every face $G\subset F$ containing the contracted vertex $C_k(F)$ must be contracted.
\end{definition}

\begin{proposition}[Proof p.\pageref{proof:admissible_contraction_data_criterion}]
    \label{lem:admissible_contraction_data_criterion}
    Let $\Delta$ be a $n$-simplex embedded in $\mathbb{R}^d$ and $C = \left\{ C_{1}, C_{2}, \ldots, C_{n} \right\}$ be admissible contraction data.
    Then, the complex $\mathrm{Bar}(\Delta,C)$ is naturally embedded~in~$\mathbb{R}^d$.
\end{proposition}

\subparagraph{Independence on the selected vertices}

Consider two admissible contraction data $C,C'$ on $\Delta$ whose contracted faces are identical.
That is, for every $F\subset \Delta$,
\[
    C(F) = \mathbf{False} \iff C'(F) = \mathbf{False}.
\]
A priori, the resulting complexes $\mathrm{Bar}(\Delta,C),\mathrm{Bar}(\Delta,C')$ may not coincide.
The following result shows that they do.
Said differently, the \RBD~only depends on which faces are~contracted. 

\begin{lemma}[Proof p.\pageref{proof:independence_choice_vertices}]
    \label{lem:independence_choice_vertices}
    If $C,C'$ are admissible and share the same contracted faces, then 
    \[
        \mathrm{Bar}(\Delta,C)=\mathrm{Bar}(\Delta,C').
    \]
\end{lemma}

\subsection{\Shifted-\reduced~barycentric decomposition (\SRBD)} \label{reduced_section_simple}

The concept of \shifted~barycentric decomposition (\SBD)~appears in several places (see e.g.~\cite{govindan2026neill,ordin2000generalized}) and corresponds to refinement which is combinatorially equivalent to barycentric refinement; however, the split point locations are allowed to reside in general (non-barycentric) positions. In this section, we consider  \SRBD, which combines aspects of \RBD~and \SBD. 

\subsubsection{Formulation}

\begin{figure}[ht!]
    \centering
    \includegraphics[trim={0cm 0cm 0.5cm 0cm}, clip, width=0.8\textwidth]{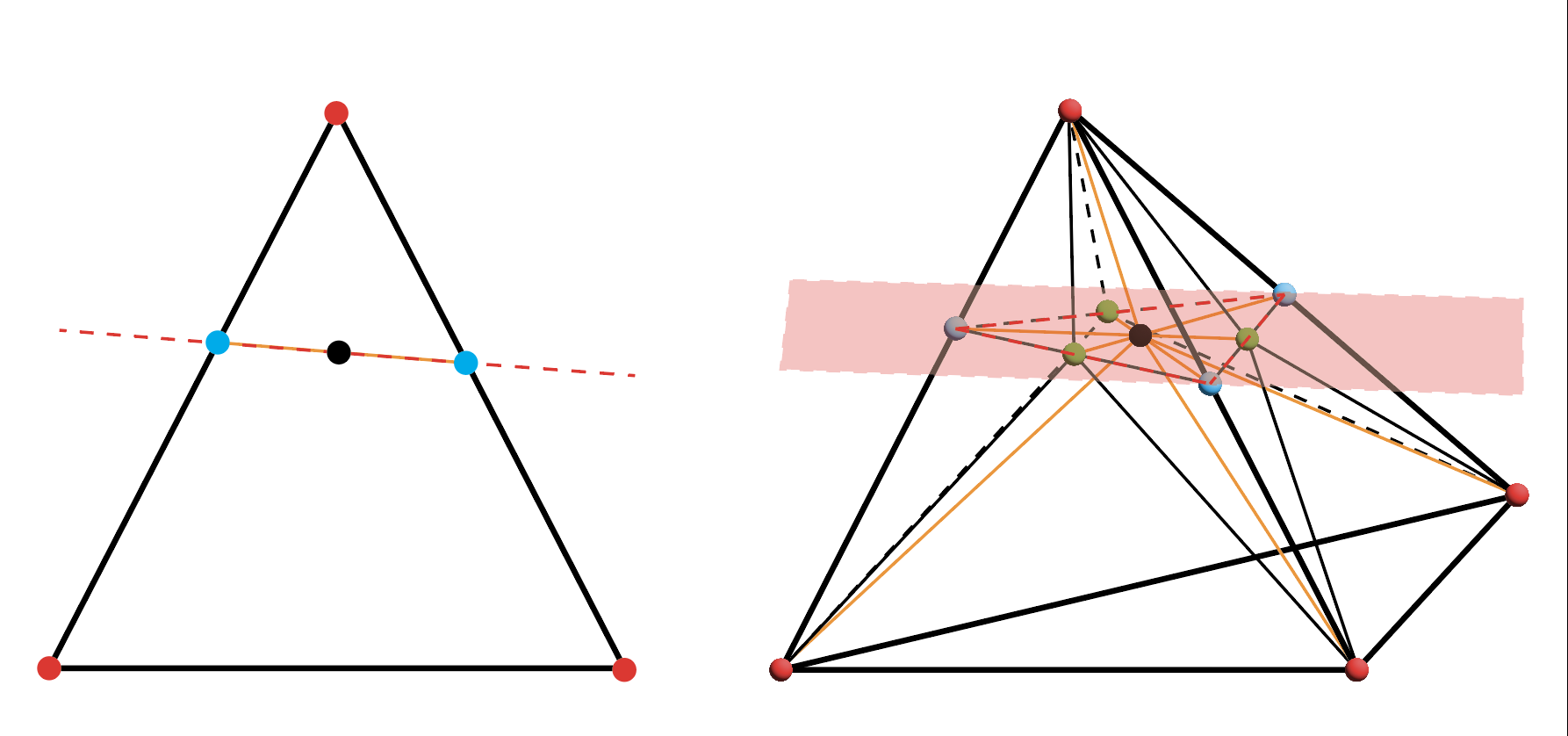}
    \caption{The \SRBD~of a simplex for $d=2$ (left) and $d=3$ (right). Red nodes represent the vertices of the macro-simplex, blue nodes represent the edge barycenters, green nodes represent face barycenters, and the black nodes represent the barycenter of the macro-simplex.}
    \label{fig:ShiftedReduced}
\end{figure}

Consider the non-degenerate intersection of a $d$-simplex $\sigma$ with a plane of codimension 1, embedded in $\mathbb{R}^d$. One may execute the full barycentric decomposition on $\sigma$, and then perform contractions on the faces which are \emph{not} crossed by the intersecting plane. Thereafter, one may shift the barycenters of the faces which \emph{are} crossed by the intersecting plane, such that they reside in the plane. In this way, \SRBD~partitions $\sigma$ into two sets of subsimplices which reside on either side of the plane. Figure~\ref{fig:ShiftedReduced} shows examples of \SRBD~for $d = 2$ and $d=3$.
The process of performing \SRBD~on $\sigma$ is described in more technical detail below.

Consider the contraction data for the $k$-faces, $\widehat{F}_{k,\ione} \subset \sigma$, that \emph{are not} crossed by the plane
\begin{align*}
    \widehat{C}_{k} &= \left\{ \widehat{C}_{k,1}, \widehat{C}_{k,2}, \ldots,  \widehat{C}_{k,\ione}, \ldots, \widehat{C}_{k,\Ione} \right\},
\end{align*}
where $\ione$ is the face number $1 \leq \ione \leq \Ione$, and
\begin{align*}
    \widehat{C}_{k,\ione}(i_0,i_1, \ldots, i_{k}) \in \left(i_0,i_1, \ldots , i_{k} \right), \qquad v_{i_0}, v_{i_1}, \ldots, v_{i_k} \subset \widehat{F}_{k,\ione}.
\end{align*}
Furthermore, the contraction data for the $k$-faces, $\widecheck{F}_{k,\itwo} \subset \sigma$, that \emph{are} crossed by the plane is
\begin{align*}
    \widecheck{C}_{k} &= \left\{ \widecheck{C}_{k,1}, \widecheck{C}_{k,2}, \ldots,  \widecheck{C}_{k,\itwo}, \ldots, \widecheck{C}_{k,\Itwo} \right\},
\end{align*}
where $\itwo$ is the face number $1 \leq \itwo \leq \Itwo$, and
\begin{align*}
    \widecheck{C}_{k,\itwo}(i_0,i_1, \ldots, i_{k}) = \mathbf{False}, \qquad v_{i_0}, v_{i_1}, \ldots, v_{i_k} \subset \widecheck{F}_{k,\itwo}.
\end{align*}
Note that 
\begin{align*}
    \Ione + \Itwo = \binom{d+1}{k+1}.  
\end{align*}
Finally, the contraction data for all $k$-faces is given by
\begin{align*}
    C_{k} = \widehat{C}_{k} \cup \widecheck{C}_{k}.
\end{align*}
Once contractions have been performed, we shift the remaining barycenters into the plane. 

\begin{remark}
     \SRBD~can be modified to treat degenerate intersection cases. In particular, one may introduce \emph{virtual} vertices, which are collocated with vertices of $\sigma$ that are crossed by the plane. Topologically speaking, virtual vertices can be treated like intersection points which are associated with any of the non-crossed edges that emanate from each crossed vertex of $\sigma$. Thereafter, \SRBD~can be applied to the set of all vertices and intersection points. Once the decomposition is complete, all subsimplices with zero volumes can be removed.

    In an alternative fashion, degenerate intersection cases can be completely avoided if the point perturbation technique from~\cite{boissonnat2021triangulating} is employed.
\end{remark}

\subsubsection{Counting result for non-degenerate intersections}

\begin{lemma} [Proof p.\pageref{proof:shifted_reduced_barycentric_counter}] \label{lem:shifted_reduced_barycentric_counter}
    The number of subsimplices $N_{i,d}$ in the \shifted-\reduced~barycentric decomposition of a $d$-simplex $\sigma$, is given by the following formula when $i = 1$
    \begin{align}
        N_{1,d} = d N_{1,d-1} + 1,
    \end{align}
    where we recall that $i$ is the non-degenerate intersection type. In addition, when $i \geq 2$
    \begin{align}
        N_{i,d} = i N_{i-1,d-1} + (d+1-i) N_{i,d-1}.
    \end{align}
    Here,
    \begin{align}
        N_{1,1} = 2, \qquad N_{i,2(i-1)} = N_{i-1,2(i-1)}.
    \end{align}
    The formulas (above) have been evaluated, and the results are summarized in   Table~\ref{tab:shifted_reduced_barycentric} for dimensions $d = 1$ to $d =10$. 
\end{lemma}

\section{Theoretical results}
\label{sec:theoretical_results}

In this section, we perform detailed analysis in order to determine the geometric probabilities of intersection between a randomly-oriented\footnote{By randomly-oriented, we mean that the terminal point of the normal vector of the plane is \emph{uniformly distributed} on the surface of the sphere in $\mathbb{R}^d$.} hyperplane and a $d$-simplex. Thereafter, we perform additional analysis on hyperplane arrangements, and demonstrate that \SRBD~is capable of representing all intersections between the hyperplane and simplex. 

\subsection{Probabilities of non-degenerate intersections}

In this section, we determine the probabilities of non-degenerate intersections.

\begin{theorem}[Proof p.\pageref{proof:probabilities_of_nondegenerate_intersections}]
    \label{thm:probabilities_of_nondegenerate_intersections}
    Suppose that a randomly orientated plane of codimension 1 intersects the regular $d$-simplex $\sigma$, and creates a non-degenerate intersection of type $i$. Such intersections are \emph{not} equally likely, as the probabilities of the intersections depend on $i$. In particular, the probabilities $P_i$ for types  $1 \leq i \leq \lceil d/2 \rceil$ are given by the following linear system 
    \begin{align}
        &P_{1} + P_{2} + \cdots + P_{i} + \cdots + P_{\lceil d/2 \rceil} = 1, \label{probability_sum} \\[1.0ex]
       &P_1 N_{2,1}  + P_2 N_{2,2}  + \cdots + P_i N_{2,i}  + \cdots + P_{\lceil d/2 \rceil} N_{2,\lceil d/2 \rceil} = E_2, \label{expect_one} \\[1.0ex]
       %&P_1 N_{2,1}  + P_2 N_{2,2}  + \cdots + P_i N_{2,i}  + \cdots + P_{\lceil d/2 \rceil} N_{2,\lceil d/2 \rceil} = E_2, \\[1.0ex]
       \nonumber &\qquad \qquad \vdots \\[1.0ex]
       &P_1 N_{s,1}  + P_2 N_{s,2}  + \cdots + P_i N_{s,i}  + \cdots + P_{\lceil d/2 \rceil} N_{s,\lceil d/2 \rceil} = E_s, \\[1.0ex]
       \nonumber &\qquad \qquad \vdots \\[1.0ex]
       &P_1 N_{S,1}  + P_2 N_{S,2}  + \cdots + P_i N_{S,i}  + \cdots + P_{\lceil d/2 \rceil} N_{S,\lceil d/2 \rceil} = E_{S}, \label{expect_S}
    \end{align}
    where 
    \begin{align}
        E_s = \binom{d+1}{s+1} \frac{ \mathbb{B}_{d-1}( F_s)}{\mathbb{B}_{d-1}(\sigma)}, \label{face_cut_expectation}
    \end{align}
    is the expected number of $s$-faces which are cut by the plane, $2 \leq s \leq S$, $S = 2 \lfloor (d - 1)/2 \rfloor$, $s$ is even, and where
    \begin{align}
        N_{s,i} &= \binom{d+1}{s+1} - \binom{d+1-i}{s+1} - \binom{i}{s+1},
        \label{actual_cuts}
    \end{align}
    is the actual number of $s$-faces which are cut by the plane. Here,
    \begin{align}
        \mathbb{B}_{d-1}(F_s) &=  \frac{\Gamma\left(\frac{d}{2} \right)}{\Gamma\left(\frac{d+1}{2} \right)} \mathbb{E}\left(M_{s+1}\right), \qquad
        \mathbb{B}_{d-1}(\sigma) =  \frac{\Gamma\left(\frac{d}{2} \right)}{\Gamma\left(\frac{d+1}{2} \right)} \mathbb{E}\left(M_{d+1}\right), \label{mean_widths}
    \end{align}
    are the \emph{mean widths} of the face $F_s \subset \sigma$ and the $d$-simplex $\sigma$, respectively, where
    \begin{align}
        \mathbb{E}\left(M_{s+1}\right) = \frac{s+1}{\sqrt{2\pi}} \int_{-\infty}^{\infty} x \exp(-x^2/2) \left[ \frac{1}{\sqrt{2\pi}} \int_{-\infty}^{x} \exp(-t^2/2) dt  \right]^s dx,\label{gaussian_integral}
    \end{align}
    is the standard Gaussian integral.
\end{theorem}

\begin{remark}
    The probabilities, $P_i$, from Theorem~\ref{thm:probabilities_of_nondegenerate_intersections}, are given in Table~\ref{tab:probabilities}, for $d = 2$ to $d = 10$. One observes that the intersections of type $i = 1$ are always the most common.
\end{remark}

\subsection{Probabilities of degenerate intersections}

In this section, we determine the probabilities of degenerate intersections. We first introduce a supporting lemma, and then obtain the main result governing degenerate intersections.

\begin{lemma}[Proof p.\pageref{proof:probabilities_of_degenerate_intersections}]
    \label{thm:probabilities_of_degenerate_intersections}
    Suppose that a randomly orientated plane of codimension 1 intersects $j$ vertices of the regular $d$-simplex $\sigma$, where $1\leq j \leq (d-1)$. Then, the probability of the plane intersecting any other part of the simplex is given by
    \begin{align}
        P_{j} = 1 - V\left(F_{d-j},\frac{1}{j+1}\right) \frac{\Gamma\left(\frac{d-j+1}{2} \right)}{\pi^{\frac{d-j+1}{2}}},
    \end{align}
    where $V\left(F_{d-j},\frac{1}{j+1}\right)$
    % %
    % \begin{align}
    %     V\left(F_{d-j},\frac{1}{j+1}\right),
    % \end{align}
    % %
    is the \emph{parameterized volume} of a spherical $(d-j)$-simplex, see~Section~\ref{sec:spherical_simplex} of the Appendix. 
\end{lemma}

\begin{remark}
    The probabilities, $P_j$, from Lemma~\ref{thm:probabilities_of_degenerate_intersections}, are given in Table~\ref{tab:conditional_probabilities}, for $d = 2$ to $d = 10$. One observes that the conditional probabilities increase with $d$.
\end{remark}

\begin{theorem}[Proof p.\pageref{proof:probabilities_of_nondegenerate_intersections_specific}]
    \label{thm:probabilities_of_nondegenerate_intersections_specific}
    Suppose that a randomly orientated plane of codimension 1 goes through $j$ vertices of the regular $d$-simplex, $\sigma$, and creates a degenerate intersection of type $k$. The probabilities $P_{j,k}$ for types  $1 \leq k \leq \lceil (d-j)/2 \rceil$ are given by the following linear system 
    \begin{align}
        &P_{j,1} + P_{j,2} + \cdots + P_{j,k} + \cdots + P_{j,\lceil (d-j)/2 \rceil} = P_j, \label{probability_sum_new} \\[1.0ex]
       &P_{j,1} N_{2,j,1}  + P_{j,2} N_{2,j,2}  + \cdots + P_{j,k} N_{2,j,k}  + \cdots + P_{j,\lceil (d-j)/2 \rceil} N_{2,j,\lceil (d-j)/2 \rceil} = E_{j,2}, \label{expect_one_new} \\[1.0ex]
       \nonumber &\qquad \qquad \vdots \\[1.0ex]
       &P_{j,1} N_{s,j,1}  + P_{j,2} N_{s,j,2}  + \cdots + P_{j,k} N_{s,j,k}  + \cdots + P_{j,\lceil (d-j)/2 \rceil} N_{s,j,\lceil (d-j)/2 \rceil} = E_{j,s}, \\[1.0ex]
       \nonumber &\qquad \qquad \vdots \\[1.0ex]
       &P_{j,1} N_{S,j,1}  + P_{j,2} N_{S,j,2}  + \cdots + P_{j,k} N_{S,j,k}  + \cdots + P_{j,\lceil (d-j)/2 \rceil} N_{S,j,\lceil (d-j)/2 \rceil} = E_{j,S}, \label{expect_S_new}
    \end{align}
    where 
    \begin{align}
        E_{j,s} = \binom{d+1-j}{s+1}  \left[ 1 - V\left(F_{s},\frac{1}{j+1}\right) \frac{\Gamma\left(\frac{s+1}{2} \right)}{\pi^{\frac{s+1}{2}}} \right], \label{face_cut_expectation_new}
    \end{align}
    is the expected number of $s$-faces which are cut by the plane, $2 \leq s \leq S$, $S = 2 \lfloor (d - j - 1)/2 \rfloor$, $s$ is even, and where
    \begin{align}
        N_{s,j,k} &= \binom{d+1-j}{s+1} - \binom{d+1-j-k}{s+1} - \binom{k}{s+1},
        \label{actual_cuts_degenerate}
    \end{align}
    is the actual number of $s$-faces which are cut by the plane.
\end{theorem}

\begin{remark}
    The probabilities, $P_{j,k}$, from Theorem~\ref{thm:probabilities_of_nondegenerate_intersections_specific}, are given in Tables~\ref{tab:parks_degenerate_ladder_probabilities} and \ref{tab:parks_degenerate_ladder_proabilities_2}, for $d = 2$ to $d = 10$. 
\end{remark}

\subsection{\SRBD~analysis}

\label{subsec:intersection_suitability}
In this section, we demonstrate that certain hyperplane arrangements are not suitable for representing all types of intersections between the simplex and hyperplane, for general $d$. This is the case, for example, for a consistently ordered CFK decomposition. On the other hand, standard barycentric decomposition of a triangulation is not associated with a hyperplane arrangement\footnote{If we divide a cube into six tetrahedra, and then perform barycentric refinement on the tetrahedra, the planes associated with this refinement will not be consistently parallel between tetrahedra.}, and \SRBD~\emph{is} capable of representing the desired intersections.

Recall, that the non-degenerate intersection between a hyperplane and $d$-simplex in $\mathbb{R}^d$ is a polytope, whose vertices are the intersection points. The precise point of intersection does not matter for the topology, but which edges are intersected is important. We say that if two planes intersect the same edges of a simplex, then they have the same combinatorics. 

\begin{proposition}[Proof p.\pageref{proof:hyperplane_arrangement_counting}]
    \label{prop:hyperplane_arrangement_counting}
    Consider a hyperplane arrangement with a polynomial number of families of hyperplanes whose cells are simplices. Then, for sufficiently high dimension, there are intersections of hyperplanes (which are not parallel to the hyperplanes of the arrangement) with the simplices that do not have the combinatorics of an intersection of a hyperplane parallel to one of the hyperplanes in the arrangement.
\end{proposition}

\begin{remark} The number of families of parallel hyperplanes in CFK triangulations is $d(d+1)/2$, see e.g. Sections 2.2.2 and 2.2.3 of~\cite{boissonnat2023tracing}.
\end{remark} 

\begin{remark}
    We note that the intersection of a hyperplane with a simplex is triangulated by the \SRBD, as constructed in~\cite[Chapter IVB, Sections 19 and 20]{whitney1957geometric}, cf.~\cite{boissonnat2021triangulating}. The number of combinatorially different intersections between the plane and the simplex is exponential in the dimension, which is compatible with the number of subsimplices in the \SRBD, which is factorial in the dimension.
\end{remark}

\section{Numerical experiments} \label{sec:numerical_results}
In this section, we evaluate the proposed Isomanifold Stuffing algorithm, and demonstrate its ability to build constrained triangulations for moderately complex geometries. In particular, we evaluate a simplified form of the algorithm which consists of: 1) construction of CFK triangulations, 2) identification of intersection points between the triangulations and the domain boundary, and 3) continuous boundary recovery with a \SRBD~procedure. We have omitted the point-perturbation procedure of~\cite{boissonnat2021triangulating} for the sake of expediency, and to demonstrate the robustness of the approach in its absence.
 
\begin{figure}[ht!]
    \centering
    
    % --- Top Row ---
    \begin{subfigure}[b]{0.31\textwidth}
        \centering
        \includegraphics[width=\textwidth]{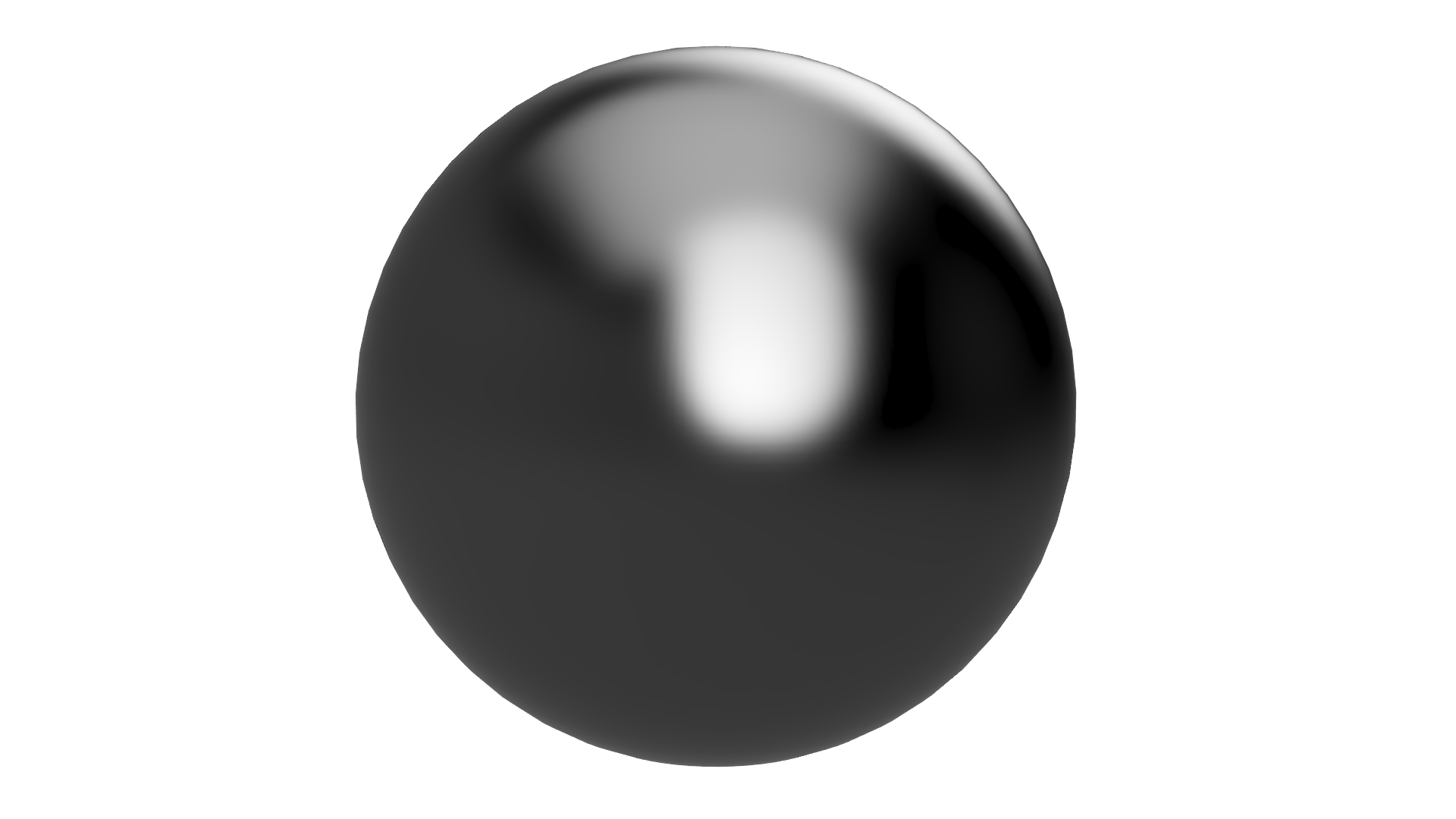}
        \label{fig:sphere_01}
    \end{subfigure}
    \hfill
    \begin{subfigure}[b]{0.31\textwidth}
        \centering
        \includegraphics[width=\textwidth]{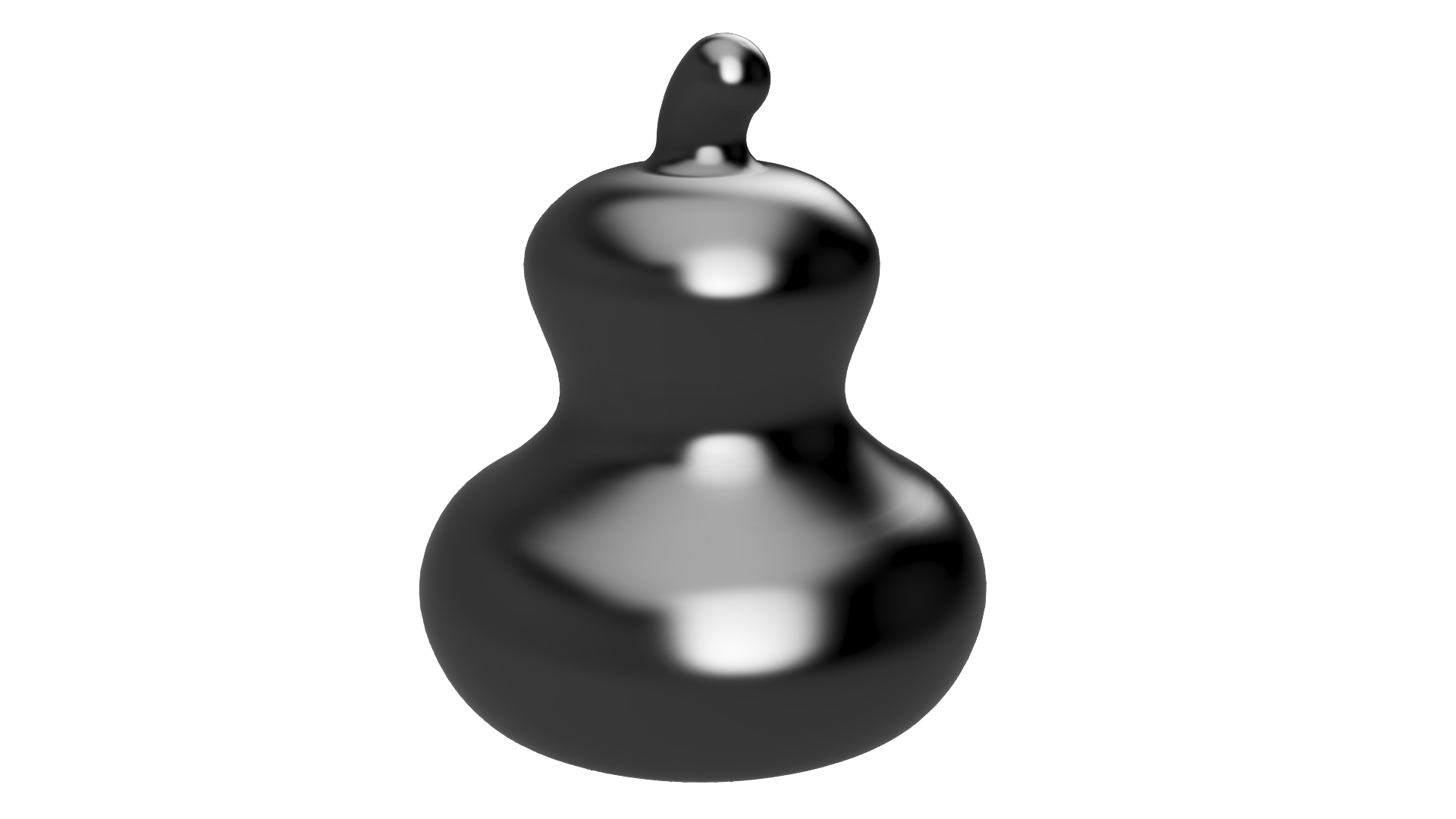}
        \label{fig:gourd_01}
    \end{subfigure}
    \hfill
    \begin{subfigure}[b]{0.31\textwidth}
        \centering
        \includegraphics[width=\textwidth]{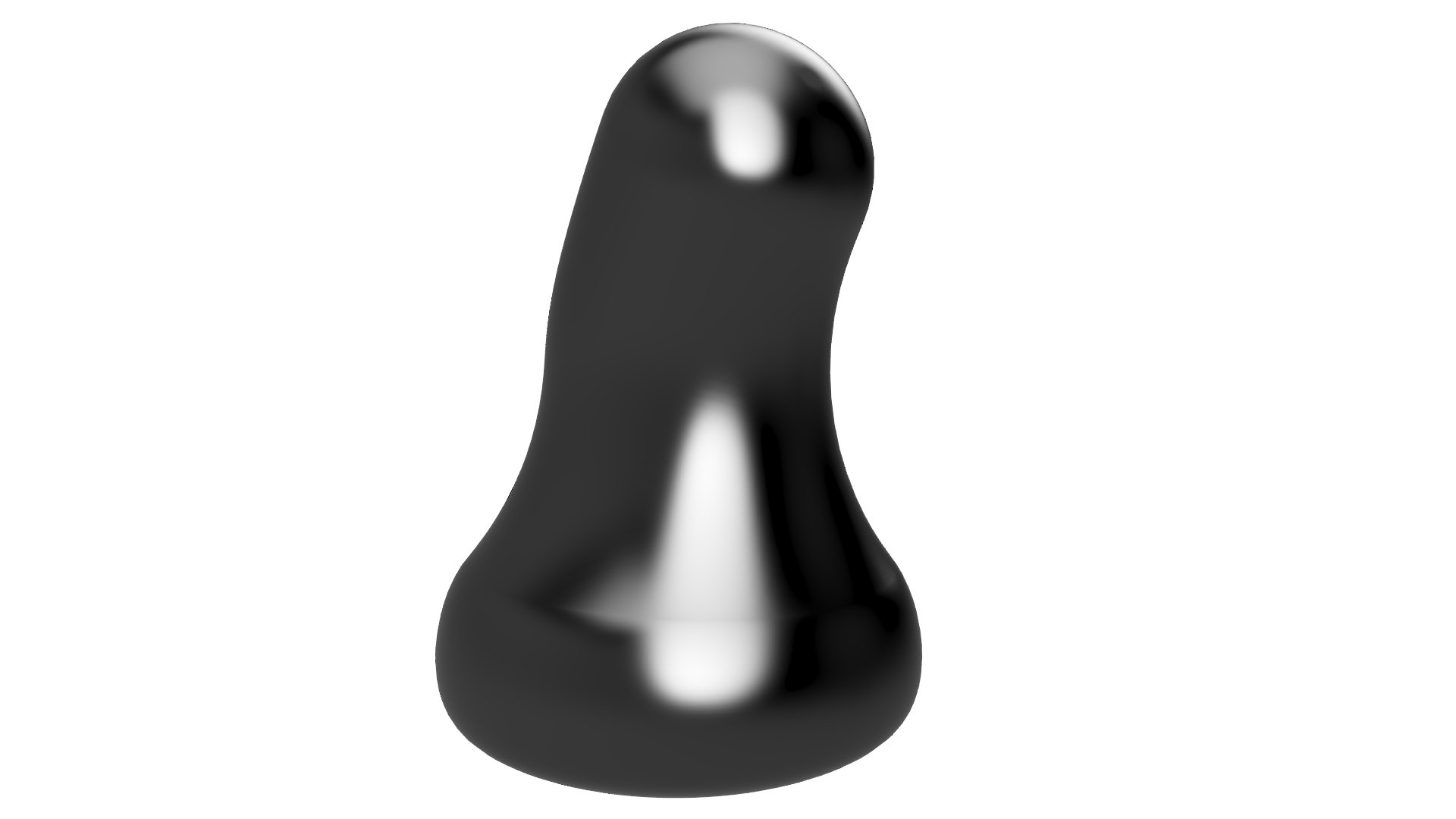}
        \label{fig:gourd_04}
    \end{subfigure}
    
     \vspace{1em} % Adds vertical spacing between the two rows

    % --- Bottom Row ---
    \begin{subfigure}[b]{0.31\textwidth}
        \centering
        \includegraphics[width=\textwidth]{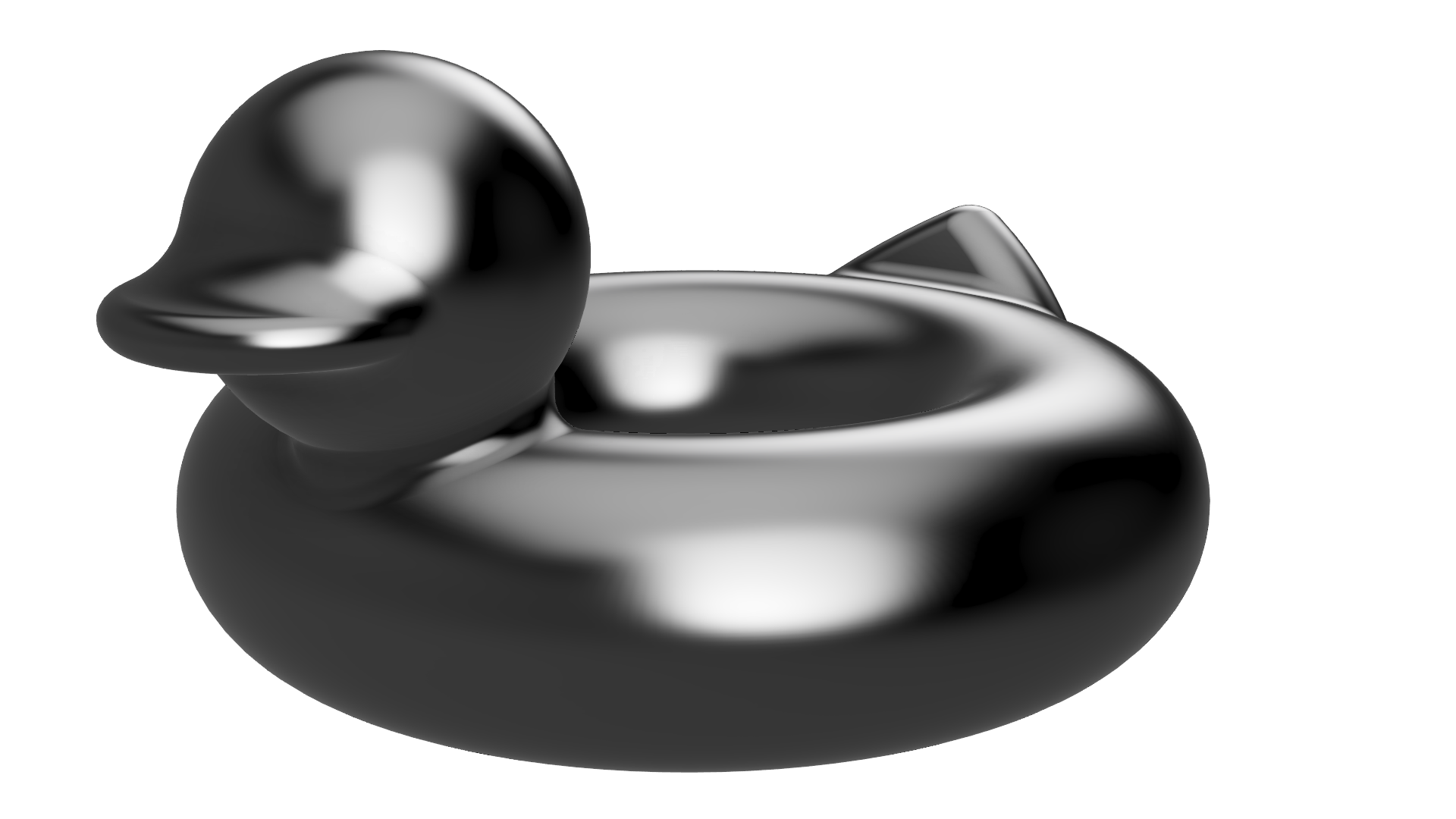}
        \label{fig:rubberduck_01}
    \end{subfigure}
    \hfill
    \begin{subfigure}[b]{0.31\textwidth}
        \centering
        \includegraphics[width=\textwidth]{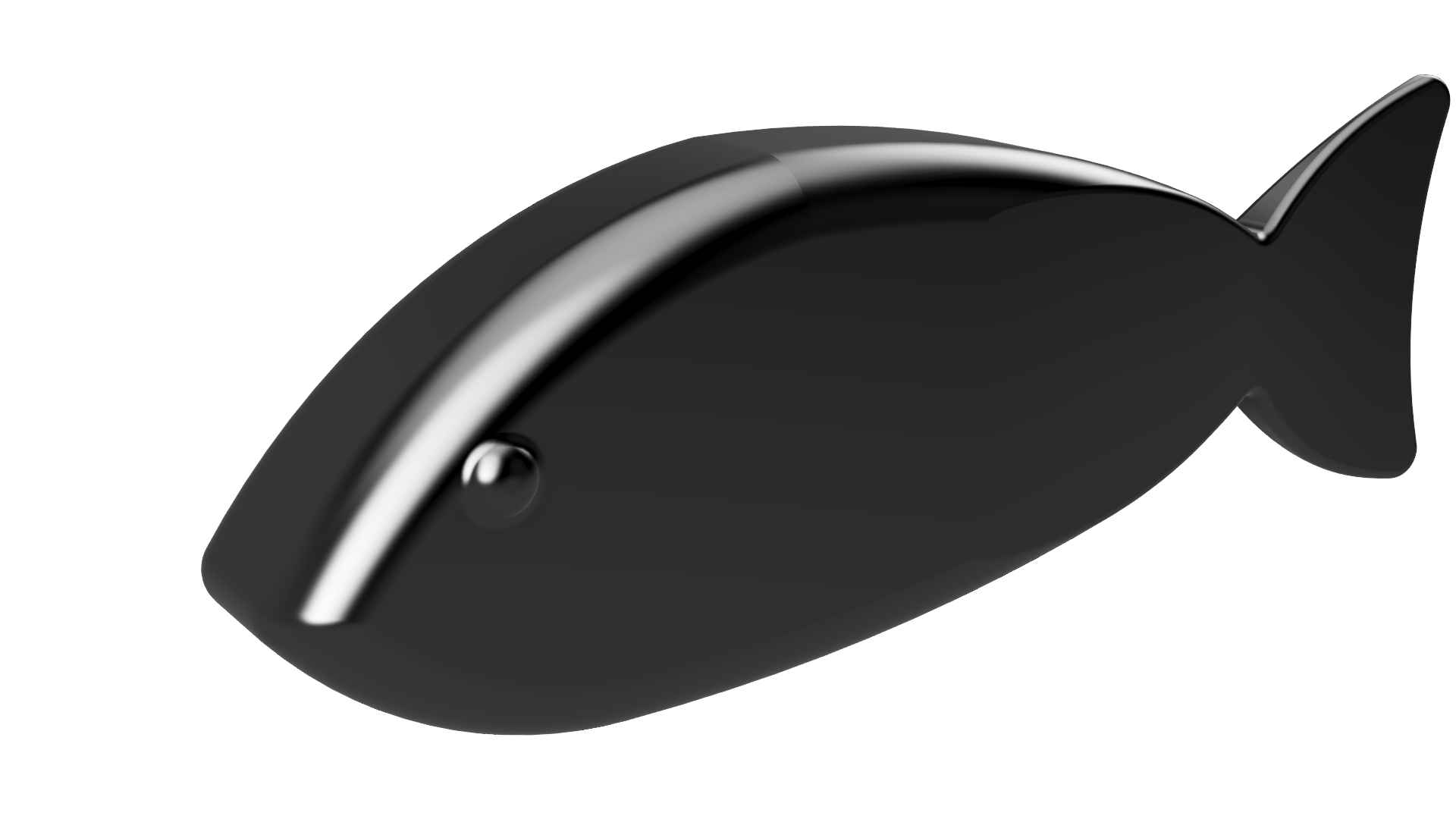}
        \label{fig:fish_02}
    \end{subfigure}
    \hfill
    \begin{subfigure}[b]{0.31\textwidth}
        \centering
        \includegraphics[width=\textwidth]{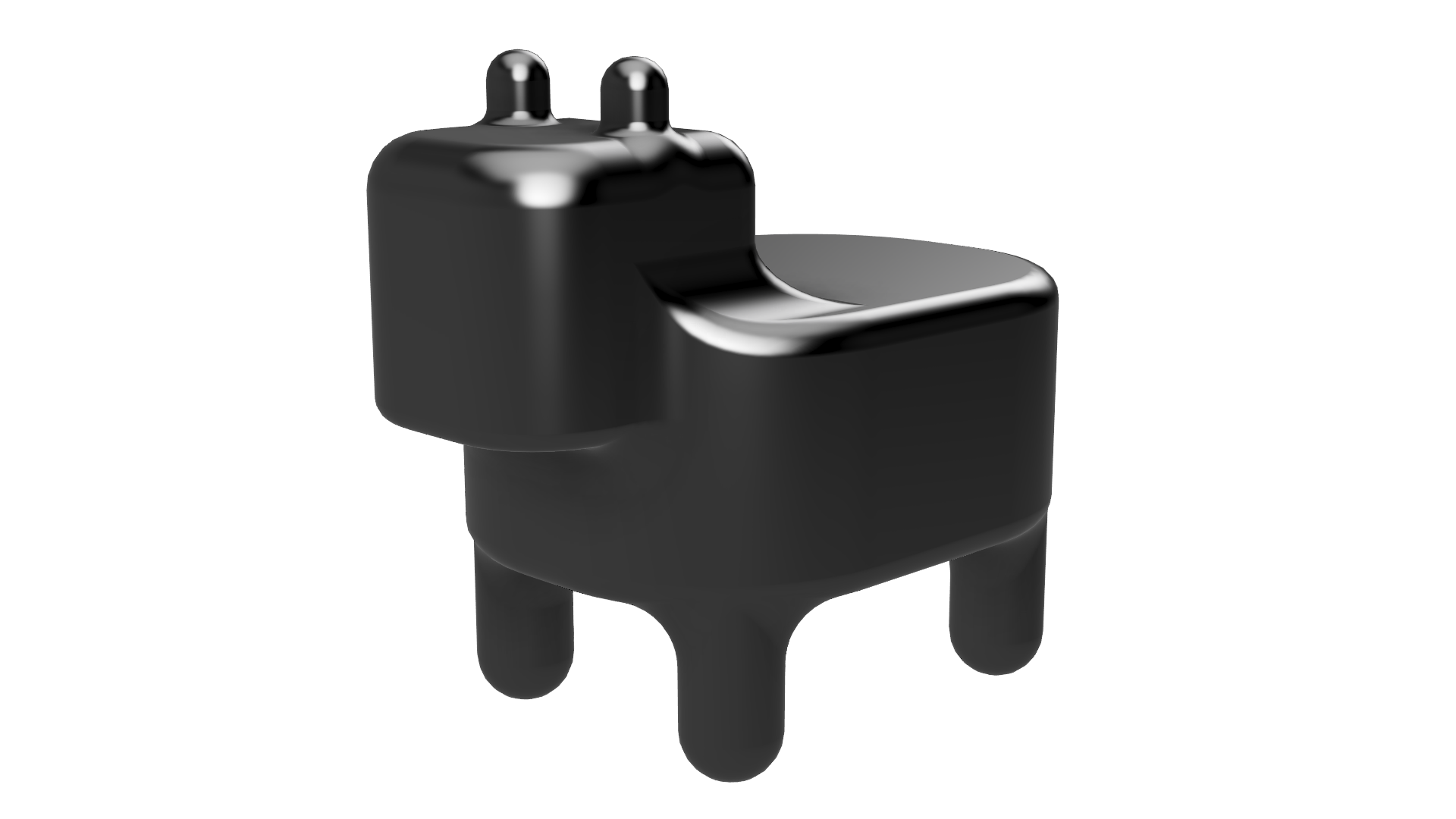}
        \label{fig:cow_02}
    \end{subfigure}

    \caption{(Clockwise) The Sphere, Gourd 1, Gourd 2, Cow, Fish, and Pool Toy geometries used in the numerical experiments. The Pool Toy and Cow cases were inspired by~\cite{caplan2026advancing,crane2013robust}.}
    \label{fig:test_case_models}
\end{figure}

We performed a series of tests on \emph{expanding} 3D geometries embedded in $\mathbb{R}^4$:
\begin{itemize}
    \item \emph{Sphere}. An expanding sphere $\mathbb{S}^2$.
    \item \emph{Gourd 1}. An expanding Fall-inspired symmetrical gourd with a stem.
    \item \emph{Gourd 2}. An expanding Fall-inspired asymmetrical gourd with no stem.
    \item \emph{Pool Toy}. An expanding duck-shaped pool toy.
    \item \emph{Fish}. An expanding fish with no fins.
    \item \emph{Cow}. An expanding bovine with horns and no tail.
\end{itemize}
Figure~\ref{fig:test_case_models} and Table~\ref{tab:testcase_geometry_attributes} provide details of the geometric characteristics for the different test cases. We note that each expanding object forms a truncated cone in $\mathbb{R}^4$, where the smaller base of the cone is the unexpanded 3D object, and the larger base is the fully-expanded object. The objects grew over the  interval $t \in [0,2]$. The expansion factor $\alpha$ was given by,
\begin{align*}
    \alpha(t) = 1 + \beta t,
\end{align*}
where $\beta=0.5$. The 4D volume of each truncated cone is given by
\begin{align}
    V_\mathrm{exact} = \int_{0}^{2} V_0(1+\beta t)^3 dt = \frac{V_0((1+2 \beta)^4-1)}{4\beta},
    \label{volume_exact}
\end{align}
where $V_0$ was the initial 3D volume of each object. 

Details for each case are summarized below. The implementation was performed using C++ and Python programming languages, leveraging Kalmykov's code from~\cite{kalmykov2021barycentricsubdivision}.

\subparagraph{Step 1: Unconstrained triangulations} The objects were placed inside 4D tesseract domains with dimensions given by Table~\ref{domain_bounds}. Next, each domain was tessellated with pentatope elements using the CFK decomposition. In particular, we partitioned each domain into a uniform grid of $N^4$ tesseract elements, each of which was divided into 24 pentatopes using the CFK decomposition. As a result, each triangulation had $24N^4$ total pentatopes, where $N=$ 4, 8, 16, 24, and 32. The properties of these triangulations are summarized in Table~\ref{mesh_info_4D}. 

\subparagraph{Step 2: Identification of intersection points} 

In order to identify intersection points, we began by generating a dynamic boundary representation (BRep) model of each expanding object using the Engineering Sketch Pad (ESP) framework.
ESP allows for the animation of our objects, returning snapshots of the objects at different instances in time. In addition, ESP provides an API called EGADS (Electronic Geometry Aircraft Design System), which we used to construct the surface topology, perform surface-distance queries on vertices of unique edges, and classify whether vertices were internal or external to the objects. Using these capabilities, we identified the precise locations of intersection points via three different algorithms: i) Bisection and interior/exterior predicates, ii) Golden-section and spatial projection to surface, and iii) Golden-section and spatiotemporal projection. These approaches are summarized in Section~\ref{sec:intersection_algorithms} of the Appendix. After some preliminary testing, we decided to proceed forward with  approach ii), due to its combination of speed and accuracy. 

\subparagraph{Step 3: \SRBD~algorithm} 

Using the contraction data, we applied the \SRBD~procedure to the crossing elements of each unconstrained CFK triangulation. We then disposed of all simplices which were exterior to the objects, resulting in triangulations that conformed to the interior of the truncated cone created by each object. A detailed description of the disposal process is given in Section~\ref{sec:disposal_algorithms} of the Appendix. The properties of the constrained triangulations (prior to disposal) are summarized in Table~\ref{node_cell_data}. The number of elements after disposal will be tabulated in the final version of the paper.

After completing the Isomanifold Stuffing algorithm, we evaluated the error associated with each constrained triangulation. In particular, we computed the volumetric error
\begin{align*}
     E_{\text{vol}} = |V_{\text{exact}}-V_{\text{approx}}|,
\end{align*}
where $V_{\mathrm{approx}}$ is the volume obtained by summing over the volumes of all pentatopes in the constrained triangulation, and $V_{\mathrm{exact}}$ was given by~\eqref{volume_exact}. We also computed the order of accuracy of the volumetric error by comparing the error on consecutive triangulations with $N = n_1$ and $N = n_2$ for $n_2 > n_1$ as follows
\begin{align*}
\text{Order of Accuracy} = \frac{\log\left(\dfrac{E_{\mathrm{vol},n_2}}{E_{\mathrm{vol},n_1}} \right)}{\log\left(\dfrac{h_{n_2}}{h_{n_1}}\right)}, \qquad \text{where} \qquad  h_{n} = 1/n.
\end{align*}
%
%where $.

\begin{figure}[ht!]
     \centering
     \includegraphics[trim={0cm 0cm 0cm 0cm}, clip, width=7cm]{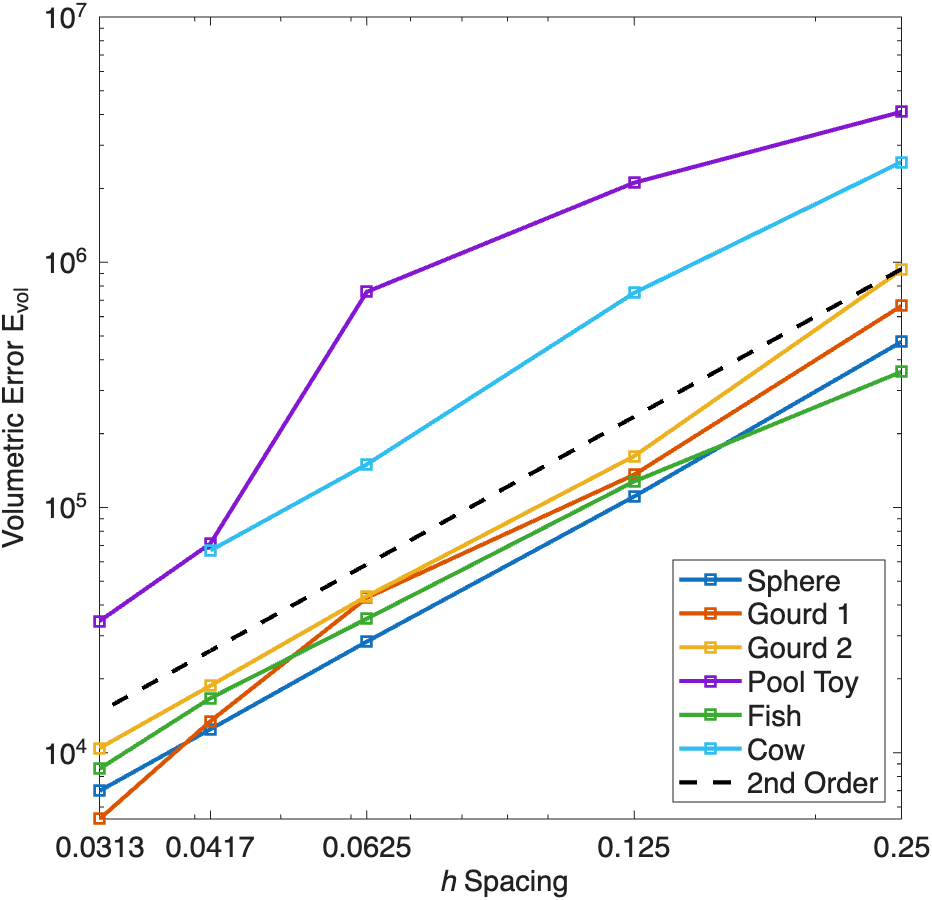}
     \caption{Log-log plot of volumetric error $E_{\text{vol}}$ versus grid spacing $h$. The measured convergence rate follows $\mathcal{O}(h^2)$, confirming second-order accuracy for each test case.}
     \label{fig:order_of_accuracy_graph}
\end{figure}

\subparagraph{Results} The errors and orders of accuracy for each case are summarized in Table~\ref{tab:volume_error} and Figure~\ref{fig:order_of_accuracy_graph}. We obtain the best results (the smallest volumetric errors) for the simplest cases, i.e.~the Sphere, Gourd 1, Gourd 2, and the Fish. Alternatively, we obtain larger errors for the more complex cases, i.e.~the Pool Toy and Cow. Nevertheless, the results are consistent with expectations, as we obtain at least 2nd-order accuracy for all cases considered.

For the sake of comparison, we also applied \emph{standard} barycentric decomposition to the Sphere and Gourd 2 cases, for triangulations with $N = 4, 8,$ and 16. The properties of the triangulations appear in Table~\ref{standard_barycentric_mesh_info_4D}, and the results are shown in Table~\ref{tab:volume_error_full_barycentric}. In these experiments, we obtained significantly larger triangulations, and the convergence rate of the volumetric error appears to be 1st-order. 

 \pagebreak

%% Please use bibtex, 
\bibliography{references}

\section*{AI statement}

Google Gemini was used to search for references, produce simple examples to motivate some proofs, and to check the geometric probability proofs. In addition, Gemini provided a short proof for the non-singularity of the matrix system in~\Cref{thm:probabilities_of_nondegenerate_intersections}. Furthermore, Gemini also discovered a mistake on the right hand side of the linear system of equations in~\Cref{thm:probabilities_of_nondegenerate_intersections_specific}. ChatGPT~6 (Chat mode) was also used for proof checking in~\Cref{subsubsec:admissibility_contraction_data} and literature exploration.

\pagebreak
\clearpage

\appendix

\section{Tables} \label{sec:tables}

\begin{table}[h!]
\centering
\begin{tabular}{ |c||c|c|c|c|c|} 
\hline
Dimension $d$ & \multicolumn{5}{c|}{Number of Edges Crossed:} \\
& \multicolumn{5}{|c|}{$\ell = i(d+1-i)$} \\
\hline
1 & 1 & -- & -- & -- & -- \\
2 & 2 & -- & -- & -- & -- \\
3 & 3 & 4 & -- & -- & -- \\
4 & 4 & 6 & -- & -- & -- \\
5 & 5 & 8 & 9 & -- & -- \\
6 & 6 & 10 & 12 & -- & -- \\
7 & 7 & 12 & 15 & 16 & -- \\
8 & 8 & 14 & 18 & 20 & -- \\
9 & 9 & 16 & 21 & 24 & 25 \\
10 & 10 & 18 & 24 & 28 & 30 \\
\hline
Index & $i = 1$ & $i = 2$ & $i = 3$ & $i = 4$ & $i = 5$ \\
\hline
% \hline
% Index $i$ & 1 &2 &3 &4 &5 \\
% \hline
\end{tabular}
\caption{Classification of non-degenerate intersections of a hyperplane and a $d$-simplex for dimensions $d = 1$ to $d = 10$. The index $i$, where $1 \leq i \leq \lceil d/2 \rceil$, enumerates a specific intersection.}
\label{parks_indexing}
\end{table}

\begin{table}[h!]
\centering
\begin{tabular}{ | c ||c||c|c|c|c|c|} 
\hline
Dimension $d$ & Vertices crossed: & \multicolumn{5}{c|}{Number of Edges Crossed:} \\
& $1\leq j \leq (d-1)$ & \multicolumn{5}{c|}{$m = k(d+1-j-k)$} \\
\hline
\hline
2 & 1  & 1 & -- & -- & -- & -- \\
\hline
\hline
3 & 1  & 2 & -- & -- & -- & -- \\
 &2 & 1 & -- & -- & -- & -- \\
\hline
\hline
4 & 1  & 3 & 4 & -- & -- & -- \\
 &2 & 2 & -- & -- & -- & -- \\
 & 3 & 1 & -- & -- & -- & -- \\
\hline
\hline
5 & 1  & 4 & 6 & -- & -- & -- \\
 &2 & 3 & 4 & -- & -- & -- \\
 & 3 & 2 & -- & -- & -- & -- \\
 & 4 & 1 & -- & -- & -- & -- \\
\hline
\hline
6 & 1  & 5 & 8 & 9 & -- & -- \\
 &2 & 4 & 6 & -- & -- & -- \\
 & 3 & 3 & 4 & -- & -- & --\\
 & 4 & 2 & -- & -- & -- & --\\
 & 5 & 1 & -- & -- & -- & -- \\
\hline
Index & -- & $k = 1$ & $k = 2$ & $k =3$ & $k = 4$ & $k =5$ \\
\hline
% \hline
\end{tabular}
\caption{Classification of degenerate intersections of a hyperplane and a $d$-simplex for dimensions $d = 2$ to $d = 6$. The index $k$, where $1 \leq k \leq \lceil (d-j)/2 \rceil$, enumerates a specific intersection.}
\label{parks_degenerate_ladder}
\end{table}

\begin{table}[h!]
\centering
\begin{tabular}{ | c ||c||c|c|c|c|c|} 
\hline
Dimension $d$ & Vertices crossed: & \multicolumn{5}{c|}{Number of Edges Crossed:} \\
& $1\leq j \leq (d-1)$ & \multicolumn{5}{c|}{$m = k(d+1-j-k)$} \\
\hline
\hline
7 & 1  & 6 & 10 & 12 & -- & -- \\
 &2 & 5 & 8 & 9 & -- & -- \\
 & 3 & 4 & 6 & -- & -- & -- \\
 & 4 & 3 & 4 & -- & -- & -- \\
 & 5 & 2 & -- & -- & -- & -- \\
& 6 & 1 & -- & -- & -- & -- \\
\hline
\hline
8 & 1  & 7 & 12 & 15 & 16 & -- \\
 &2 & 6 & 10 & 12 & -- & -- \\
 & 3 & 5 & 8 & 9 & -- & -- \\
 & 4 & 4 & 6 & -- & -- & -- \\
 & 5 & 3 & 4 & -- & -- & -- \\
& 6 & 2 & -- & -- & -- & -- \\
& 7 & 1 & -- & -- & -- & -- \\
\hline
\hline
9 & 1  & 8 & 14 & 18 & 20 & -- \\
 &2 & 7 & 12 & 15 & 16 & -- \\
 & 3 & 6 & 10 & 12 & -- & -- \\
 & 4 & 5 & 8 & 9 & -- & -- \\
 & 5 & 4 & 6 & -- & -- & -- \\
& 6 & 3 & 4 & -- & -- & -- \\
& 7 & 2 & -- & -- & -- & -- \\
& 8 & 1 & -- & -- & -- & -- \\
\hline
\hline
10 & 1  & 9 & 16 & 21 & 24 & 25 \\
 &2 & 8 & 14 & 18 & 20 & -- \\
 & 3 & 7 & 12 & 15 & 16 & -- \\
 & 4 & 6 & 10 & 12 & -- & -- \\
 & 5 & 5 & 8 & 9 & -- & -- \\
& 6 & 4 & 6 & -- & -- & -- \\
& 7 & 3 & 4 & -- & -- & -- \\
& 8 & 2 & -- & -- & -- & -- \\
& 9 & 1 & -- & -- & -- & -- \\
\hline
Index & -- & $k = 1$ & $k = 2$ & $k =3$ & $k = 4$ & $k =5$ \\
\hline
% \hline
\end{tabular}
\caption{Classification of degenerate intersections of a hyperplane and a $d$-simplex for dimensions $d = 7$ to $d = 10$. The index $k$, where $1 \leq k \leq \lceil (d-j)/2 \rceil$, enumerates a specific intersection.}
\label{parks_degenerate_ladder_2}
\end{table}

\begin{table}[h!]
    \centering
    \begin{tabular}{ | c || l |}
    \hline
    Dimension $n$ & Number of Elements $N_n$  \\   
    \hline
    1 & 2\\
    2 & 6\\
    3 & 24\\
    4 & 120\\
    5 & 720\\
    6 & 5,040\\
    7 & 40,320\\
    8 & 362,880\\
    9 & 3,628,800\\
    10 & 39,916,800\\
    \hline
    \end{tabular}
    \caption{The number of subsimplices, $N_n$, in a  barycentric decomposition for $n=1$ to $n=10$.}
    \label{tab:standard_barycentric}
\end{table}

\begin{table}[h!]
\centering
\begin{tabular}{ |c||l|l|l|l|l|} 
\hline
Dimension $d$ & \multicolumn{5}{c|}{Number of Elements $N_{i,d}$} \\
\hline
1 & 2 & -- & -- & -- & -- \\
2 & 5 & -- & -- & -- & -- \\
3 & 16 & 20 & -- & -- & -- \\
4 & 65 & 92 & -- & -- & -- \\
5 & 326 & 498 & 552 & -- & -- \\
6 & 1,957 & 3,142 & 3,702 & -- & -- \\
7 & 13,700 & 22,766 & 27,936 & 29,616 & -- \\
8 & 109,601 & 186,762 & 235,914 & 259,824 & -- \\
9 & 986,410 & 1,713,298 & 2,211,684 & 2,502,600 & 2,598,240 \\
10 & 9,864,101 & 17,392,502 & 22,833,366 & 26,364,936 & 28,102,440 \\
\hline
Index & $i = 1$ & $i = 2$ & $i = 3$ & $i = 4$ & $i = 5$ \\
\hline
\end{tabular}
\caption{The number of subsimplices, $N_{i,d}$, in a \SRBD~for $d=1$ to $d=10$.}
\label{tab:shifted_reduced_barycentric}
\end{table}

\begin{table}[h!]
\centering
\begin{tabular}{ |c||l|l|l|l|l|} 
\hline
Dimension $d$ & \multicolumn{5}{c|}{Probabilities of Intersection} \\
\hline
2& 1.0000 &	-- & -- & -- & -- \\			
3& 0.7115 &	0.2885 & -- & -- & -- \\			
4& 0.5743 & 0.4257 & -- & -- & -- \\			
5& 0.4936 & 0.3474 & 0.1591 & -- & -- \\		
6& 0.4399 &	0.2993 & 0.2608 & -- & -- \\		
7& 0.4014 &	0.2665 & 0.2250 & 0.1071 & -- \\	
8& 0.3722 &	0.2426 & 0.2003 & 0.1849 & -- \\	
9 & 0.3492 & 0.2244 & 0.1822 & 0.1645 &	0.0797 \\
10& 0.3306 & 0.2100 & 0.1682 & 0.1494 &	0.1418 \\
\hline
Index & $i = 1$ & $i = 2$ & $i = 3$ & $i = 4$ & $i = 5$ \\
\hline
\end{tabular}
\caption{Probabilities of different types of non-degenerate intersections, $i$, of a plane and the regular simplex, for dimensions $d=2$ to $d=10$. Here, we assume that the plane intersects the simplex; it is merely a question of the relative probabilities of different types of intersections if an intersection occurs.}
\label{tab:probabilities}
\end{table}

\begin{table}[h!]
\centering
\begin{tabular}{ |c||l|l|l|l|l|l|l|l|l|} 
\hline
Dimension $d$ & \multicolumn{9}{c|}{Conditional Probabilities of Intersection} \\
\hline
2  & 0.3333 & --     & --     & --     & --     & --     & --     & --     & --     \\
3  & 0.5000 & 0.3918 & --     & --     & --     & --     & --     & --     & --     \\
4  & 0.6000 & 0.5877 & 0.4196 & --     & --     & --     & --     & --     & --     \\
5  & 0.6667 & 0.7005 & 0.6294 & 0.4359 & --     & --     & --     & --     & --     \\
6  & 0.7143 & 0.7717 & 0.7470 & 0.6539 & 0.4467 & --     & --     & --     & --     \\
7  & 0.7500 & 0.8198 & 0.8187 & 0.7740 & 0.6700 & 0.4544 & --     & --     & --     \\
8  & 0.7778 & 0.8538 & 0.8650 & 0.8452 & 0.7916 & 0.6816 & 0.4601 & --     & --     \\
9  & 0.8000 & 0.8788 & 0.8965 & 0.8898 & 0.8621 & 0.8039 & 0.6902 & 0.4646 & --     \\
10 & 0.8182 & 0.8977 & 0.9187 & 0.9191 & 0.9053 & 0.8739 & 0.8131 & 0.6968 & 0.4681 \\
\hline
Verts. crossed & $j = 1$ & $j = 2$ & $j = 3$ & $j = 4$ & $j = 5$ & $j = 6$ & $j = 7$ & $j = 8$ & $j = 9$ \\
\hline
\end{tabular}
\caption{Conditional probabilities of a degenerate intersection occurring if the intersecting plane goes through $j$ vertices of the regular simplex, for dimensions $d=2$ to $d=10$.}
\label{tab:conditional_probabilities}
\end{table}

\begin{table}[h!]
\centering
\begin{tabular}{ | c ||c||c|c|c|c|c|} 
\hline
Dimension $d$ & Vertices crossed: & \multicolumn{5}{c|}{Conditional Probabilities of Intersection} \\
& $1\leq j \leq (d-1)$ & \multicolumn{5}{c|}{$m = k(d+1-j-k)$} \\
\hline
\hline
2  & 1 & 0.3333 & --     & --     & --     & --     \\
\hline 
\hline
3  & 1 & 0.5000 & --     & --     & --     & --     \\
   & 2 & 0.3918 & --     & --     & --     & --     \\
\hline 
\hline
4  & 1 & 0.4000 & 0.2000 & --     & --     & --     \\
   & 2 & 0.5877 & --     & --     & --     & --     \\
   & 3 & 0.4196 & --     & --     & --     & --     \\
\hline 
\hline
5  & 1 & 0.3333 & 0.3333 & --     & --     & --     \\
   & 2 & 0.4511 & 0.2494 & --     & --     & --     \\
   & 3 & 0.6294 & --     & --     & --     & --     \\
   & 4 & 0.4359 & --     & --     & --     & --     \\
\hline 
\hline
6  & 1 & 0.2857 & 0.2857 & 0.1429 & --     & --     \\
   & 2 & 0.3561 & 0.4156 & --     & --     & --     \\
   & 3 & 0.4707 & 0.2763 & --     & --     & --     \\
   & 4 & 0.6539 & --     & --     & --     & --     \\
   & 5 & 0.4467 & --     & --     & --     & --     \\
\hline
Index & -- & $k = 1$ & $k = 2$ & $k =3$ & $k = 4$ & $k =5$ \\
\hline
% \hline
\end{tabular}
\caption{Conditional probabilities of degenerate intersections of a hyperplane  and a $d$-simplex for dimensions $d = 2$ to $d = 6$. The index $k$, where $1 \leq k \leq \lceil (d-j)/2 \rceil$, enumerates a specific intersection.}
\label{tab:parks_degenerate_ladder_probabilities}
\end{table}

\begin{table}[h!]
\centering
\begin{tabular}{ | c ||c||c|c|c|c|c|} 
\hline
Dimension $d$ & Vertices crossed: & \multicolumn{5}{c|}{Conditional Probabilities of Intersection:} \\
& $1\leq j \leq (d-1)$ & \multicolumn{5}{c|}{$m = k(d+1-j-k)$} \\
\hline
\hline
7  & 1 & 0.2500 & 0.2500 & 0.2500 & --     & --     \\
   & 2 & 0.2881 & 0.3480 & 0.1836 & --     & --     \\
   & 3 & 0.3582 & 0.4605 & --     & --     & --     \\
   & 4 & 0.4805 & 0.2935 & --     & --     & --     \\
   & 5 & 0.6700 & --     & --     & --     & --     \\
   & 6 & 0.4544 & --     & --     & --     & --     \\
\hline \hline
8  & 1 & 0.2222 & 0.2222 & 0.2222 & 0.1111 & --     \\
   & 2 & 0.2380 & 0.2944 & 0.3214 & --     & --     \\
   & 3 & 0.2781 & 0.3793 & 0.2076 & --     & --     \\
   & 4 & 0.3560 & 0.4892 & --     & --     & --     \\
   & 5 & 0.4860 & 0.3055 & --     & --     & --     \\
   & 6 & 0.6816 & --     & --     & --     & --     \\
   & 7 & 0.4601 & --     & --     & --     & --     \\
\hline \hline
9  & 1 & 0.2000 & 0.2000 & 0.2000 & 0.2000 & --     \\
   & 2 & 0.2001 & 0.2518 & 0.2814 & 0.1455 & --     \\
   & 3 & 0.2202 & 0.3130 & 0.3634 & --     & --     \\
   & 4 & 0.2680 & 0.3981 & 0.2238 & --     & --     \\
   & 5 & 0.3529 & 0.5092 & --     & --     & --     \\
   & 6 & 0.4895 & 0.3144 & --     & --     & --     \\
   & 7 & 0.6902 & --     & --     & --     & --     \\
   & 8 & 0.4646 & --     & --     & --     & --     \\
\hline \hline
10 & 1 & 0.1818 & 0.1818 & 0.1818 & 0.1818 & 0.0909 \\
   & 2 & 0.1707 & 0.2177 & 0.2474 & 0.2619 & --     \\
   & 3 & 0.1773 & 0.2600 & 0.3146 & 0.1668 & --     \\
   & 4 & 0.2052 & 0.3223 & 0.3917 & --     & --     \\
   & 5 & 0.2593 & 0.4105 & 0.2355 & --     & --     \\
   & 6 & 0.3498 & 0.5241 & --     & --     & --     \\
   & 7 & 0.4918 & 0.3213 & --     & --     & --     \\
   & 8 & 0.6968 & --     & --     & --     & --     \\
   & 9 & 0.4681 & --     & --     & --     & --     \\
\hline
Index & -- & $k = 1$ & $k = 2$ & $k =3$ & $k = 4$ & $k =5$ \\
\hline
% \hline
\end{tabular}
\caption{Conditional probabilities of degenerate intersections of a hyperplane  and a $d$-simplex for dimensions $d = 7$ to $d = 10$. The index $k$, where $1 \leq k \leq \lceil (d-j)/2 \rceil$, enumerates a specific intersection.}
\label{tab:parks_degenerate_ladder_proabilities_2}
\end{table}

\begin{table}[h!]
\centering
\begin{tabular}{ |c||l|l|l|l|l|} 
\hline
 Geometry & $[x_{\text{min}},x_{\text{max}}]_0$ & $[y_{\text{min}},y_{\text{max}}]_0$ & $[z_{\text{min}},z_{\text{max}}]_0$ & 3D Initial Volume $V_0$ \\
\hline
Sphere & [-50, 50] & [-50, 50] & [-50, 50] & 523598.78 \\
Gourd 1 & [-50.0456,50.0456] & [-50.0456,50.0456] & [-0.09068,121.6920] & 421259.04 \\ %gourd_01
Gourd 2 & [-49.5907,49.5907] & [-49.5907,49.5907] & [-0.02317,149.2120] & 558080.89 \\ %gourd_04
Pool Toy & [-90.0,90.0] & [-114.8869,97.6670] & [-0.0000001,105.0] & 937494.41 \\ %rubberduck_01
Fish & [-2.5,37.5] & [-73.8778,147.8190] & [-25.0071,49.1662] & 310752.98 \\ %fish_02
Cow & [-60.0000,59.9036] & [-45.0,140.0] & [0.0,167.0] & 1408384.40 \\ %cow_02
\hline
\end{tabular}
\caption{The coordinate ranges and volumes for the Sphere, Gourd 1, Gourd 2, Pool Toy, Fish, and Cow geometries used in the numerical experiments of~\Cref{sec:numerical_results}.}
\label{tab:testcase_geometry_attributes}
\end{table}

\begin{table}[h!]
\centering
\begin{tabular}{| c || l | l | l | l |}
    \hline
    Geometry & $[x_{\text{min}},x_{\text{max}}]$ & $[y_{\text{min}},y_{\text{max}}]$ & $[z_{\text{min}},z_{\text{max}}]$ & $[t_{\text{min}},t_{\text{max}}]$ \\
    \hline
    Sphere & -110,110 & -110,110 & -110,110 & 0,2 \\
    Gourd 1 & -112,108 & -112,108 & -10,253 & 0,2 \\
    Gourd 2 & -111,107 & -111,107 & -10,308 & 0,2 \\
    Pool Toy & -192,188 & -242,203 & -10,220 & 0,2 \\
    Fish & -17,83 & -160,304 & -60,108 & 0,2 \\
    Cow & -132,128 & -102,288 & -10,344 & 0,2 \\
    \hline
\end{tabular}
\caption{The measurements of the 4D domains  for the Sphere, Gourd 1, Gourd 2, Pool Toy, Fish, and Cow geometries used in the numerical experiments of~\Cref{sec:numerical_results}.}
\label{domain_bounds}
\end{table}

\begin{table}[h!]
\centering
\begin{tabular}{| c || l | l |}
    \hline
    $N$ & Total Elements & Total Nodes \\
    \hline
%    2 & 384 & 81 \\
    4 & 6,144 & 625 \\
    8 & 98,304 & 6,561 \\
    16 & 1,572,864 & 83,521 \\
    24 & 7,962,624 & 390,625 \\
    32 & 25,165,824 & 1,185,921 \\
    \hline
\end{tabular}
\caption{CFK pentatopic triangulations used in the numerical experiments of~\Cref{sec:numerical_results}.}
\label{mesh_info_4D}
\end{table}

\begin{table}[h!]
\centering
\begin{tabular}{| c | c || l | l |}
    \hline
    
    Geometry & $N$ & Total Elements & Total Nodes \\
    \hline 
    Sphere & 4 & 206,628 & 14,571 \\
           & 8 & 1,832,640  & 124,831 \\
           & 16 & 15,274,488  & 1,007,647 \\
           & 24 & 54,540,456  & 3,520,467 \\
           & 32 & 135,827,064 & 8,608,855 \\ 
    \hline
    Gourd 1 & 4 & 145,338 & 10,352 \\
            & 8 & 1,518,194 & 103,568 \\
            & 16 & 13,316,008 & 876,511 \\
            & 24 & 48,910,974  & 3,144,102 \\
            & 32 & 122,266,610 & 7,705,539 \\
    \hline
    Gourd 2 & 4 & 152,024  & 10,783 \\
            & 8 & 1,605,980  & 109,309 \\
            & 16 & 13,988,572 & 921,137 \\
            & 24 & 50,263,008 & 3,233,767 \\
            & 32 & 124,587,652 & 7,856,289 \\
    \hline
    Pool Toy & 4 & 145,644 & 10,342 \\
             & 8 & 1,579,804 & 107,435 \\
             & 16 & 14,980,720 & 987,521 \\
             & 24 & 52,029,758 & 3,351,596 \\
             & 32 & 132,076,528 & 8,356,838 \\
    \hline
    Fish & 4 & 191,126 & 13,499 \\
         & 8 & 1,545,532 & 105,289 \\
         & 16 & 14,285,916 & 940,877 \\
         & 24 & 50,981,876 & 3,281,320 \\
         & 32 & 128,767,180 & 8,134,920 \\
    \hline 
    Cow & 4 & 181,116 & 12,739 \\
        & 8 & 1,740,512 & 118,535 \\
        & 16 & 16,418,898 & 1,084,703 \\
        & 24 & 58,642,092 & 3,795,489 \\
        % & 32 & & \\
    \hline
\end{tabular}
\caption{The total number of $d$-simplices (elements) and points (nodes) in the triangulations generated by the Isomanifold Stuffing approach, for the numerical experiments in~\Cref{sec:numerical_results}. Note: these element counts and node numbers are computed prior to disposal of exterior elements.}
\label{node_cell_data}
\end{table}

\begin{table}[h!]
\centering
\begin{tabular}{ |c|c||l|l|l|l|} 
\hline
 Geometry & $N$ & $V_{\text{exact}}$ & $V_{\text{approx}}$ & $E_{\text{vol}}$ & Order of Accuracy \\
\hline
Sphere & 4 & 3926990.82 & 3453184.78 & 473806.04 & -- \\
& 8 & 3926990.82 & 3816202.67 & 110788.14 & 2.0965 \\
& 16 & 3926990.82 & 3898619.83 & 28370.98  & 1.9653 \\
& 24 & 3926990.82 & 3914531.38 & 12459.44 & 2.0295 \\
& 32 & 3926990.82 & 3920011.40 & 6979.42  & 2.0144 \\
\hline
Gourd 1 & 4 & 3159442.82 & 2495691.52 & 663751.30 & -- \\
& 8 & 3159442.82 & 3023441.98 & 136000.84 & 2.2870  \\
& 16 & 3159442.82 & 3116627.79 & 42815.03 & 1.6674 \\
& 24 & 3159442.82 & 3146000.91 & 13441.91 & 2.8572  \\
& 32 & 3159442.82 & 3154079.46 & 5363.36 & 3.1938  \\
\hline
Gourd 2 & 4 & 4185606.65 & 3255951.86 & 929654.80 & -- \\
& 8 & 4185606.65 & 4023736.30 & 161870.36 & 2.5219 \\
& 16 & 4185606.65 & 4142155.94 & 43450.71 & 1.8974 \\
& 24 & 4185606.65 & 4166843.29 & 18763.36 & 2.0710  \\
& 32 & 4185606.65 & 4175178.34 & 10428.31 & 2.0418 \\
\hline
Pool Toy & 4 & 7031208.06 & 2926307.70 & 4104900.35 & -- \\
& 8 & 7031208.06 & 4921582.25 & 2109625.81 & 0.9603  \\
& 16 & 7031208.06 & 6274061.57 & 757146.49 & 1.4783  \\
& 24 & 7031208.06 & 6959928.67 & 71279.39 & 5.8278 \\
& 32 & 7031208.06 & 6996847.12 & 34360.94 & 2.5364 \\
\hline
Fish & 4 & 2330647.38 & 1973192.18 & 357455.20 & -- \\
& 8 & 2330647.38 & 2203015.43 & 127631.95  & 1.4858  \\
& 16 & 2330647.38 & 2295484.69 & 35162.69 & 1.8599 \\
& 24 & 2330647.38 & 2313959.83 & 16687.54 & 1.8382 \\
& 32 & 2330647.38 & 2322053.50 & 8593.88 & 2.3068 \\
\hline
Cow & 4 & 10562883.02 & 8000433.97 & 2562449.05 & -- \\
& 8 & 10562883.02 & 9813125.27 & 749757.75 & 1.7730 \\
& 16 & 10562883.02 & 10413062.40 & 149820.62 & 2.3232 \\
& 24 & 10562883.02 & 10496168.42 & 66714.60 & 1.9953 \\
% & 32 & 10562883.02 & ?? & ?? & ?? \\
\hline
\end{tabular}
\caption{Order of accuracy results for the Sphere, Gourd 1, Gourd 2, Pool Toy, Fish, and Cow geometries using the Isomanifold Stuffing approach, where $E_{\text{vol}}$ is the volumetric error. Note:  we were unable to complete the $N=32$ case for the Cow prior to the submission deadline. This case will appear in the final version of the paper.}
\label{tab:volume_error}
\end{table}

\begin{table}[h!]
\centering
\begin{tabular}{| c | c || l | l |}
    \hline
    Geometry & $N$ & Total Elements & Total Nodes \\
    \hline
    Sphere & 4 & 737,280  & 45,665 \\
           & 8 & 11,796,480 & 670,017 \\
           & 16 & 188,743,680 & 10,265,729 \\
    \hline
    Gourd 2 & 4 & 737,280  & 45,665 \\
            & 8 & 11,796,480 & 670,017 \\
            & 16 & 188,743,680 & 10,265,729 \\
    \hline
\end{tabular}
\caption{The total number of $d$-simplices (elements) and points (nodes) in the triangulations
generated using the standard barycentric decomposition, for the numerical experiments in~\Cref{sec:numerical_results}. Note: these element counts and node numbers are computed prior to disposal of exterior elements. In addition, all the numbers are identical, between the two test cases. This holds true because the standard barycentric decomposition approach does not conform to the geometry, or contain transitional elements.}
\label{standard_barycentric_mesh_info_4D}
\end{table}

\begin{table}[h!]
\centering
\begin{tabular}{ |c|c||l|l|l|l|} 
\hline
 Geometry & $N$ & $V_{\text{exact}}$ & $V_{\text{approx}}$ & $E_{\text{vol}}$ & Order of Accuracy \\
\hline
Sphere & 4  & 3926990.82 & 2126827.08 & 1800163.73 & -- \\
       & 8  & 3926990.82 & 2994890.81 & 932100.01 & 0.9496 \\
       & 16 & 3926990.82 & 3426425.29 & 500565.52  & 0.8969 \\
\hline
Gourd 2 & 4  & 4185606.65 & 1771492.31 & 2414114.34 & -- \\
        & 8  & 4185606.65 & 2924228.82 & 1261377.83 & 0.9365 \\
        & 16 & 4185606.65 & 3544377.22 & 641229.43 & 0.9761 \\
\hline
\end{tabular}
\caption{Order of accuracy results for the Sphere and Gourd 2 geometries using the standard barycentric decomposition, where $E_{\text{vol}}$ is the volumetric error. Note: we were unable to complete the $N = 24$ and $N = 32$ cases due to the extreme sizes of the meshes involved.}
\label{tab:volume_error_full_barycentric}
\end{table}

\pagebreak
\clearpage

%\section{Reduced barycentric decompositions: tabulated}

\section{Proofs}
\label{sec:proofs}

\subsection{Proofs for \texorpdfstring{\Cref*{sec:general_barycentric_refinement}}{Section \ref*{sec:general_barycentric_refinement}}}

\begin{proof}[Proof of \Cref{lem:admissible_contraction_data_criterion}]
    \phantomsection
    \label{proof:admissible_contraction_data_criterion}
    We introduce the faces $F$ of $\Delta$ one by one.
    If $C_k(F)=\mathbf{False}$, then the barycenter $c_F$ is introduced, and the \RBD~is the cone
    \begin{equation}
        \label{eq:iterative_construction_1}
        \mathrm{Bar}(F,C) = c_F*\mathrm{Bar}(\partial F,C).
    \end{equation}
    Suppose now that $C_k(F)=v_i$ is a vertex.
    By admissibility, every face $G\subset F$ containing $v_i$ is contracted.
    In particular, in $\mathrm{Bar}(F,C)$, no barycenter contains $v_i$.
    In particular, one has
    \begin{equation}
        \label{eq:iterative_construction_2}
        \mathrm{Bar}(F,C) = v_i*\mathrm{Bar}(F\setminus\{v_i\},C).
    \end{equation}
    In both cases, we deduce that the complex is embedded in $\mathbb{R}^d$, and conclude by induction.
\end{proof}

\begin{proof}[Proof of \Cref{lem:independence_choice_vertices}]
\phantomsection
    \label{proof:independence_choice_vertices}
    It is a consequence of the iterative description in \Cref{eq:iterative_construction_1,eq:iterative_construction_2}.
    Insert the faces one by one.
    If $C_k(F)=C'_k(F)=\mathbf{False}$, we build a cone over $\mathrm{Bar}(\partial F,C)$.
    By induction,
    \[
        c_F*\mathrm{Bar}(\partial F,C)=c_F*\mathrm{Bar}(\partial F,C').
    \]
    Now, if $C_k(F)=v_i$ and $C'_k(F)=v_j$, then \Cref{eq:iterative_construction_2} gives
    \[
        \mathrm{Bar}(F,C) = v_i*\mathrm{Bar}(F\setminus\{v_i\},C).
        \qquad
        \mathrm{Bar}(F,C') = v_j*\mathrm{Bar}(F\setminus\{v_j\},C').
    \]
    The vertices $v_i,v_j$ need not coincide.
    However, since $C$ and $C'$ share the same contracted faces, each face $G\subset F$ containing $v_i$ is contracted under $C'$. We deduce that 
    \[
        \mathrm{Bar}(F,C') = v_i*\mathrm{Bar}(F\setminus\{v_i\},C').    
    \]
    and conclude by induction.
\end{proof}

\begin{proof}[Proof of \Cref{lem:shifted_reduced_barycentric_counter}]
    \phantomsection
    \label{proof:shifted_reduced_barycentric_counter}

In this proof, we will construct a formula for the number of subsimplices in the \SRBD~of the $d$-simplex $\sigma$. 

We begin by considering the non-degenerate intersection of type $i$, (see \eqref{i_range}). In this case, the intersecting plane divides the $d$-simplex into two convex regions, where $i$ vertices lie \emph{above} the plane and $d+1-i$ vertices lie \emph{below} the plane. In what follows, we will treat the cases of $i = 1$ and $i \geq 2$ separately.

\subparagraph{Case: $i = 1$.} The plane isolates a single vertex of $\sigma$ from the remaining $d$ vertices. The region of intersection between the plane and $\sigma$ is a $(d-1)$-simplex, denoted by $P_{d-1}$. In order to form the \SRBD~of $\sigma$, we can perform standard barycentric decomposition on $P_{d-1}$ and each intersected facet $F_{d-1} \subset \sigma$. Thereafter, we shift barycenters of each intersected facet into the plane in order to obtain the required geometric conformity. We note that the shift does not effect the combinatorial structure. 

In accordance with the argument above, each higher-dimensional \SRBD~depends in a recursive fashion on lower-dimensional \SRBD s associated with $d$ total facets of $\sigma$. Therefore, we simply define the number of subsimplices in the decomposition for $i = 1$ and $d =1$ as 
\begin{align*}
    N_{1,1} = 2,
\end{align*}
and obtain the following recursive formula for $i = 1$ and $d \geq 2$
\begin{align*}
    N_{1,d} = d N_{1,d-1} + 1.
\end{align*}
The $+1$ in the equation above follows from the fact that we do not subdivide the facet of $\sigma$ opposite the isolated vertex.

\subparagraph{Case: $i \geq 2$.} The plane isolates two or more vertices of $\sigma$ from the remaining vertices. In accordance with Proposition 5.2 of~\cite{kerov2004markov} and an elegant argument of Zare~\cite{zare1996simplex}, the region of intersection between the plane and $\sigma$ is projectively equivalent to a convex polytope of dimension $d-1$, formed by taking the Cartesian product of a $(i-1)$-simplex and a $(d-i)$-simplex. 
We refer to this convex polytope as a \emph{projective prism}, and denote it by $Q_{d-1}$. Figure~\ref{fig:Duoprism} shows an illustration of several projective prisms. In accordance with Theorem 12 of~\cite{dai2018small}, the prism $Q_{d-1}$ has two types of facets:
\begin{figure}[ht!]
    \centering
    \begin{subfigure}[t]{0.5\textwidth}
        \centering
        \includegraphics[trim={0cm 0cm 0cm 0cm}, clip,width=1.0\textwidth]{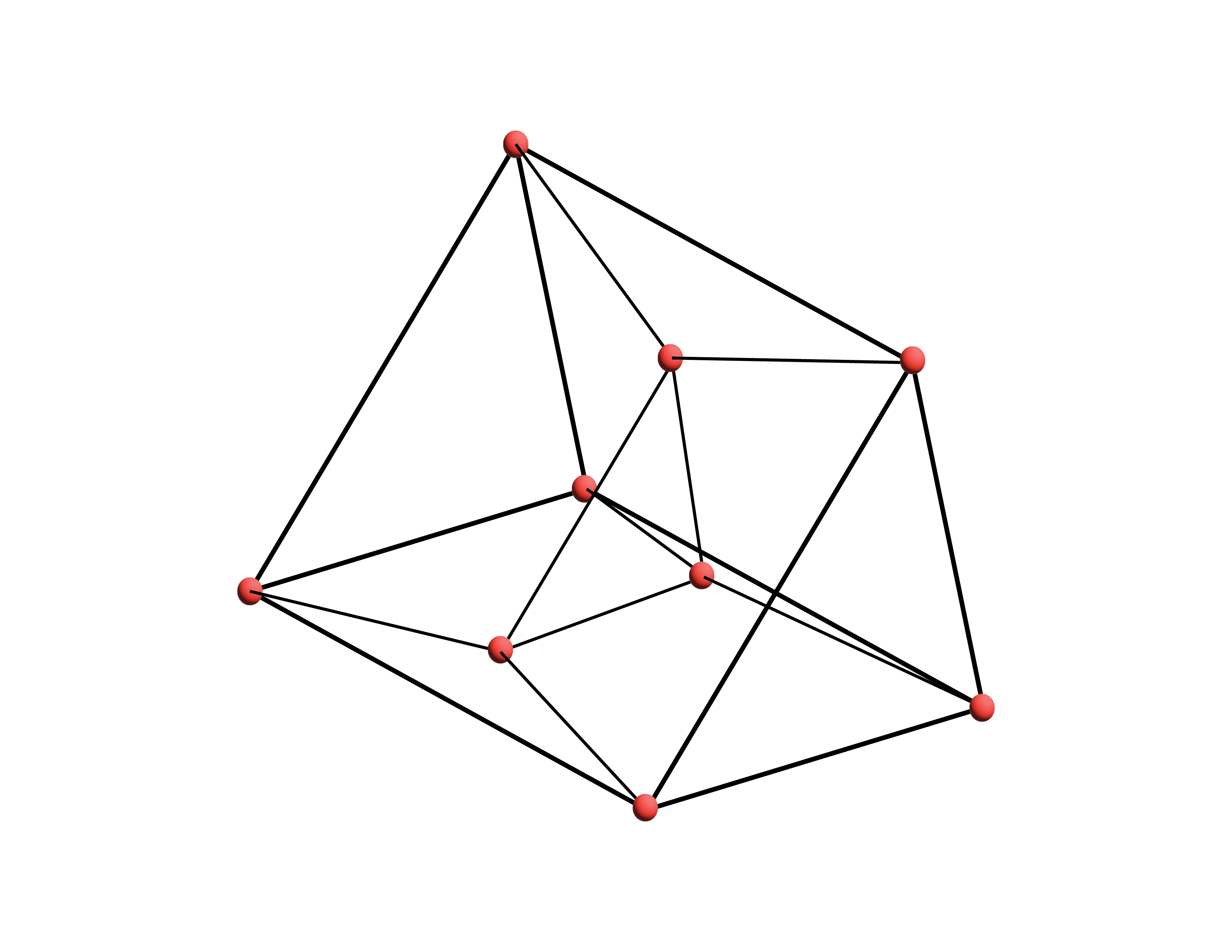}
    \end{subfigure}\hspace{-1.0cm}%
    ~
    \begin{subfigure}[t]{0.5\textwidth}
        \centering
        \includegraphics[trim={0cm 0cm 0cm 0cm}, clip,width=1.0\textwidth]{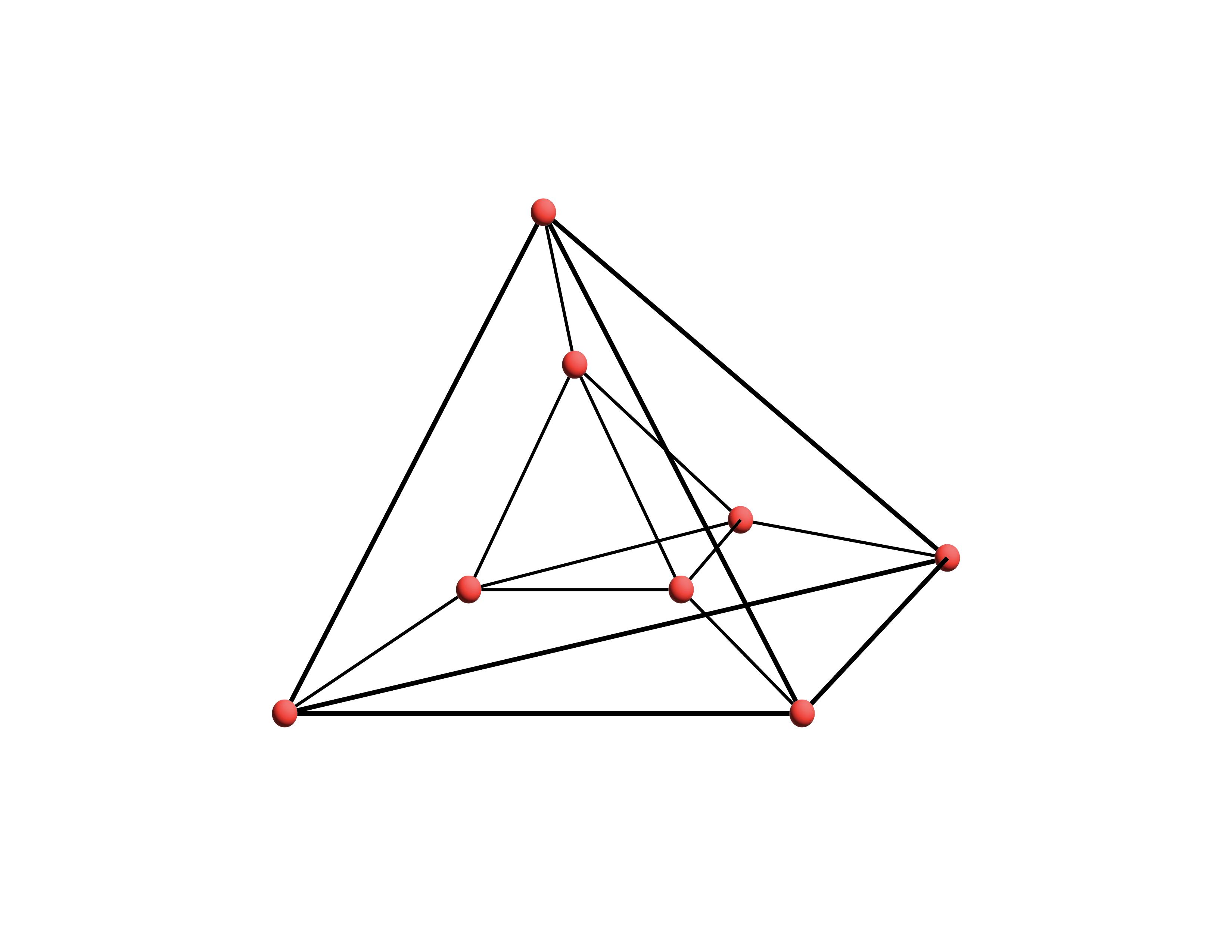}
    \end{subfigure}
    \\[-5.0ex]
    \begin{subfigure}[t]{0.5\textwidth}
        \centering
        \includegraphics[trim={0cm 2cm 0cm 0cm}, clip,width=1.0\textwidth]{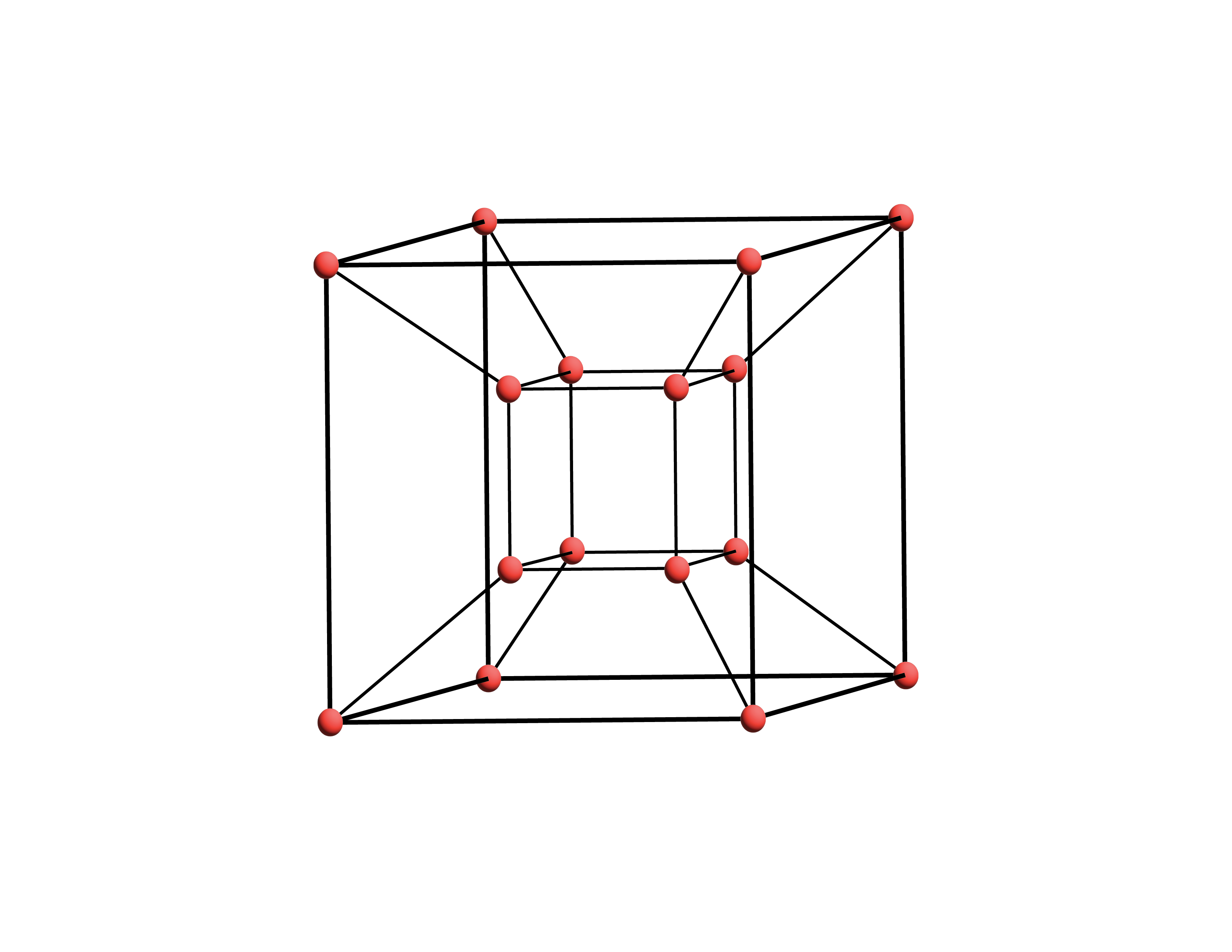}
    \end{subfigure}
    \caption{Examples of projective prisms for $d=4$. Clockwise from top-left: a triangular projective prism (duoprism), a tetrahedral projective prism (duoprism), and a tesseract. Red nodes represent the vertices of the  projective prisms.}
    \label{fig:Duoprism}
\end{figure}
\begin{itemize}
    \item Group 1: Facets $\tau \subset Q_{d-1}$ which are projectively equivalent to the Cartesian product of $(d-i)$-simplices and $(i-2)$-simplices. There are a total of $i$ such facets.
    \item Group 2: Facets $\tau \subset Q_{d-1}$ which are projectively equivalent to the Cartesian product of $(i-1)$-simplices and $(d-i-1)$-simplices. There are a total of $(d+1-i)$ such facets.
\end{itemize}
Now, in order to form the \SRBD~of $\sigma$, we can perform standard barycentric decomposition on $Q_{d-1}$. This is always possible due to its convexity. Next, we apply two different types of barycentric decompositions to intersected facets $F_{d-1} \subset \sigma$: one for cases in which $\tau = F_{d-1}\cap Q_{d-1}$ is a facet of $Q_{d-1}$ in Group 1, and another for cases in which  $\tau = F_{d-1} \cap Q_{d-1}$ is a facet in Group 2. More precisely, we use the following decompositions:
\vspace{12pt}
\begin{itemize}
    \item Type 1 decompositions: For intersected facets $F_{d-1} \subset \sigma$ associated with Group 1, we apply the \SRBD~procedure for $(i-1)$-type  intersections in dimension~$d-1$. This is necessary  because:
    \begin{enumerate}[label=(\alph*)]
        \item $F_{d-1}$ is dimension $d-1$.
        \item The intersection $\tau \cap F_{d-1}$ can be identified as a $(i-1)$-type intersection. This holds because of a simple algebraic argument. In particular, $\tau$ is a facet of $Q_{d-1}$ in Group 1. Therefore, it has $(d - i +1)(i-1)$ vertices, each of which correspond to an intersection point (edge crossing) of $F_{d-1}$. Finally, the intersection type for $F_{d-1}$ can be deduced from the number of edge crossings in accordance with \eqref{edges_crossed}, which gives~$i-1$.
    \end{enumerate}
 
    \item Type 2 decompositions: For intersected facets $F_{d-1} \subset \sigma$ associated with Group 2, we  apply the  \SRBD~procedure for $i$-type  intersections in dimension~$d-1$. This is necessary  because:

    \begin{enumerate}[label=(\alph*)]
        \item $F_{d-1}$ is dimension $d-1$.
        \item The intersection $\tau \cap F_{d-1}$ can be identified as an $i$-type intersection. In particular, $\tau$ is a facet of $Q_{d-1}$ in Group 2. Therefore, it has $i(d-i)$ vertices, each of which correspond to an edge crossing of $F_{d-1}$. Finally, the intersection type for $F_{d-1}$ can be deduced in accordance with \eqref{edges_crossed}, which gives~$i$.
    \end{enumerate}
\end{itemize}

Upon leveraging the recursive construction above, we obtain the following formula for the number of subsimplices in the decomposition
\begin{align}
    N_{i,d} = i N_{i-1,d-1} + (d+1-i) N_{i,d-1}, \label{reduced_shift}
\end{align}
where
\begin{align*}
    N_{i,2(i-1)} = N_{i-1,2(i-1)}.
\end{align*}
The first term in \eqref{reduced_shift} recursively arises from considering type 1 decompositions (of which there are $i$ total), and the second term from type 2 decompositions (of which there are $d+1 -i$ total).

\end{proof}

\subsection{Proofs for \texorpdfstring{\Cref*{sec:theoretical_results}}{Section \ref*{sec:theoretical_results}}}

\begin{proof}[Proof of \Cref{thm:probabilities_of_nondegenerate_intersections}]
    \phantomsection
    \label{proof:probabilities_of_nondegenerate_intersections}
   A plane intersects the $d$-simplex $\sigma$ in at most $\lceil d/2 \rceil$ ways, each of which is enumerated by the intersection type $i$. If we assume that an intersection between the plane and the simplex occurs, then a summation over the probabilities, $P_i$'s, must yield 1. This observation gives us \eqref{probability_sum}. In addition, we obtain \eqref{expect_one}--\eqref{expect_S} by noting that the expected number of $s$-face crossings, $E_s$, is equivalent to the summation of the probabilities of each intersection, $P_i$, multiplied by the total number of $s$-faces which are actually cut by each intersection, $N_{s,i}$. In what follows, we obtain explicit expressions for $E_s$ and $N_{s,i}$.

    In accordance with (14.11) in Section 14.2 of Santal{\'o}'s textbook~\cite{santalo2004integral}, the probability of intersection between a plane of codimension 1 and a single $s$-face $F_s \subset \sigma$ is given by the ratio of their \emph{quermassintegrals}
    \begin{align}
        \frac{ \mathbb{W}_{d-1}( F_s )}{\mathbb{W}_{d-1}(\sigma)}.
    \end{align}
    The quermassintegrals of $F_s$ and $\sigma$ are related to their \emph{mean widths} by the following formulas
    \begin{align}
        \mathbb{B}_{d-1}(F_s) = \frac{2}{\varrho_{d}} \mathbb{W}_{d-1}(F_s), \qquad \mathbb{B}_{d-1}(\sigma) = \frac{2}{\varrho_{d}} \mathbb{W}_{d-1}(\sigma),
        \label{mean_width_identity}
    \end{align}
    where $\varrho_d$ is the volume of the unit $d$-ball, (see page 4 of~\cite{malagon2026lp} and page 50 of~\cite{schneider1993convex}). In turn, the probability of intersection can be written as the ratio of the mean widths
    \begin{align}
        \frac{\mathbb{B}_{d-1}(F_s)}{\mathbb{B}_{d-1}(\sigma)}.
    \end{align}
    Now, the \emph{expectation} of the number of intersections between our plane and a single $F_s$ is exactly equal to the probability of intersection (above). This follows because the plane either cuts our face, $F_s$, or misses it.  The expectation is therefore
    \begin{align*}
        E = 0 \cdot \left(1 -  \frac{ \mathbb{B}_{d-1}( F_s )}{\mathbb{B}_{d-1}(\sigma)} \right) + 1 \cdot \frac{ \mathbb{B}_{d-1}( F_s)}{\mathbb{B}_{d-1}(\sigma)} = \frac{ \mathbb{B}_{d-1}( F_s)}{\mathbb{B}_{d-1}(\sigma)}.
    \end{align*}
    Next, we recall that the expectation is linear. Therefore, the sum of the expectations is equivalent to the expectation of the sum. As a result, the expectation of intersection between our plane and \emph{all} $s$-faces, $F_s$, is given by the summation over the expectation associated with each face. Since the simplex $\sigma$ is regular, then all $s$-faces are identical, and they all have the same expectations. Therefore, the total expectation of the number of intersections between our plane and the $s$-faces of $\sigma$ is given by
    \begin{align*}
        \sum_{F_s \subset \sigma} \frac{ \mathbb{B}_{d-1}( F_s )}{\mathbb{B}_{d-1}(\sigma)} = \binom{d+1}{s+1} \frac{ \mathbb{B}_{d-1}( F_s)}{\mathbb{B}_{d-1}(\sigma)}.
    \end{align*}
    This result is identical to \eqref{face_cut_expectation}. 
    
    We note that the mean widths themselves, $\mathbb{B}_{d-1}(\cdot)$, are derived in Lemma~\ref{lem:mean_width} (below) and summarized in \eqref{mean_widths}. Our derivation is inspired by the work of~\cite{finch2011mean} and \cite{schneider1993convex}.
    
    Finally, the expression for $N_{s,i}$, i.e.~the total number of faces which are cut by our plane with intersection type $i$, is given by the total number of $s$-faces $F_s \subset \sigma$, minus the number of faces which are \emph{not} cut by our plane. The total number of faces $F_s \subset \sigma$ is 
    \begin{align}
        \binom{d+1}{s+1}, \label{total_faces}
    \end{align}
    as discussed above. The total number of faces which are not cut by our plane is given by counting the number of vertices on either side of our plane, and then partitioning these vertices into $s$-faces. Evidently, there are $d +1 -i$ and $i$ vertices on opposite sides of the plane. Therefore, the total number of uncut $s$-faces is given by
    \begin{align}
        \binom{d+1-i}{s+1} + \binom{i}{s+1}.
        \label{uncut_gems}
    \end{align}
    Upon subtracting \eqref{uncut_gems} from \eqref{total_faces}, we obtain the desired equation for $N_{s,i}$ (see \eqref{actual_cuts}).

    It remains for us to prove that the system in \eqref{probability_sum}--\eqref{expect_S} is non-singular. We note that the coefficients of the system, $N_{s,i}$, are symmetric polynomials in $i$ and $d+1-i$. Suppose that we define the polynomial $u = u(i) = i(d+1-i)$. Then, each $N_{s,i}$ is a polynomial in $u(i)$ of degree $\lfloor (s+1)/2 \rfloor$. The first row of the system is simply a row of 1's, and if $s = 2, 4, \ldots, S$, the row polynomials span $\left\{1,u,\ldots, u^{\lceil d/2 \rceil - 1} \right\}$. This implies that the resulting linear system can be associated with a Vandermonde matrix on strictly increasing values $u_1 < u_2 < \cdots < u_{\lceil d/2 \rceil}$. This, in turn ensures non-singularity of the system.  
\end{proof}

\begin{lemma}
    The mean width of the $n$-simplex, $F_n$, embedded in $\mathbb{R}^d$ is given by 
    \begin{align}
        \mathbb{B}_{d-1}(F_n) = \frac{\Gamma\left(\frac{d}{2} \right)}{\Gamma\left(\frac{d+1}{2} \right)} \mathbb{E}(M_{n+1}),
        \label{embedded_mean_width}
    \end{align}
    where $\mathbb{E}(\cdot)$ is the Gaussian integral defined in \eqref{gaussian_integral}.
    \label{lem:mean_width}
\end{lemma}

\begin{proof}
    In accordance with (4.1) of Chapter 4  of~\cite{schneider1993convex}, we can write the following identity, which relates the quermassintegrals $\mathbb{W}_{d-1}$ to the \emph{intrinsic volumes} $\mathbb{V}_{1}$
    \begin{align}
        \binom{d}{d-1} \mathbb{W}_{d-1}(F_n) = d \, \mathbb{W}_{d-1}(F_n) = \varrho_{d-1} \mathbb{V}_{1}(F_n), \label{poly_equation_one}
    \end{align}
    where $F_n$ is a generic simplicial face embedded in $\mathbb{R}^d$. By construction, the intrinsic volumes are independent of the ambient dimension. Therefore, we can also rewrite the equation (above) for the face $F_n$ embedded in the ambient space $\mathbb{R}^n$
    \begin{align}
        n \mathbb{W}_{n-1}(F_n) = \varrho_{n-1} \mathbb{V}_{1}(F_n). \label{poly_equation_two}
    \end{align}
    Upon equating the intrinsic volumes in \eqref{poly_equation_one} and \eqref{poly_equation_two}, we obtain
    \begin{align}
        \mathbb{W}_{d-1}(F_n) = \frac{n}{d}\frac{\varrho_{d-1}}{\varrho_{n-1}} \mathbb{W}_{n-1}(F_n). \label{quermass_identity}
    \end{align}
    Upon substituting \eqref{mean_width_identity} into \eqref{quermass_identity}, one obtains the following expression in terms of the mean widths
    \begin{align*}
        \mathbb{B}_{d-1}(F_n) = \frac{n}{d}\frac{\varrho_{d-1}}{\varrho_d} \frac{\varrho_n}{\varrho_{n-1}} \mathbb{B}_{n-1}(F_n). %\label{quermass_identity_two}
    \end{align*}
    The leading coefficient on the right hand side (above) can be simplified as follows
    \begin{align*}
         \nonumber \frac{n}{d}\frac{\varrho_{d-1}}{\varrho_d} \frac{\varrho_n}{\varrho_{n-1}} &= \frac{n}{d} \frac{\pi^{(d-1)/2}}{\Gamma\left(\frac{d-1}{2} + 1 \right)}  \frac{\pi^{n/2}}{\Gamma\left(\frac{n}{2} + 1 \right)} \frac{\Gamma\left(\frac{n-1}{2} + 1 \right)}{\pi^{(n-1)/2}} \frac{\Gamma\left(\frac{d}{2} + 1 \right)}{\pi^{d/2}} \\[1.0ex]
         \nonumber &= \frac{n}{d} \frac{\Gamma\left(\frac{n-1}{2} + 1 \right)}{\Gamma\left(\frac{d-1}{2} + 1 \right)}  \frac{\frac{d}{2}\Gamma\left(\frac{d}{2} \right)}{\frac{n}{2}\Gamma\left(\frac{n}{2} \right)}  \\[1.0ex]
         &= \frac{\Gamma\left(\frac{n+1}{2} \right)}{\Gamma\left(\frac{d+1}{2} \right)}  \frac{\Gamma\left(\frac{d}{2} \right)}{\Gamma\left(\frac{n}{2} \right)}.
    \end{align*}
    As a result
    \begin{align}
        \mathbb{B}_{d-1}(F_n) = \frac{\Gamma\left(\frac{n+1}{2} \right)}{\Gamma\left(\frac{d+1}{2} \right)}  \frac{\Gamma\left(\frac{d}{2} \right)}{\Gamma\left(\frac{n}{2} \right)} \mathbb{B}_{n-1}(F_n). \label{mean_width_two}
    \end{align}
    Finally, we define the mean width for the regular $n$-simplex in accordance with~\cite{finch2011mean}
    \begin{align}
        \mathbb{B}_{n-1}(F_n) = \frac{\Gamma(\frac{n}{2})}{\Gamma(\frac{n+1}{2})} \mathbb{E}(M_{n+1}). \label{mean_width_three}
    \end{align}
    We note that the quantity $  \mathbb{E}(M_{n+1}) = \mu_{n+1}/2$ in~\cite{finch2011mean}.
    Upon substituting \eqref{mean_width_three} into \eqref{mean_width_two}, we obtain the desired result, \eqref{embedded_mean_width}.
  
\end{proof}

\begin{proof}[Proof of \Cref{thm:probabilities_of_degenerate_intersections}]
    \phantomsection
    \label{proof:probabilities_of_degenerate_intersections} In what follows, we prove the desired result for $j = 1$ and general $j \leq (d-1)$. We note that the proofs are similar, and all the essential ideas are presented in the proof for $j = 1$.
    \paragraph*{Case: $j=1$.}
    We begin by considering a random plane that crosses through a single vertex of the regular $d$-simplex. Without loss of generality, we place the crossed vertex of the simplex at the origin. Next, we observe that the random plane can be uniquely represented by a unit normal vector whose endpoint lies on the surface of the unit sphere $\mathbb{S}^{d-1}$ centered at the origin. The probability of the plane missing the remainder of the simplex is controlled by the \emph{geometric measure} of the non-intersecting normal vectors (the normals of planes which miss the simplex) divided by the geometric measure of all possible normal vectors. In what follows, we compute these geometric measures.

    Our first objective is to identify the set of all normal vectors associated with planes that miss the simplex.  Towards this end, we consider the \emph{primal cone} formed by the crossed vertex of the simplex and the edges emanating from it. Next, we can form the \emph{primal double cone}, $\mathbb{P}^d$, by taking the union of the primal cone and its central inversion. In addition, we can use orthogonality to  construct a \emph{dual double cone}, $\mathbb{D}^{d}$, from $\mathbb{P}^d$ (see e.g., Section 2.6 of~\cite{vandenberghe2004convex}). By definition, $\mathbb{D}^d$ is identical to the set of non-intersecting normal vectors. More precisely, $\mathbb{D}^d$ contains vectors that are normal vectors of supporting hyperplanes of the crossed vertex of the simplex (see again, Section 2.6 of~\cite{vandenberghe2004convex}).
    
    In accordance with the discussion above, the geometric measure of the non-intersecting normal vectors is simply the volume of $\mathbb{D}^d \cap \mathbb{S}^{d-1}$. In addition, the geometric measure of all normal vectors is simply the volume (hyperarea) of~$\mathbb{S}^{d-1}$.
    
    It remains for us to compute $\mathrm{vol}_{d-1}\left(\mathbb{D}^d \cap \mathbb{S}^{d-1}\right)$, which is equivalent to twice the volume of a spherical $(d-1)$-simplex. The volume of the spherical $n$-simplex can be computed using Schl\"{a}fli's recursive formula~\cite{milnor1994schlafli,schlafli1858multiple} for the differential volume
    \begin{align}
         dV(F_n) = \frac{1}{n-1} \sum_{F_{n-2}} V\left(F_{n-2}\right) d\alpha_{n}, 
    \end{align}
    where $\alpha_{n}= \alpha(F_{n})$ is the dihedral angle between two facets, $F_{n-1}$ and $F_{n-1}'$, of the spherical simplex. Precise formulas for $V(F_n)$ are given in Section~\ref{sec:standard_spherical} of the Appendix. For this proof, we must compute 
    \begin{align}
        V(F_{d-1}) = \int_{\cos^{-1}(\frac{1}{d-1})}^{\pi - \cos^{-1}(\frac{1}{2})} dV(F_{d-1}) = \frac{1}{(d-2)} \sum_{F_{d-3}}  \int_{\cos^{-1}(\frac{1}{d-1})}^{\pi - \cos^{-1}(\frac{1}{2})} V\left(F_{d-3}\right) d\alpha_{d-1}. \label{spherical_integ}
    \end{align}
    The limits of integration in \eqref{spherical_integ} are not obvious, and require a brief explanation (see below). 
    
    The lower limit of integration in \eqref{spherical_integ} is equal to the dihedral angle between any two facets of the regular \emph{flat} $(d-1)$-simplex, which is given by $\cos^{-1}(1/(d-1))$. We note that Shoom~\cite{shoom2024computation} uses the same lower limit of integration when evaluating Schl\"{a}fli's formula, but leverages an alternative variable transformation such that his lower limit is $d-1$, while ours is $\cos^{-1}(1/(d-1))$. 
    
    The upper limit of integration in \eqref{spherical_integ} is equal to the dihedral angle between any two facets of the dual double cone.  In order to obtain this angle, we first observe that whenever the angle between facets of the regular $d$-simplex is $\alpha$, then the supplementary angle $\gamma$ between inward pointing normals of the facets is $\gamma = \pi - \alpha$ (see Section 2.1 of~\cite{brandts2016geometric}). In a similar fashion, in order to compute the dihedral angles of the dual double cone, we consider the geometric duals of the flat $d$-simplex facets, which are (evidently) the edges. If the angle between two edges is given by $\hat{\alpha}$, then each dihedral angle of the dual double cone is given by $\hat{\gamma} = \pi - \hat{\alpha}$. Finally, since $\hat{\alpha} = \cos^{-1}(1/2)$ for the regular flat $d$-simplex, each dihedral angle for the dual double cone is $\pi - \cos^{-1}(1/2)$, which coincides with the upper limit of integration.
        
    Now, having obtained an expression for $V(F_{d-1})$, we resume our computation of the desired probability. The probability of our plane missing the simplex is given by 
    \begin{align*}
          \frac{\text{measure of non-intersecting normals}}{\text{measure of all normals}} = \frac{\mathrm{vol}_{d-1}\left(\mathbb{D}^d \cap \mathbb{S}^{d-1}\right)}{\mathrm{vol}_{d-1}\left(\mathbb{S}^{d-1}\right)} = \frac{2V(F_{d-1})}{\frac{2\pi^\frac{d}{2}}{\Gamma\left(\frac{d}{2} \right)}}.
    \end{align*}
    The factor of 2 in the numerator is necessary to account for the two halves of the dual double cone. In turn, the  probability of our plane intersecting the simplex is  given by one minus the result above
    \begin{align*}
        P_{1} &=  1-V\left(F_{d-1} \right)\frac{\Gamma\left(\frac{d}{2} \right)}{\pi^\frac{d}{2}}.
    \end{align*}
    We note that the probability can also be written in terms of the \emph{parameterized volume} $V\left(F_{d-1}, \frac{1}{2} \right)$
    \begin{align*}
         P_{1}&=1-V\left(F_{d-1}, \frac{1}{2} \right)\frac{\Gamma\left(\frac{d}{2} \right)}{\pi^\frac{d}{2}}. 
    \end{align*}
    The parameterized volume of a spherical $n$-simplex is explicitly defined in Section~\ref{sec:parameterized_spherical} of the Appendix.
    
    \paragraph*{Case: $j$ where $1 \leq j \leq (d-1)$.} Here, the intersecting plane is pinned at $j$ vertices of the regular $d$-simplex, which together form a $(j-1)$-face of the simplex. We can place the origin of our coordinate system at the barycenter of this $(j-1)$-face. The unit normal vector of a random plane which goes through the face must have an endpoint on the surface of a unit sphere $\mathbb{S}^{d-j}$ centered at the origin. We form the primal double cone, $\mathbb{P}^{d}$, based on the cofaces of the $(j-1)$-face. Next, we form the dual double cone, $\mathbb{D}^{d-j+1}$, based on $\mathbb{P}^d$, and then intersect it with $\mathbb{S}^{d-j}$. The volume of the resulting region is given by twice the volume of the spherical $(d-j)$-simplex, $ V\left(F_{d-j},\frac{1}{j+1}\right)$. The probability of the plane missing the $d$-simplex is then given by
    \begin{align*}
          \nonumber \frac{\text{measure of non-intersecting normals}}{\text{measure of all normals}} &= \frac{\mathrm{vol}_{d-j}\left(\mathbb{D}^{d-j+1} \cap \mathbb{S}^{d-j}\right)}{\mathrm{vol}_{d-j}\left(\mathbb{S}^{d-j}\right)} \\[1.0ex]
          &= V\left(F_{d-j},\frac{1}{j+1}\right) \frac{\Gamma\left(\frac{d-j+1}{2} \right)}{\pi^{\frac{d-j+1}{2}}}.
    \end{align*}
    
    Naturally, the final probability of our plane intersecting the regular $d$-simplex is given by
    \begin{align*}
        P_{j} = 1 - V\left(F_{d-j},\frac{1}{j+1}\right) \frac{\Gamma\left(\frac{d-j+1}{2} \right)}{\pi^{\frac{d-j+1}{2}}}.
    \end{align*}
\end{proof}

\begin{proof}[Proof of \Cref{thm:probabilities_of_nondegenerate_intersections_specific}]
    \phantomsection
    \label{proof:probabilities_of_nondegenerate_intersections_specific}

    The proof of this Theorem is very similar to the proof of~\Cref{thm:probabilities_of_degenerate_intersections}. We have omitted the proof for the sake  of brevity.
\end{proof}

\begin{proof}[Proof of \Cref{prop:hyperplane_arrangement_counting}]
    \phantomsection
    \label{proof:hyperplane_arrangement_counting}
    We note that a hyperplane that intersects a simplex separates the vertices of the simplex into two classes, determined by which side of the hyperplane they are on. 
    This means that each vertex (out of the $d+1$ vertices) can be on either side of the hyperplane, which gives $2^{d+1}$ options. Because of symmetry between the two sides, this gives $2^d$ options. 
    Thanks to the assumption that the hyperplane intersects the simplex, none of the classes can be empty. As a result, this excludes one possibility, namely all vertices being on one side of the hyperplane. This yields a total of $2^d-1$ different configurations. 
    
    We will now upper bound the number of possible combinatorially different intersections of a hyperplane and a $d$-simplex assuming that the normal of the hyperplane is one of $P(d)$ directions, with $P$ a polynomial. 
    The normal provides an order on the vertices based on the inner product with the normal, where it is possible that several vertices have the same inner product. This means that such a hyperplane can intersect a given simplex in at most $d$ different ways. Furthermore, this means that all hyperplanes induced by the hyperplane arrangement yield at most $d \cdot P(d)$ combinatorially different intersections. 
    
    Exponential growth, i.e.  $2^d-1$, outpaces any polynomial and in particular $d \cdot P(d)$. This means that in sufficiently high dimensions, there are combinatorics of intersections that do not arise from the intersection of a plane parallel to a plane in the hyperplane arrangement. 
\end{proof}

\section{Volumes of spherical simplices}\label{sec:spherical_simplex}

In this section, we obtain explicit formulas for the conventional and parameterized volumes of spherical $n$-simplices, which we denote by $F_n$. To our knowledge, many of these  formulas do not appear in the existing literature~\cite{shoom2024computation}.

\subsection{Conventional volumes of spherical simplices} \label{sec:standard_spherical}

We start by introducing Schl\"{a}fli's formula for the differential volume
\begin{align*}
    \kappa \, dV(F_n) = \frac{1}{n-1} \sum_{F_{n-2}} V\left(F_{n-2}\right) d\alpha_{n}, 
\end{align*}
where $\kappa = 1$ is the constant  curvature, and $\alpha_{n}= \alpha(F_{n})$ is the dihedral angle between two facets, $F_{n-1} \subset F_n$ and $F_{n-1}' \subset F_n$. By inspection, Schl\"{a}fli's formula  is recursive, and therefore, we require some \emph{base} cases to start the recursion process. These cases necessitate the following identity, which relates dihedral angles in dimension $n-1$ with dihedral angles in dimension $n$
\begin{align*}
\alpha_{n-1} &= \cos^{-1}\left(\frac{\cos(\alpha_n)}{1-\cos(\alpha_n)}\right) = \cos^{-1}\left(\frac{\cos(\alpha_{n+1})}{1-2\cos(\alpha_{n+1})}\right). 
\end{align*}
This identity is the $n$-dimensional generalization of (3) in~\cite{alexandrov2013an}, where $\alpha = \alpha_2$ and $\varphi = \alpha_3$.

Now, we can compute the volume of each circular arc, $V(F_1)$, as the following function of the dihedral angle~$\alpha_3$
\begin{align}
    V(F_1) =  \cos^{-1} \left( \frac{\cos(\alpha_3)}{1-2\cos(\alpha_3)} \right).
    \label{edge_base}
\end{align}
Next, we compute the volume $V(F_2)$ of the regular spherical triangle. 
\begin{align*}
    \nonumber V(F_2) &= 3 \alpha_2 - \pi \\[1.0ex] &= 3 \cos^{-1}\left(\frac{\cos(\alpha_4)}{1-2\cos(\alpha_4)}\right) - \pi.
\end{align*}
Thereafter, we can proceed by computing the volume $V(F_3)$ of the regular spherical tetrahedron. Under these circumstances,  Schl\"{a}fli's formula becomes
\begin{align}
    dV(F_3) = \frac{1}{2} \sum_{F_1} V(F_{1}) \, d\alpha_{3}. \label{3d_schlafli}
\end{align}
Upon substituting \eqref{edge_base} into \eqref{3d_schlafli}, and integrating both sides, we obtain
\begin{align}
    V(F_3) = 3 \int_{\cos^{-1}(\frac{1}{3})}^{\frac{2\pi}{3}} \cos^{-1} \left( \frac{\cos(\alpha_3)}{1-2\cos(\alpha_3)} \right) \, d\alpha_{3}.
    \label{volume_3d}
\end{align}
We may now proceed by leveraging our equation for $V(F_2)$ in order to compute $V(F_4)$. If $n = 4$ and $\kappa = 1$, we find that
\begin{align*}
    dV(F_4) = \frac{1}{3} \sum_{F_2} V(F_{2}) \, d\alpha_{4},
\end{align*}
and furthermore, upon integrating both sides
\begin{align}
    V(F_4) = \frac{10}{3} \int_{\cos^{-1}(\frac{1}{4})}^{\frac{2\pi}{3}} \left(3 \cos^{-1}\left(\frac{\cos(\alpha_4)}{1-2\cos(\alpha_4)}\right) - \pi \right) \, d\alpha_4. \label{volume_4d}
\end{align}
Next, we consider the case of $V(F_5)$
\begin{align}
    dV(F_5) = \frac{1}{4} \sum_{F_3} V(F_{3}) \, d\alpha_{5}.
    \label{5d_schlafli}
\end{align}
Upon substituting  \eqref{volume_3d} into \eqref{5d_schlafli} and integrating over both sides, one obtains
\begin{align}
    \nonumber V(F_5) &= \frac{3}{4} \cdot 15 \int_{\cos^{-1}(\frac{1}{5})}^{\frac{2\pi}{3}} \left[\int_{\cos^{-1}(\frac{1}{3})}^{\alpha_3(\alpha_5)} \cos^{-1} \left( \frac{\cos(\alpha_3)}{1-2\cos(\alpha_3)} \right) \, d\alpha_3 \, \right] d\alpha_5 \\
    &= \frac{3}{4} \cdot 15 \int_{\cos^{-1}(\frac{1}{5})}^{\frac{2\pi}{3}} \left[\int_{\cos^{-1}(\frac{1}{3})}^{\cos^{-1}\left( \frac{\cos(\alpha_5)}{1-2\cos(\alpha_5)} \right)} \cos^{-1} \left( \frac{\cos(\alpha_3)}{1-2\cos(\alpha_3)} \right) \, d\alpha_3 \, \right] d\alpha_5.
\end{align}
In a similar fashion, we consider the case of $V(F_6)$
\begin{align}
    dV(F_6) = \frac{1}{5} \sum_{F_4} V(F_{4}) \, d\alpha_{6}.
    \label{6d_schlafli}
\end{align}
Upon substituting  \eqref{volume_4d} into \eqref{6d_schlafli} and integrating over both sides, one obtains
\begin{align*}
    V(F_6) = \frac{2}{3} \cdot 21 \int_{\cos^{-1}(\frac{1}{6})}^{\frac{2\pi}{3}} \left[ \int_{\cos^{-1}(\frac{1}{4})}^{\alpha_{4}(\alpha_6)} \left(3 \cos^{-1}\left(\frac{\cos(\alpha_4)}{1-2\cos(\alpha_4)}\right) - \pi \right) \, d\alpha_4 \right] \, d\alpha_6
\end{align*}
Based on the discussion above, if $n$ is odd and $n \geq 5$
\begin{align}
   \nonumber V(F_n) &= \frac{(n+1) \cdot n!!}{2^{\lfloor \frac{n+2}{2} \rfloor}} \int_{\cos^{-1}(\frac{1}{n})}^{\frac{2\pi}{3}} \Bigg[ \int_{\cos^{-1}(\frac{1}{n-2})}^{\cos^{-1}\left(\frac{\cos(\alpha_n)}{1-2\cos(\alpha_n)}\right)} \Bigg[ \int_{\cos^{-1}(\frac{1}{n-4})}^{\cos^{-1}\left(\frac{\cos(\alpha_{n-2})}{1-2\cos(\alpha_{n-2})}\right)} \Bigg[ \\[1.0ex]
    &\cdots \int_{\cos^{-1}(\frac{1}{3})}^{\cos^{-1}\left(\frac{\cos(\alpha_5)}{1-2\cos(\alpha_5)}\right)} \cos^{-1} \left( \frac{\cos(\alpha_3)}{1-2\cos(\alpha_3)} \right) d\alpha_3  \cdots \Bigg] d\alpha_{n-4} \Bigg] d\alpha_{n-2} \Bigg] d\alpha_{n}.
\end{align}
Furthermore, if $n$ is even and $n\geq 6$
\begin{align}
   \nonumber V(F_n) &= \frac{(n+1)\cdot n!!}{2^{\frac{n}{2}}} \int_{\cos^{-1}(\frac{1}{n})}^{\frac{2\pi}{3}} \Bigg[ \int_{\cos^{-1}(\frac{1}{n-2})}^{\cos^{-1}\left(\frac{\cos(\alpha_n)}{1-2\cos(\alpha_n)}\right)} \Bigg[ \int_{\cos^{-1}(\frac{1}{n-4})}^{\cos^{-1}\left(\frac{\cos(\alpha_{n-2})}{1-2\cos(\alpha_{n-2})}\right)} \Bigg[ \\[1.0ex]
    &\cdots \int_{\cos^{-1}(\frac{1}{4})}^{\cos^{-1}\left(\frac{\cos(\alpha_6)}{1-2\cos(\alpha_6)}\right)} \left( \cos^{-1}\left(\frac{\cos(\alpha_4)}{1-2\cos(\alpha_4)}\right) - \frac{\pi}{3} \right)  d\alpha_4  \cdots \Bigg] d\alpha_{n-4} \Bigg] d\alpha_{n-2} \Bigg] d\alpha_{n}.
\end{align}

\subsection{Parameterized volumes of spherical simplices} \label{sec:parameterized_spherical}

In what follows, we give explicit expressions for the parameterized volume integral  $V(F_n,\phi)$ in all dimensions $n \geq 1$ and for parameter $0 \leq \phi \leq \frac{1}{2}$. We begin with the 1-dimensional case
\begin{align*}
    V(F_1,\phi) = \int_{\cos^{-1}(1)}^{\pi-\cos^{-1}(\phi)} 1 \, d\alpha_1.
\end{align*}
Furthermore, in the 2-, 3-, and 4-dimensional cases
\begin{align*}
    V(F_2,\phi) &= 3\int_{\cos^{-1}(\frac{1}{2})}^{\pi- \cos^{-1}(\phi)} 1\, d\alpha_2, \\[1.0ex]
    V(F_3,\phi) &= 3 \int_{\cos^{-1}(\frac{1}{3})}^{\pi-\cos^{-1}(\phi)} \cos^{-1} \left( \frac{\cos(\alpha_3)}{1-2\cos(\alpha_3)} \right) \, d\alpha_{3}, \\[1.0ex]
    V(F_4,\phi) &= \frac{10}{3} \int_{\cos^{-1}(\frac{1}{4})}^{\pi - \cos^{-1}(\phi)} \left(3 \cos^{-1}\left(\frac{\cos(\alpha_4)}{1-2\cos(\alpha_4)}\right) - \pi \right) \, d\alpha_4.
\end{align*}
Next, if $n$ is odd and $n \geq 5$
\begin{align}
   \nonumber  V(F_n,\phi ) &= \frac{(n+1) \cdot n!!}{2^{\lfloor \frac{n+2}{2} \rfloor}} \int_{\cos^{-1}(\frac{1}{n})}^{\pi - \cos^{-1}(\phi)} \Bigg[ \int_{\cos^{-1}(\frac{1}{n-2})}^{\cos^{-1}\left(\frac{\cos(\alpha_n)}{1-2\cos(\alpha_n)}\right)} \Bigg[ \int_{\cos^{-1}(\frac{1}{n-4})}^{\cos^{-1}\left(\frac{\cos(\alpha_{n-2})}{1-2\cos(\alpha_{n-2})}\right)} \Bigg[ \\[1.0ex] 
   &\cdots \int_{\cos^{-1}(\frac{1}{3})}^{\cos^{-1}\left(\frac{\cos(\alpha_5)}{1-2\cos(\alpha_5)}\right)} \cos^{-1} \left( \frac{\cos(\alpha_3)}{1-2\cos(\alpha_3)} \right) d\alpha_3  \cdots \Bigg] d\alpha_{n-4} \Bigg] d\alpha_{n-2} \Bigg] d\alpha_{n}.
\end{align}
Furthermore, if $n$ is even and $n\geq 6$
\begin{align}
    \nonumber V(F_n, \phi ) &= 
    \frac{(n+1)\cdot n!!}{2^{\frac{n}{2}}} \int_{\cos^{-1}(\frac{1}{n})}^{\pi - \cos^{-1}(\phi)} \Bigg[ \int_{\cos^{-1}(\frac{1}{n-2})}^{\cos^{-1}\left(\frac{\cos(\alpha_n)}{1-2\cos(\alpha_n)}\right)} \Bigg[ \int_{\cos^{-1}(\frac{1}{n-4})}^{\cos^{-1}\left(\frac{\cos(\alpha_{n-2})}{1-2\cos(\alpha_{n-2})}\right)} \Bigg[ \\[1.0ex] &\cdots \int_{\cos^{-1}(\frac{1}{4})}^{\cos^{-1}\left(\frac{\cos(\alpha_6)}{1-2\cos(\alpha_6)}\right)} \left( \cos^{-1}\left(\frac{\cos(\alpha_4)}{1-2\cos(\alpha_4)}\right) - \frac{\pi}{3} \right)  d\alpha_4  \cdots \Bigg] d\alpha_{n-4} \Bigg] d\alpha_{n-2} \Bigg] d\alpha_{n}.
\end{align}
Finally, we note that the \emph{conventional} volume of the spherical simplex is obtained  from the parameterized volume if we choose $\phi = 1/2$, as the following identity holds
\begin{align*}
     V\left(F_n, \frac{1}{2} \right) = V(F_n).
\end{align*}

\section{Supporting algorithms} \label{sec:supporting_algorithms}

In this section, we briefly describe the algorithms we used to identify intersection points and dispose of exterior simplices in the numerical experiments of Section~\ref{sec:numerical_results}.

\subsection{Algorithms for finding intersection points} \label{sec:intersection_algorithms}

\begin{figure}[ht!]
    \centering
    \includegraphics[trim={0cm 0cm 0cm 0cm}, clip, width=6.4cm]{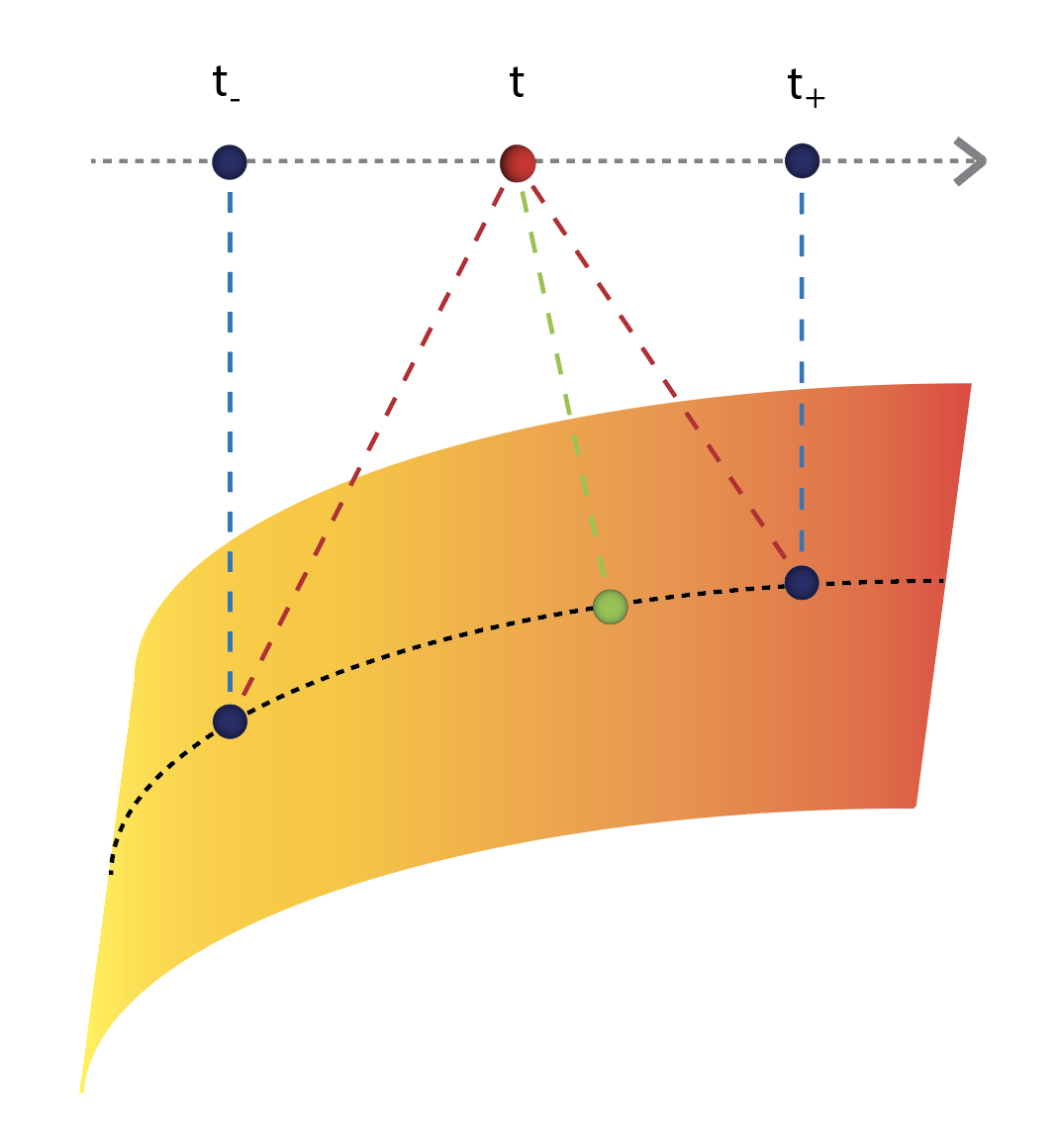}
    \caption{The Golden-section and spatiotemporal projection method for computing distances. The three points along the temporal vector (gray dashed line) represent the target time $t$ and interval bounds $t_-$ and $t_+$. We use the Golden-section algorithm in conjunction with perpendicular spatial projections (blue dashed lines) and calculated Pythagorean distances (red dashed lines) to dynamically adjust the temporal interval, and isolate the minimum spatiotemporal distance (green dashed line) to the surface.}
    \label{fig:pythag_project_method}
\end{figure}

\begin{enumerate}[label=(\roman*)]
    \item \emph{Bisection and interior/exterior predicates}: we parameterized each crossing edge, and determined the status of points along the edge using the interior/exterior predicate. This information was input into a bisection algorithm, which progressively identified an increasingly narrow range in which the intersection point could reside. The maximum number of iterations was 1000, and our tolerance on the interval size was $10^{-10}$. 
    \item \emph{Golden-section and spatial projection to surface}: we parameterized each crossing edge, and computed the spatial distance of points on the edge to the surface by projecting each point to the surface at the corresponding instance in time. The information was input into a golden-section algorithm, which identified points on the edge which were increasingly closer to the surface (from a spatial perspective). The maximum number of iterations was 100, and our tolerance on the distance to the surface was $10^{-6}$.
    \item \emph{Golden-section and spatiotemporal projection}: we parameterized each crossing edge, and computed the spatiotemporal distance of points on the edge to the surface. The spatiotemporal distance was computed by using the Pythagorean theorem in space time, in conjunction with a golden-section algorithm. In particular, we estimated the space-time distance between a point and the surface by creating copies of the point which were located at the same spatial position, but were shifted forward and backward in time relatively speaking. We calculated the spatial distances between these points and the surface,  then computed space-time distances between our original point and the surface by applying the Pythagorean theorem to the spatial distances and the time intervals between points (see Figure~\ref{fig:pythag_project_method}). This information was input to a golden-section algorithm, which then identified the minimum space-time distance to the surface. In turn, this space-time distance was input to another  golden-section algorithm, and we identified points which were increasingly closer to the surface (from the spatiotemporal perspective). The maximum numbers of iterations and tolerances for the golden-section algorithm were chosen in accordance with the previous method. 
\end{enumerate}

\pagebreak

\subsection{Algorithm for removing exterior simplices} \label{sec:disposal_algorithms}

We seek to eliminate all simplices which are exterior to the domain. The simplest method is to compute the barycenter or incenter of each simplex, and then discard those whose barycenters (incenters) are outside the domain. One could also compute the signed distance of each vertex to the manifold, and discard all simplices that contain at least one vertex which is outside the domain. However, these approaches are risky, as there may be simplices which are close to the domain boundary, and are incorrectly discarded due to roundoff errors or pathological geometric coincidences. In addition, the barycenters produced by the \SRBD~procedure are shifted to a hyperplane which locally approximates the manifold and not necessarily to the manifold itself; this means that some simplices which are (by volume) mostly contained in the interior of the domain may contain one or more vertices which are slightly outside of the domain. Such issues are especially likely to occur in the vicinity of curved manifolds. In order to ameliorate these issues, we propose the following approach:

\begin{enumerate}
    \item Consider the simplices in an initial triangulation $\mathcal{T}_0$, whose vertices belong to an initial point sample $\mathcal{P}_0$. After the Isomanifold Stuffing procedure is applied to $\mathcal{T}_0$, one obtains a final triangulation $\mathcal{T}_f$ with points $\mathcal{P}_f$. We note that $\mathcal{P}_0 \subset \mathcal{P}_f$.
    \item Loop over the points in $\mathcal{P}_0$ and compute their signed distances to the domain boundary. Leverage one of the algorithms from Section~\ref{sec:intersection_algorithms} for this purpose. 
    \item Loop over the points in $\mathcal{P}_f$ and label them as follows: if a point has a negative distance to the domain boundary or it is a new point (a point such that $p \in \mathcal{P}_f \setminus \mathcal{P}_0$), mark it as a \emph{green} point; otherwise mark it as a \emph{red} point. For robustness, one may bias the criterion on what is considered to be a negative distance in order to include some very small positive distances.
    \item Loop over all simplices in $\mathcal{T}_f$ and identify all cells whose vertices are green. Keep these simplices and discard all others.
\end{enumerate}

\end{document}